%% file: current-main-local.tex
\documentclass[12pt]{article}
\input{preamble}          %


\usepackage[style=authoryear, backend=biber, giveninits=true,
            maxbibnames=99, uniquename=init, natbib=true]{biblatex}
\DeclareFieldFormat{citehyperref}{%
  \DeclareFieldAlias{bibhyperref}{noformat}%
  \bibhyperref{#1}}
\DeclareFieldFormat{textcitehyperref}{%
  \DeclareFieldAlias{bibhyperref}{noformat}%
  \bibhyperref{%
    #1%
    \ifbool{cbx:parens}
      {\bibcloseparen\global\boolfalse{cbx:parens}}
      {}}}
\savebibmacro{cite}
\savebibmacro{textcite}
\renewbibmacro*{cite}{%
  \printtext[citehyperref]{%
    \restorebibmacro{cite}%
    \usebibmacro{cite}}}
\renewbibmacro*{textcite}{%
  \ifboolexpr{
    ( not test {\iffieldundef{prenote}} and
      test {\ifnumequal{\value{citecount}}{1}} )
    or
    ( not test {\iffieldundef{postnote}} and
      test {\ifnumequal{\value{citecount}}{\value{citetotal}}} )
  }
    {\DeclareFieldAlias{textcitehyperref}{noformat}}
    {}%
  \printtext[textcitehyperref]{%
    \restorebibmacro{textcite}%
    \usebibmacro{textcite}}}

\title{\Large Heterogeneous Dynamics and Treatment Effects in Staggered Designs without Parallel Trends}
\author{Xun Tang\thanks{Email: \href{mailto:xt9@rice.edu}{xt9@rice.edu}. Special thanks to Philip Marx and Elie Tamer for helpful discussions. I thank St\'ephane Bonhomme, Kirill Evdokimov, Kenichi Nagasawa, and participants at the 2026 European Conference of the Econometrics Community (EC$^2$) for helpful comments. Yiqian Wang and Amy Xing provided capable research assistance.}  \\ Rice University}
\date{December 30, 2026} 
\begin{document}
\maketitle
\thispagestyle{empty}

\begin{abstract}
  Difference-in-differences designs identify treatment effects under parallel trends, an assumption that may fail when units select into treatment timing based on how their untreated outcomes evolve. I study staggered adoption when untreated outcomes follow a dynamic panel model with unit-specific persistence and fixed effects. Treatment timing may depend on such unobserved heterogeneity, on an endogenous initial condition, and on units' own treatment effects. Using a control function for the initial condition, I show that cross-moments of pre-treatment outcomes identify the common time trends and the cohort-specific moments of persistence and fixed effects. These quantities in turn identify cohort-time average treatment effects on the treated in short panels. I propose a closed-form three-step estimator that is root-$n$ consistent and asymptotically normal. Simulations show that it performs well in finite samples.
\end{abstract}

\vspace{.5cm}


\vspace{.5cm}


\newpage
\pagenumbering{arabic}\setcounter{page}{1}

\input{sections/01_introduction}

\input{sections/02_identification}

\input{sections/03_estimation}

\input{sections/04_mc}

\input{sections/05_conclusion}

\clearpage   

\appendix

\renewcommand{\thesection}{\Alph{section}}

\input{sections/A_appendix}
\input{sections/B_appendix}

\printbibliography

\end{document}

%% file: preamble.tex
\usepackage{amssymb}
\usepackage{amsbsy}
\usepackage{amsthm}
\usepackage{amsfonts}
\usepackage{amsmath}
\usepackage{setspace}
\usepackage{geometry}
\usepackage{scalefnt}
\usepackage{xcolor}
\usepackage{enumerate}
\usepackage{graphicx}
\usepackage{mathtools}
\usepackage[bottom]{footmisc}
\usepackage{bm}

\usepackage{hyperref}
\usepackage{cleveref}

\newcommand{\tsum}{\mathop{\textstyle\sum}\nolimits}
\newcommand{\tprod}{\mathop{\textstyle\prod}\nolimits}

\newtheorem{lemma}{Lemma}
\newtheorem{theorem}{Theorem}

\newtheorem{assn}{Assumption}
\newtheorem{remark}{Remark}
\newtheorem{assnalt}{Assumption}
\newenvironment{assnp}[1]{
  \renewcommand\theassnalt{\ref*{#1}$'$}
  \assnalt
}{\endassnalt}
\crefalias{assnalt}{assn}

\newtheorem{assumption}{Assumption}

\newcommand{\Vhat}{\widehat{V}}

\newcommand{\dtil}{\widetilde{\bm\delta}}

\newcommand{\btt}{\tilde{\bm t}}

\newcommand{\bt}{\tilde{\bm t}}
\newcommand{\pLn}{{\mathrm p^{L_n}}}
\newcommand{\E}{\mathbb{E}}

\newcommand{\Var}{\mathrm{Var}}

\newcommand{\bone}{\mathbf{1}}

\newcommand{\dz}{d_{z}}

\newcommand{\Zi}{Z_{i}}

\newcommand{\Ng}{n_{g}}
\newcommand{\R}{\mathbb{R}}

\newcommand{\norm}[1]{\left\|#1\right\|}

\newcommand{\hb}{\widehat{\beta}}
\newcommand{\bzero}{\beta_{0}}
\newcommand{\hV}{\widehat{V}}
\newcommand{\Om}{\Omega_{g}}
\newcommand{\hOm}{{\widehat{\Omega}_{g}}}
\newcommand{\hOmo}{\widehat{\Omega}_{g}^{o}}

\newcommand{\ma}{\mathrm{a}}

\usepackage[normalem]{ulem}

\newcommand{\cg}[1]{\mathrm C_{#1,g}}
\newcommand{\bg}{\mathrm B_g}
\newcommand{\obg}{\overline{\mathrm B}_g}
\newcommand{\ag}[1]{\mathrm A_{#1,g}}
\newcommand{\mg}[1]{\mathrm M_{#1,g}}
\newcommand{\oag}[1]{\overline{\mathrm A}_{#1,g}}
\newcommand{\omg}[1]{\overline{\mathrm M}_{#1,g}}

\allowdisplaybreaks

%% file: sections/01_introduction.tex
\section{Introduction} \label{sec:intro}

Difference-in-differences (DiD) designs with staggered treatment adoption are among the most widely used tools for causal inference with panel data. In a staggered design, units adopt an irreversible binary treatment at different dates, and the parameters of interest are the average treatment effects on the treated in period $t$ for the units first treated in period $g\leq t$, denoted by $\mathrm{ATT}(t,g)$.
Identification of $\mathrm{ATT}(t,g)$ requires linking the \emph{counterfactual} untreated outcomes of the treated units in post-adoption periods to the observed outcomes of not-yet-treated or never-treated units.
A standard approach imposes parallel trends (PT): absent treatment, the average outcomes of all cohorts would have evolved in the same way; that is, $\E[\,Y_{i,t}(\infty) - Y_{i,t-1}(\infty) \mid G_i\,]$ does not vary with the timing of treatment adoption $G_i$, where $Y_{i,t}(\infty)$ is the untreated potential outcome of unit $i$ in period $t$.
Many recent papers have documented the failure of two-way fixed effects regressions under heterogeneous treatment effects and proposed estimators of $\mathrm{ATT}(t,g)$ and its aggregates that are robust to such heterogeneity under various forms of PT.
These include \citet{dechaisemartin2020two}, \citet{goodmanbacon2021difference}, \citet{callaway2021difference}, \citet{sun2021estimating}, \citet{borusyak2024revisiting}, and \citet{dechaisemartin2026intertemporal}.

While plausible in a variety of contexts, PT is fragile in settings where units self-select into, or are assigned to, treatment cohorts on the basis of heterogeneous dynamics and fixed effects that govern the evolution of their untreated outcomes.
\citet{ashenfelter1978estimating} recognized that participation in training programs may depend on the history of past outcomes. \citet{ghanem2022selection} characterized sharp conditions on selection mechanisms under which PT holds. \citet{marx2024parallel} showed how self-selection by rational, forward-looking units can violate PT.

This paper identifies and estimates $\mathrm{ATT}(t,g)$ in a staggered design \emph{without} PT, when units differ in the dynamics of their untreated potential outcomes:
\[ Y_{i,t}(\infty) = \gamma_i Y_{i,t-1}(\infty) + \lambda_i + \delta_t + \varepsilon_{i,t} \quad \text{for } t = 1, 2,\ldots, T, \]
where the persistence $\gamma_i$ and the fixed effect $\lambda_i$ vary across units, $\delta_t$ are time trends common to all units, $\varepsilon_{i,t}$ are transitory shocks, and $Y_{i,0}$ is an observed initial condition, with $Y_{i,0}(\infty)\equiv Y_{i,0}$.
By recursive substitution, $Y_{i,t}(\infty) - Y_{i,t-1}(\infty)$ is a linear combination of $Y_{i,0}$, $\lambda_i$, the time trends, and the shocks, with coefficients that are polynomials in $\gamma_i$.
Therefore, PT generally fails if the treatment timing $G_i$ depends non-trivially on the persistence, the fixed effect, or the initial condition, so that their distribution differs systematically across treatment cohorts. 
(PT holds when $\gamma_i = 0$ for all $i$, in which case the model reduces to a static panel with two-way fixed effects.)

Such selection is plausible in many settings: workers whose earnings recover slowly after a job loss enroll in training sooner than those who bounce back quickly; places with persistently depressed labor markets may be targeted first by employment policies; and forward-looking agents who learn about the latent heterogeneity in their own outcome dynamics time their treatment adoption accordingly.

My approach differs from existing ways of relaxing PT, which bound its violations \citep{rambachan2023more}, model treatment assignment \citep{arkhangelsky2024design}, or add interactive fixed effects (IFEs) to the model of untreated outcomes \citep{callaway2023treatment,callaway2023staggered,brown2025dynamic}.\footnote{
    \citet{callaway2023treatment} use time-invariant covariates whose effects on untreated outcomes do not change over time to identify the ATT. \citet{brown2025dynamic} estimate common factors from never-treated units with the quasi-long-differencing estimator of \citet{ahn2013panel}, and recover the loadings and counterfactual outcomes of treated units. \citet{callaway2023staggered} exploit variation in treatment timing to generate moment conditions without extra exclusion restrictions.} 
I model unit-specific dynamics in untreated outcomes and let treatment timing depend on them \emph{without} specifying the selection mechanism. 
The main requirements are instruments for the initial condition, and treatment timing that does not respond to the transitory shocks $\varepsilon_{i,t}$.
My model of untreated potential outcomes, motivated by unit-specific persistence in latent dynamics, cannot be represented by a factor structure of fixed dimension with time-invariant loadings; hence it falls outside the IFE framework.%
\footnote{Because the effects of $\gamma_i$ compound over time, the number of factors needed to represent them in an IFE structure grows with the length of the panel.}
I work with a short panel, with $T$ fixed, and identify $\mathrm{ATT}(t,g)$ up to $ t = T $ regardless of the number of pre-treatment periods, provided the support of the instruments is sufficiently rich.

Identification of $\mathrm{ATT}(t,g)$ in this setting faces two challenges.
First, unlike the exogenous regressors in the imputation models of \citet{borusyak2024revisiting} and \citet{callaway2023treatment}, the lagged untreated outcome $Y_{i,t-1}(\infty)$ in my model is endogenously determined by the initial condition $Y_{i,0}$, the past shocks $\{\varepsilon_{i,s}\}_{s<t}$, and the latent persistence $\gamma_i$ and fixed effect $\lambda_i$.
The unit-specific parameters $(\gamma_i,\lambda_i)$ cannot be estimated consistently from a few pre-treatment periods because of the incidental parameter problem in short panels \citep{nickell1981biases}.
More importantly, \citet{chamberlain2022feedback} and \citet{lee2026identification} noted that even the moments of persistence are not point-identified in short panels without further restrictions, such as the strictly exogenous covariates used in \citet{tang2026estimation}.
Second, the initial condition may be endogenous, because it is correlated with the same latent persistence and fixed effect that drive the outcome dynamics. 
I address both challenges with instruments for the initial condition. %

Exploiting the dynamics in untreated outcomes, and aided by a control function as in \citet{imbens2009identification}, I identify $\E[Y_{i,t}(\infty) \mid G_i=g]$, and hence $\mathrm{ATT}(t,g)$, for post-treatment periods $t \geq g$ from cross-moments of pre-treatment outcomes.
The argument has three steps. First, I decompose the counterfactual mean $\E[Y_{i,t}(\infty) \mid G_i=g]$ into a linear combination of the conditional cross-moments of persistence and fixed effect, $\gamma_i^s$ and $\lambda_i\gamma_i^{s-1}$, given treatment timing and the initial condition, with coefficients that depend on the time trends and the initial condition.
Next, I handle the endogenous initial condition with a control function constructed from instruments that shift $Y_{i,0}$ but are independent of the persistence and fixed effect within each cohort. Given the cohort and the control function, the variation in the initial condition comes only from the instruments. 
Then, I recover the cross-moments of $(\gamma_i,\lambda_i)$ and the time trends that constitute $\E[Y_{i,t}(\infty) \mid G_i=g]$ from the joint distribution of pre-treatment outcomes given the treatment timing and the control function. The conditional means of cross-products of pre-treatment outcomes are polynomials in the initial condition, whose leading coefficients reveal the time trends and the higher-order joint moments of persistence and fixed effect through a triangular system.
This identification strategy recovers cohort-specific \emph{cross-moments}, rather than unit-specific \emph{realizations}, of heterogeneous persistence and fixed effects, and thus circumvents the incidental parameter problem.

I propose a multi-step estimator based on the constructive identification argument. Apart from the preliminary estimation of control functions, every step has a closed form given the preceding estimates, so the estimator requires no numerical optimization beyond the construction of control functions. 
The only smoothing parameter is the dimension of the sieve basis (and the kernel bandwidth if the control function is estimated nonparametrically).
I show that the estimator is $\sqrt{n}$-consistent and asymptotically normal as the number of units grows with $T$ fixed, deriving its influence function with corrections for the estimated control function, which enters the sieve regressions as a generated regressor, and for the estimated reduced-form coefficients and time trends that enter the subsequent steps \citep{newey1994asymptotic, hahn2013asymptotic}.

The rest of the paper is organized as follows. \Cref{sec:litreview} reviews the related literature. \Cref{sec:identification} presents the model and the identification of the time trends, the moments of persistence and fixed effects, and the target parameter $\mathrm{ATT}(t,g)$. \Cref{sec:est} develops the estimator and derives its asymptotic distribution. \Cref{sec:mc} reports Monte Carlo evidence. %
Proofs of the identification results are in Appendix~A, and the asymptotic theory is in Appendix~B; the proofs of its lemmas are in the Supplemental Appendix.

\section{Related Literature}  \label{sec:litreview}

This paper contributes to the causal inference literature that relaxes parallel trends (PT) in staggered designs with heterogeneous treatment effects. 
One approach is to bound the violations of PT, e.g., in relation to pre-treatment trends, and deliver partial identification \parencite{rambachan2023more}. 
Another is to model the treatment assignment. \textcite{arkhangelsky2024design} show that a two-way fixed effects (TWFE) regression, re-weighted using a treatment assignment model, is consistent for an average treatment effect if either that model or the TWFE outcome model is correctly specified. 
A third keeps a linear panel event-study model but allows for an unobserved confounder related to both the outcome and the policy. \textcite{freyaldenhoven2019pre} identify the policy effect with a covariate that is related to the policy only through that confounder. 
In comparison, I take a different approach by modeling untreated potential outcomes with heterogeneous dynamics but no parallel trends; the initial condition is endogenous, and the treatment timing may depend on outcome dynamics and heterogeneous treatment effects.

Many recent papers model the untreated potential outcomes to impute the counterfactual outcomes for treated units.  They fall into three categories. 
\emph{First}, \textcite{borusyak2024revisiting}, \textcite{gardner2022two}, and \textcite{wooldridge2025two} impute counterfactual untreated outcomes using panel data models with additive time and unit/cohort effects (but no lagged outcomes) that maintain the PT condition. 
The \emph{second} category includes papers that relax PT through interactive fixed effects in untreated outcomes, either in long panels \parencite{abadie2010synthetic, arkhangelsky2021synthetic, liu2024practical}, or in short ones
\parencite{callaway2023treatment, callaway2023staggered, brown2025dynamic}. 
A factor structure of fixed dimension cannot accommodate heterogeneous (unit-specific) dynamics in untreated outcomes (see \Cref{rmk:one} in \Cref{subsec:dyn-model}). 
Moreover, the methods for short panels above require that there be at least as many pre-treatment periods as latent factors, whose number is either assumed known or estimated using enough pre-treatment data. In comparison, the setting with heterogeneous dynamics in this paper does not have such a requirement. %

A \emph{third} category of papers explicitly models the dynamics in untreated outcomes through lagged outcomes, usually in an autoregressive (AR) form. 
\textcite{zhang2026causal} lets untreated outcomes and treatment adoption depend on latent heterogeneity and lagged outcomes through a nonparametric component, and imputes counterfactuals by matching units on pre-treatment histories.\footnote{
    The conditions in \textcite{zhang2026causal}, with lagged outcomes included among covariates, are non-trivial restrictions on both the selection rule and the outcome dynamics, and are illustrated only for models with homogeneous state dependence.}
\textcite{WangXu2026} pair an AR($q$) model of untreated outcomes with interactive fixed effects, with the AR coefficients common across units; treatment adoption may depend on individual loadings and recent pre-treatment outcomes. 
Both papers require long panels, with the number of pre-treatment periods growing with the sample size. 
In a short-panel setting, \textcite{marx2024heterogeneous} provide conditions under which a conditional first-differenced IV regression identifies the average treatment effect on the first-time treated, with homogeneous dynamics yet no sequential exchangeability condition.

Other papers model both treated and untreated outcomes with dynamics, or forecast untreated outcomes without a control group.
In short-panel event-study models, \textcite{botosaru2025time} include a constant AR coefficient for lagged outcomes and let unit-specific treatment effects follow an AR process; \textcite{botosaru2026event} further separate direct effects from those operating through covariates that respond to past outcomes.
\textcite{botosaru2027forecasted} extrapolate each treated unit's short pre-treatment series, which allows unit-specific AR coefficients, assuming that the untreated outcome process is mean-stationary plus a random walk, independent of treatment timing, and not subject to unforecastable common shocks after treatment.

This paper is motivated by a long-standing concern in program evaluation: selection into treatment often depends on factors that impact past outcomes, and when outcomes are persistent, treated and untreated units may follow different trends in the absence of treatment \parencite{ashenfelter1985using,heckman1999economics,angrist2009mostly,chabeferret2015analysis}. %
My identification strategy uses a control function \parencite{imbens2009identification}, an approach that has proved useful in models with random coefficients that are correlated with the regressors \parencite{masten2016identification, newey2021control, laage2024correlated}.

%% file: sections/02_identification.tex
\section{The Model and Identification} \label{sec:identification}

We consider a staggered design with $T$ sampling periods, indexed by $t\in\{1,\ldots,T\}\equiv\mathcal T$, with an irreversible binary treatment that can be taken in any period $t\in\{2,\ldots,T\}$. No unit is treated in the first period $t=1$. 
Let $G_i\in\{2,\ldots,T,\infty\} \equiv\mathcal G$, where $\mathcal G$ is the set of possible treatment timings, or ``cohorts''. That is, $G_i = g$ if $i$ first receives the irreversible treatment at time $g$, with $G_i=\infty$ if unit $i$ remains untreated throughout the $T$ periods. 

For notational consistency, let $g-1\equiv T$ when $g=\infty$.  
Throughout the paper, we assume $\Pr\{G_i=g\}>0$ for each $g\in\mathcal G$.
Let $Y_{i,t}(g)\in\mathbb R$ denote the {\it potential} outcome of unit $i$ at time $t$ if the treatment were counterfactually taken up at time $g$.
The {\it observed} outcome of unit $i$ at time $t$ is $Y_{i,t} = Y_{i,t}(G_i)$ if $G_i\leq t$, and $Y_{i,t}=Y_{i,t}(\infty)$ if $G_i>t$ (``no anticipation'').

We are interested in the {\it average treatment effect on the treated (ATT)} for $g\in\mathcal G\setminus\{\infty\}$:
\[\mathrm{ATT}(t,g) \equiv \mathbb E[Y_{i,t}(g)-Y_{i,t}(\infty)\ \vert \ G_i = g] \text{ where } t \in\{g,\ldots,T\}.\]
With $t\geq g$, we can identify $\mathbb E[Y_{i,t}(g) \ \vert \ G_i = g] = \mathbb E(Y_{i,t} \ \vert \ G_i = g)$; on the other hand, the mean of the (counterfactual) untreated outcome $\mathbb E[ Y_{i,t}(\infty) \ \vert \ G_i = g ] $ cannot be directly recovered from the moments of observed outcomes. 

\subsection{A dynamic model for untreated potential outcomes} \label{subsec:dyn-model}

Suppose {\it untreated} potential outcomes for each individual unit $i$ are given by a dynamic linear panel data model with fixed effects:
\begin{equation} \label{eq:y0}
    Y_{i,t}(\infty) = \gamma_i Y_{i,t-1}(\infty) +  \lambda_i + \delta_t + \varepsilon_{i,t} \text{ for }t=1,2,\ldots,T,
\end{equation}
where $\varepsilon_{i,t}\in\mathbb R$ is a time-varying noise. 
Let $Y_{i,0} \in\mathbb R$ denote an observed initial condition, which was determined before $t=1$ without the treatment option; in \eqref{eq:y0}, $Y_{i,0}(\infty)\equiv Y_{i,0}$. 
We treat $\delta_t$ as constant parameters, and refer to both $\gamma_i$ and $\lambda_i$ as individual {\it fixed effects} (FEs). %

For the rest of the paper, we sometimes use the shorthand $ Y_{i,t}^u \equiv Y_{i,t}(\infty) $. 
To summarize the model for untreated potential outcomes (\ref{eq:y0}) in matrix form, let
\[  \bm Y^{u,t}_i \equiv (Y^u_{i,1},\ldots,Y^u_{i,t})',\ \ 
    \bm \varepsilon^t_i \equiv (\varepsilon_{i,1},\ldots,\varepsilon_{i,t})',\ \ 
    \bm \delta^t \equiv (\delta_1,\ldots,\delta_t)' \text{ for } 1 \leq t \leq T, \]
so that we can rewrite (\ref{eq:y0}) as
\[ \bm{\widetilde\Gamma}^t_i \bm Y_i^{u,t} = \bm 1\lambda_i + \bm \delta^t + \bm \varepsilon_i^t + \bm\iota\gamma_i Y_{i,0} \ \text{ for } 1\leq t\leq T,\]
where $\bm 1$ is a $t$-by-1 vector of ones, $\bm\iota\equiv (1,0,\ldots,0)'$ is a $t$-by-1 unit vector, and
\begin{eqnarray*}
   \bm{\widetilde\Gamma}^t_i \equiv \underset{t\text{-by-}t}{\underbrace{ 
        \begin{pmatrix}
        1 & 0 & 0 & \cdots & 0 \\
        -\gamma_i & 1 & 0 & \cdots & 0 \\
        0 & -\gamma_i & 1 & \cdots & 0 \\
        \vdots  & \vdots & \vdots & \ddots & \vdots \\
        0 & 0 & \cdots & -\gamma_i & 1
        \end{pmatrix}}} \text{, with inverse } 
        \bm\Gamma_i^t \equiv (\bm{\widetilde\Gamma}^t_i)^{-1} = \underset{t\text{-by-}t}{\underbrace{ 
        \begin{pmatrix}
        1 & 0 & 0 & \cdots & 0 \\
        \gamma_i & 1 & 0 & \cdots & 0 \\
        \gamma_i^2 & \gamma_i & 1 & \cdots & 0 \\
        \vdots  & \vdots & \vdots & \ddots & \vdots \\
        \gamma_i^{t-1} & \gamma_i^{t-2} & \cdots & \gamma_i & 1
        \end{pmatrix}}}.
\end{eqnarray*}
The {\it reduced form} of the series of untreated potential outcomes in (\ref{eq:y0}) is
\begin{align} \label{eq:red-y0}
    \bm Y^{u,t}_i 
     = & \ \bm{\Gamma}^t_i\ (\bm 1\lambda_i + \bm \delta^t + \bm \varepsilon^t_i)+\pmb{\boldsymbol{\gamma}}^t_i Y_{i,0} \quad \text{for} \ t=1,\ldots,T,
\end{align}
where
\[\pmb{\boldsymbol{\gamma}}^t_i\equiv (\gamma_i,\gamma_i^2,\ldots,\gamma_i^t)'.\]

\begin{remark} \label{rmk:one}
    The dynamics of untreated outcomes in \eqref{eq:y0} differ from those in the interactive fixed-effect (IFE) models of \textcite{abadie2010synthetic}, \textcite{callaway2023treatment} and \textcite{brown2025dynamic}.
    In their models, unobserved heterogeneity enters $Y^u_{i,t}$ as the dot product of individual loadings and common factors.
    Apart from transitory shocks, outcomes are correlated over time only through the time-invariant loadings, and past untreated outcomes have no heterogeneous effects on current ones.
    Moreover, in their models, the dimension of the factor vector is fixed, does not vary over time or grow with the time horizon, and needs to be no larger than the number of pre-treatment periods.\footnote{
        \citet[p.~495, before Eq.~(3), and Appendix~B, p.~504]{abadie2010synthetic} assume that the number of factors remains the same in every period and the sum of their outer products over the pre-treatment periods is nonsingular. This requires at least as many such periods as factors.
        \citet[Section~5.1 and Proposition~1(i), pp.~195--196]{callaway2023treatment} have $R$ interactive FEs in every period and require at least $R+2$ pre-treatment periods; with $R=1$, this is their Assumption~3 (p.~188).
        \citet[Theorem~1, p.~4, and Assumption~4(i), p.~6]{brown2025dynamic} take the number of factors as fixed (p.~3) and require that it not exceed the number of periods before the earliest treatment adoption.}

    In contrast, past untreated outcomes in \eqref{eq:y0} affect current ones directly through individual persistence $\gamma_i$. 
    The reduced form \eqref{eq:red-y0} shows that this persistence compounds over time and interacts with the time trends, $\lambda_i$, and the initial $Y_{i,0}$.
    Because the powers of $\gamma_i$ in \eqref{eq:red-y0} vary across units, an IFE model has to absorb them into the loadings, which for period $t$ are composed of $\gamma_i^tY_{i,0}$ and $(\lambda_i\gamma_i^{r},\gamma_i^{r})$ for $r=0,\ldots,t-1$. 
    When $\gamma_i$ is continuously distributed, the reduced form \eqref{eq:red-y0} does not conform to a dot product of individual loadings and common factors whose dimensions are fixed over $t$ and bounded above by the number of pre-treatment periods.
    So, in general, one cannot apply the methods from the papers cited above, such as synthetic control and quasi-(long-)differencing, to recover the mean untreated outcomes of treated units under \eqref{eq:y0}.
    
    The main challenge arises here because of the \emph{heterogeneous} persistence $\gamma_i$. If $\gamma_i=\gamma$ for all $i$, the powers of $\gamma$ become part of the factors, and \eqref{eq:red-y0} is an IFE model with loadings $(\lambda_i,1,Y_{i,0})$ and three factors, regardless of the time horizon. Similarly, synthetic control remains valid in the autoregressive model of \citet[eq.~(5), p.~496]{abadie2010synthetic}, whose coefficients are common to all units.
    
    In addition, we allow the initial condition $Y_{i,0}$ in \eqref{eq:y0} to be endogenous, i.e., correlated with $(\gamma_i,\lambda_i)$ and the treatment timing. \hfill $\square$
\end{remark}

We maintain the following mean-independence condition on the time-varying noises in the untreated potential outcomes.

\begin{assn} \label{assn:A1}
    \(\mathbb E( \varepsilon_{i,t} \mid \gamma_i, Y_{i,0}, G_i ) = 0\) for all $t\in\mathcal T$.
\end{assn}

\Cref{assn:A1} is common in the growing literature on causal inference with staggered designs.
\citet{callaway2023treatment} and \citet{brown2025dynamic} maintain an analogous condition in a panel data model for untreated outcomes with interactive fixed effects but no dynamics through lagged outcomes.

The mean independence in \Cref{assn:A1} conditions only on the individual autoregressive coefficient $\gamma_i$ and the initial condition $Y_{i,0}$, but not on $\lambda_i$. 
In particular, \Cref{assn:A1} does not restrict the dependence of the treatment timing $G_i$ on the FEs $(\gamma_i,\lambda_i)$, the initial condition $Y_{i,0}$, {\it and} the heterogeneous treatment effects $Y_{i,t}(\cdot) - Y_{i,t}(\infty)$.
That is, \Cref{assn:A1} allows the units to endogenously self-select into the treatment cohorts $G_i$ based on all of these.
It does, however, posit the treatment timing cannot respond to the transitory noises. 

The next lemma shows that, to identify $\mathrm{ATT}(t,g)$ for $t\geq g$, it is sufficient to recover the time trends and some FE moments conditional on the treatment cohort $G_i=g$ and the initial condition. %
\bigskip

\begin{lemma} \label{lm:ATT}
    Suppose \Cref{assn:A1} holds. For any $t\in\mathcal T$ and $g\in\mathcal G$, the average untreated outcome conditional on the initial condition $ \mathbb E[\,Y_{i,t}(\infty)\mid Y_{i,0}, G_i = g\,] $ is
    \begin{equation} \label{eq:ATT-formula}
          \mathbb E(\gamma_i^t \mid Y_{i,0}, G_i=g)\, Y_{i,0}
        + \tsum_{r=0}^{t-1} \mathbb E(\lambda_i\gamma_i^{r} \mid Y_{i,0}, G_i=g)
        + \tsum_{r=1}^{t} \delta_r\, \mathbb E(\gamma_i^{t-r} \mid Y_{i,0}, G_i=g).
    \end{equation}
\end{lemma}

By \Cref{lm:ATT}, the target counterfactual is determined by the time trends and the conditional means of $ \{\gamma_i^s,\lambda_i\gamma_i^{s-1}\}_{s=1,\ldots,t} $ given $Y_{i,0}$ and the treatment timing.
Throughout, we adopt a location normalization $ \delta_1 = 0 $; this is necessary because the first-period time trend enters (\ref{eq:y0}) only through $\lambda_i + \delta_1$, and is therefore not separable from the mean of $\lambda_i$. 

\subsection{Control functions for endogenous initial conditions}

In observational data, the treatment timing $G_i$ is likely endogenous due to the units' self-selection based on individual FEs; so is the initial condition $Y_{i,0}$ due to its correlation with potential outcomes through unobserved heterogeneity.
To deal with such endogeneity in the estimation of $\mathrm{ATT}(t,g)$, we use a control function approach as in \citet{imbens2009identification}.

\begin{assn} \label{assn:A2}
    (i)  \(Y_{i,0} = h(Z_i,\xi_i)\), where  $Z_i\in\mathbb R^{d_z}$ and $h(\cdot)$ is strictly increasing in $\xi_i\in\mathbb R$.
    (ii) $(\gamma_i,\lambda_i,\xi_i)\perp Z_i \mid G_i$; and conditional on $G_i$, the CDF of $\xi_i$ is continuous and strictly increasing on its support.
\end{assn}

\Cref{assn:A2} posits that there exist instrumental variables $Z_i$ which affect the initial condition $Y_{i,0}$, but are independent of the individual FEs $(\gamma_i,\lambda_i)$ and the latent heterogeneity $\xi_i$, which also contributes to $Y_{i,0}$, once the treatment timing $G_i$ is controlled for. 

\Cref{assn:A2} accommodates endogenous treatment timing, because it may be correlated with the FEs that contribute to the potential outcomes. 
\Cref{assn:A2} also allows the initial condition to be correlated both with the potential outcomes (e.g., $\xi_i$ may be correlated with the FEs), and with the treatment timing (e.g., the distribution of $\xi_i$ may vary with $G_i$).

The structure of the initial condition in \Cref{assn:A2}(i) is identical to what \citet{imbens2009identification} adopted for endogenous regressors in a triangular system. 
\Cref{assn:A2}(ii) is flexible in that it allows the treatment timing to be determined by factors that may arbitrarily depend on, or even overlap with, the latent $(\gamma_i,\lambda_i,\xi_i)$. 
Examples of such factors include individuals' knowledge of or signals related to heterogeneous treatment effects. The conditional independence in \Cref{assn:A2}(ii) holds if these factors, together with $(\gamma_i,\lambda_i,\xi_i)$, are jointly independent of $Z_i$. 

As in \textcite{imbens2009identification}, define a control function (CF) under \Cref{assn:A2} as:
\begin{align} \label{eq:defn-CF}
    V_i \equiv V(Y_{i,0},Z_i,G_i) \equiv & \ \Pr\{Y_0\leq Y_{i,0} \mid Z = Z_i, G = G_i\} \nonumber \\ 
    = & \ \Pr\{h(Z,\xi) \leq Y_{i,0}\mid Z= Z_i, G = G_i\} \nonumber \\
    = & \ \Pr\{\xi\leq \xi_i \mid Z = Z_i, G = G_i\} = \Pr\{\xi \leq \xi_i \mid G = G_i\},
\end{align}
where $\xi_i = h^{-1}(Z_i,Y_{i,0})$ is the unique $\tilde\xi$ with $h(Z_i,\tilde\xi) = Y_{i,0}$, the first and second equalities are due to \Cref{assn:A2}(i) and the last due to \Cref{assn:A2}(ii). 
Let $F_{\xi \,|\,G=g}(\cdot)\equiv\Pr\{\xi\leq\,\cdot\mid G=g\}$, so that $V_i = F_{\xi \,|\,G=G_i}(\xi_i)$ is uniformly distributed over $[0,1]$ conditional on $G_i$ under \Cref{assn:A2}(ii).\footnote{ 
    While the distribution of $\xi_i$ may vary with $G_i$, the support of $V_i$ given $G_i$ is the unit interval.}
Moreover, there is a one-to-one mapping between $V_i\in(0,1)$ and $\xi_i$ {\it after} conditioning on $G_i$. 
In other words, \textit{``conditional on $G_i=g$ and $V_i=v$''} is equivalent to \textit{``conditional on $G_i=g$ and $\xi_i = \mathrm q_{\,\xi\,|\,G=g}(v)$''}, where $\mathrm q_{\,\xi\,|\,G=g}(v)\equiv F_{\xi\,|\,G=g}^{-1}(v)$ is the $v$-quantile of the latent heterogeneity conditional on the treatment cohort $G=g$. %

The next lemma establishes a property of these control functions that is useful for identifying $\mathrm{ATT}(t,g)$.

\begin{lemma} \label{lm:CF-properties}
    Under \Cref{assn:A2}, 
    $$\mathbb E(\lambda_i^\ell\gamma_i^s \mid V_i, G_i, Y_{i,0} ) = \mathbb E(\lambda_i^\ell\gamma_i^s \mid V_i, G_i) \text{ for all integers } \ell, s \ge 0.$$
\end{lemma}

\Cref{lm:CF-properties} implies, under \Cref{assn:A2} and by the law of iterated expectations,
    \begin{equation}  \label{eq:avg-mu}
        \mathbb E(\lambda_i^\ell\gamma_i^s \mid G_i, Y_{i,0}) 
      = \mathbb E[\,\mathbb E(\,\lambda_i^\ell\gamma_i^s \mid V_i, G_i, Y_{i,0}\,) \mid G_i, Y_{i,0}\,] 
      = \mathbb E[\,\mu_{\lambda^\ell\gamma^s}(V_i,G_i) \mid G_i, Y_{i,0}\,], 
    \end{equation}
where, for integers $ \ell, s \ge 0 $ and $ g \in \mathcal G $,
\begin{equation} \label{defn:FE-moments}
    \mu_{\lambda^\ell\gamma^s}(v, g) \equiv \mathbb E(\lambda_i^\ell\gamma_i^s \mid V_i=v, G_i = g).
\end{equation} 
We maintain that the conditional FE moments in \Cref{lm:ATT} and \eqref{defn:FE-moments} are well defined. 

It then follows from \Cref{lm:ATT} that knowledge of the time trends and the FE moments conditional on the control functions and cohorts, i.e., $\{\mu_{\gamma^s}(\cdot,g),\mu_{\lambda\gamma^{s-1}}(\cdot,g)\}$ for $s=1,\ldots,t$, is sufficient for recovering $\mathbb E[Y_{i,t}(\infty) \mid Y_{i,0}, G_i=g]$.

\subsection{Illustration of the identification strategy: T = 3} \label{subsec:illustrate}

We illustrate the identification strategy using a simple setting with $T=3$ so that $\mathcal G = \{2,3,\infty\}$. Later, in \Cref{subsec:general-iden}, we formally present and prove the identification results for the general case with $ T > 3 $.

Let the support of $Z_i$ contain at least four distinct values. Thus, in general the support of $ (1,Y_{i,0},Y_{i,0}^2,Y_{i,0}^3)$ conditional on $V_i$ and $G_i$ is not contained in any proper linear subspace of $\mathbb R^4$. The causal parameters of interest are $\mathrm{ATT(2,2)}$, $\mathrm{ATT(3,2)}$, and $\mathrm{ATT(3,3)}$.
Through recursive substitution, and using \Cref{assn:A1} and the normalization $\delta_1=0$, we have
\begin{align*}
    \E[\,Y_{i,2}(\infty)\,|\,G_i=2\,] & = \E[\,\gamma_i^2 Y_{i,0}+(1+\gamma_i)\lambda_i+\delta_2 \,|\,G_i=2\,]; \\
    \E[\,Y_{i,3}(\infty)\,|\,G_i=g\,] & = \E[\gamma_i^3 Y_{i,0}+(1+\gamma_i+\gamma_i^2)\lambda_i+\gamma_i\delta_2+\delta_3\,|\,G_i=g] \; \text{ for } \; g=2,3.
\end{align*}
Applying the law of iterated expectations by further conditioning on $(V_i,Y_{i,0})$, and by \Cref{assn:A2} and \Cref{lm:CF-properties}, we know the causal parameters above can be recovered from the time trends $\delta_2,\delta_3$ and the following FE moments conditional on the control function and the treatment cohort:
    \begin{equation}\label{disp:enumerate-FEM}
        \mu_{\gamma^2}(\cdot,2) \, \text{ and } \,
        \mu_{\gamma^3}(\cdot,g), \, \mu_{\lambda}(\cdot,g), \, \mu_{\gamma}(\cdot,g), \, \mu_{\lambda\gamma}(\cdot,g), \, \mu_{\lambda\gamma^2}(\cdot,g) \text{ for } g=2,3.
    \end{equation}
The idea is to recover these FE moments and time trends from regressions of pre-treatment outcomes, and of their powers/products, on the powers of $Y_{i,0}$, conditional on $V_i$ and $G_i$.

To see how, first note that no unit is treated in period 1, so $Y_{i,1}=\gamma_iY_{i,0}+\lambda_i+\varepsilon_{i,1}$ in every cohort. For convenience, let $\E_g(\cdot)\equiv\E(\cdot\mid G_i=g)$.
We maintain two conditions on the time-varying noises, stated as \Cref{assn:A3} in \Cref{subsec:decompose}: (i) $\E(\varepsilon_{i,t}\mid Z_i,\gamma_i,\lambda_i,\xi_i,G_i)=0$ for all $t$; and (ii) $(\varepsilon_{i,1},\ldots,\varepsilon_{i,g-1})$ is independent of $Z_i$ conditional on $(\gamma_i,\lambda_i,\xi_i)$ and $G_i=g$.

Under these conditions, for all $g\in\mathcal G$,
\begin{align*}
    \E_g(Y_{i,1}\mid Y_{i,0},V_i=v) &= \mu_{\gamma}(v,g)\,Y_{i,0}+\mu_{\lambda}(v,g), \\
    \E_g(Y_{i,1}^2\mid Y_{i,0},V_i=v) &= \mu_{\gamma^2}(v,g)\,Y_{i,0}^2+2\,\mu_{\lambda\gamma}(v,g)\,Y_{i,0}+\E_g[\,(\lambda_i+\varepsilon_{i,1})^2\mid V_i=v\,], \\
    \E_g(Y_{i,1}^3\mid Y_{i,0},V_i=v) &= \mu_{\gamma^3}(v,g)\,Y_{i,0}^3+3\,\mu_{\lambda\gamma^2}(v,g)\,Y_{i,0}^2 \\
        &\quad +3\,\E_g[\,\gamma_i(\lambda_i+\varepsilon_{i,1})^2\mid V_i=v\,]\,Y_{i,0}+\E_g[\,(\lambda_i+\varepsilon_{i,1})^3\mid V_i=v\,],
\end{align*}
where the equalities use (i) and (ii). First, by part (i), the noise $\varepsilon_{i,1}$ drops out of the second coefficient in each line, and the two leading coefficients are the FE moments conditional on $(V_i,G_i)$ by \Cref{lm:CF-properties}.
Second, given $V_i$ and $G_i$, the initial condition varies only with the instrument, so part (ii) and \Cref{assn:A2} imply
\[
    \E_g[\,(\lambda_i+\varepsilon_{i,1})^k\mid Y_{i,0},V_i=v\,]=\E_g[\,(\lambda_i+\varepsilon_{i,1})^k\mid V_i=v\,] \quad \text{for } k=1,2,3;
\]
likewise for the coefficients on all powers of $Y_{i,0}$ in the three equalities. %

A regression of $Y_{i,1}^k$ on $(Y_{i,0}^k,\ldots,Y_{i,0},1)$, conditional on $V_i=v$ and $G_i=g$, identifies the coefficients of the $k$-th equality for $k=1,2,3$. As shown in the table below, the two leading coefficients identify some conditional FE moments:
\begin{center}
    \setstretch{1}
    Regressions conditional on $(V_i,G_i)=(v,g): g\in\{2,3,\infty\}$ \\*[4pt]
    {\small \renewcommand{\arraystretch}{1.45}
    \begin{tabular}{llll}
        \hline
         Regressand & Regressors & Leading coef. & 2nd leading coef. \\[2pt] \hline
          $Y_{i,1}$ & $(Y_{i,0},\,1)$ & $\mu_{\gamma}(v,g)$ & $\mu_{\lambda}(v,g)$ \\[4pt]
        $Y_{i,1}^2$ & $(Y_{i,0}^2,\,Y_{i,0},\,1)$ & $\mu_{\gamma^2}(v,g)$ & $2\,\mu_{\lambda\gamma}(v,g)$ \\[4pt]
        $Y_{i,1}^3$ & $(Y_{i,0}^3,\,Y_{i,0}^2,\,Y_{i,0},\,1)$ & $\mu_{\gamma^3}(v,g)$ & $3\,\mu_{\lambda\gamma^2}(v,g)$ \\[4pt] \hline
    \end{tabular}} \\*[4pt]
    \begin{minipage}{\textwidth}
        \footnotesize \emph{Notes:} %
        ``Leading''\ and ``2nd leading'' coefficients are those on the two highest powers of $Y_{i,0}$. %
    \end{minipage}
\end{center}
\vspace{.02cm}
For $g=2,3$, these regressions deliver every conditional FE moment listed in \eqref{disp:enumerate-FEM}. 

Next, we recover the time trends $\delta_2, \delta_3$. To do so, note that for any unit $i$ from cohort $G_i\in\{3,\infty\}$, we observe its period-2 untreated outcome, whose reduced form via recursive substitution is: $Y_{i,2}=\gamma_i^2Y_{i,0}+(1+\gamma_i)\lambda_i+\delta_2+\gamma_i\varepsilon_{i,1}+\varepsilon_{i,2}$.
Under our maintained conditions,
\begin{align*}
    \E_g(Y_{i,2}\mid Y_{i,0},V_i=v) &= \mu_{\gamma^2}(v,g)\,Y_{i,0}+\mu_{\lambda}(v,g)+\mu_{\lambda\gamma}(v,g)+\delta_2 \;\text{ for } \; g\in\{3,\infty\}.
\end{align*}
Thus, we can (over-)identify $\delta_2$ from the intercept in the regression of $ Y_{i,2} $ on $ Y_{i,0} $ conditional on $V_i=v$ and $G_i=g$, because $ \mu_{\lambda}(v,g)$ and $ \mu_{\lambda\gamma} (v,g) $ are already identified for $g\in\{3,\infty\}$ from the regressions in the table above.\footnote{
    The time trend $\delta_2$ is also identified by regressing $Y_{i,1}Y_{i,2}$ on $ (Y_{i,0}^2, Y_{i,0},1) $ conditional on $V_i$ and $ G_i = 3$ or $\infty$, provided $\mu_\gamma(v,g)\neq0 $.} %
By the same token, under our conditions, $ \E_\infty(Y_{i,3}|Y_{i,0},V_i=v) $ equals
\begin{align*}
     \mu_{\gamma^3}(v,\infty)Y_{i,0}+\mu_{\lambda}(v,\infty)+\mu_{\lambda\gamma}(v,\infty) +\mu_{\lambda\gamma^2}(v,\infty)+\mu_{\gamma}(v,\infty)\,\delta_2+\delta_3.
\end{align*}
This identifies $\delta_3$ from the intercept in the regression of $Y_{i,3}$ on $Y_{i,0}$ conditional on $V_i=v$ and $G_i=\infty$, because all other components in the intercept are already identified in previous steps.  
Therefore, we have recovered all components needed for constructing $\mathrm{ATT}(2,2)$, $\mathrm{ATT}(3,2)$ and $\mathrm{ATT}(3,3)$ under our maintained conditions. 

\subsection{Generalized identification for more than three periods} 
\label{subsec:general-iden}

We generalize the identification of $\mathrm{ATT}(t,g)$, where $t \ge g $, for $ T > 3 $ and $ g \in \{2,\ldots,T\} $. The main challenge is to account for the over-identification of the time trends and the conditional FE moments so that it can be exploited in analog estimation. 

Such over-identification is plain to see even in the case with $T=3$ in \Cref{subsec:illustrate}. 
For instance, $\mu_{\gamma^3}(v,\infty)$ shows up as the leading coefficient in three distinct regressions conditional on $V_i$ and $G_i=\infty$: that of $Y_{i,1}^3$ on $ (Y_{i,0}^3, Y_{i,0}^2, Y_{i,0}, 1) $, that of $ Y_{i,1}Y_{i,2} $ on $ (Y_{i,0}^2, Y_{i,0}, 1) $, and that of $ Y_{i,3} $ on $ (Y_{i,0}, 1) $. 
The time trends are over-identified similarly. As $T$ and $g$ increase, so does the extent of over-identification.

\subsubsection{Conditions on the instruments and time-varying noises} \label{subsec:decompose}

We use this and the next subsection (\Cref{subsec:decompose2}) to provide a parsimonious characterization of how the joint moments of \emph{observed} pre-treatment outcomes are decomposed into the FE moments and the time trends that constitute the target parameter $\mathrm{ATT}(t,g)$. 
This requires conditions on the time-varying noises in untreated potential outcomes, and on the support of instruments, which we introduce and discuss below. 

\begin{assn} \label{assn:A3}
    (i) \(\mathbb E( \varepsilon_{i,t} \mid Z_i, \gamma_i, \lambda_i, \xi_i, G_i) = 0\) for all $t\in\mathcal T$.
    (ii) $\bm\varepsilon_i^{g-1}$ is independent of $ Z_i $ conditional on $ (\gamma_i, \lambda_i, \xi_i) $ and $G_i = g$ for all $ g \in \mathcal G $.
\end{assn}

\Cref{assn:A3}(i) holds if each $\varepsilon_{i,t}$ is mean independent of $(\gamma_i,\lambda_i,Z_i,\xi_i)$ and all other factors determining the treatment timing (e.g., heterogeneous treatment effects, and other idiosyncratic shocks). 
In models of untreated outcomes with interactive fixed effects (but no autoregressive dynamics), \citet{callaway2023treatment} and \citet{brown2025dynamic} similarly maintain the transitory noises are mean independent of individual loadings conditional on treatment cohort. 

\Cref{assn:A3} allows endogenous treatment timing in flexible forms.
For instance, the treatment timing may be determined by $\bm\omega_i^T\equiv(\omega_{i,1}, \ldots, \omega_{i,T})$ so that the event ``$G_i=g$'' is measurable with respect to $\bm \omega_i^{g} $ for any $ g \in \mathcal G$ with $g\le T$, and ``$G_i=\infty$'' with respect to $\bm\omega_i^{T}$. %
Then \Cref{assn:A3}, together with the conditional independence in \Cref{assn:A2}(ii), is satisfied if $Z_i$ is independent of $ (\bm{\varepsilon}_i^T, \bm\omega_i^T,\gamma_i,\lambda_i,\xi_i)$, and $\mathbb E(\varepsilon_{i,t}\mid \bm\omega_i^T,\gamma_i,\lambda_i,\xi_i) = 0 $ for all $t\in\mathcal T$.
Importantly, Assumptions~\ref{assn:A2} and \ref{assn:A3} accommodate dependence between $\bm{\varepsilon}_i^T$, $\bm\omega_i^T$ and $(\gamma_i,\lambda_i,\xi_i)$ up to mean independence of $\varepsilon_{i,t}$.

\vspace{.05cm}

\begin{remark}
    Together, \Cref{assn:A2}(i) and \Cref{assn:A3}(i) imply \Cref{assn:A1}.
    To see this, recall under \Cref{assn:A2}(i), $Y_{i,0}$ is a function of $(Z_i,\xi_i)$, so that $(\gamma_i, Y_{i,0}, G_i)$ is measurable with respect to the $\sigma$-algebra generated by $(\gamma_i,\lambda_i,Z_i,\xi_i,G_i)$.
    Applying the law of iterated expectations to \Cref{assn:A3}(i) gives $\mathbb E(\varepsilon_{i,t}\mid \gamma_i,Y_{i,0},G_i)=0$ for all $t\in\mathcal T$.
    Consequently, \Cref{lm:ATT} remains valid under Assumptions~\ref{assn:A2} and \ref{assn:A3}, and we do not invoke \Cref{assn:A1} separately in what follows. \hfill $\square$
\end{remark}

\vspace{.05cm}

\begin{remark}
Two further implications of Assumptions~\ref{assn:A2} and \ref{assn:A3} serve as intermediate results for the identification argument below. First, under Assumptions~\ref{assn:A2} and \ref{assn:A3}(i),
\begin{equation} \label{eq:CF-mean-zero}
    \mathbb E(\varepsilon_{i,t} \mid \gamma_i, \lambda_i, Y_{i,0}, V_i, G_i) = 0 \ \text{ for all } t\in\mathcal T;
\end{equation}
second, under Assumptions~\ref{assn:A2} and \ref{assn:A3}, for any function $\varphi(\cdot)$ for which the expectations exist,
\begin{equation} \label{eq:CF-indep}
    \mathbb E[\varphi(\lambda_i,\gamma_i,\bm\varepsilon_i^{g-1}) \mid Y_{i,0}, V_i, G_i=g] = \mathbb E[\varphi(\lambda_i,\gamma_i,\bm\varepsilon_i^{g-1}) \mid V_i, G_i=g].
\end{equation}
Both (\ref{eq:CF-mean-zero}) and (\ref{eq:CF-indep}) are instrumental as we exploit the dynamics in untreated potential outcomes under (\ref{eq:y0}) to decompose the joint moments of pre-treatment outcomes in terms of the time trends and mixed moments of individual fixed effects. 
We establish (\ref{eq:CF-mean-zero}) and (\ref{eq:CF-indep}) as part of the proof of \Cref{lm:poly-structure} in Appendix A. \hfill $\square$
\end{remark}

\vspace{.05cm}

Intuitively, the instrumental variable $Z_i$ serves as a one-time shift in $Y_{i,0}$ that does not affect the treatment timing.\footnote{
    If the treatment timing depended on $Z_i$ (e.g., through $Y_{i,0}$) as well as on $(\gamma_i,\lambda_i,\xi_i)$, conditioning on $G_i$ would in general make $Z_i$ and $(\gamma_i,\lambda_i,\xi_i)$ dependent, which violates \Cref{assn:A2}(ii).}
It can be persistent, but it affects the untreated outcomes in later periods only indirectly through the initial $Y_{i,0}$. 
For example, the deviation of rainfall from its local average influences rural household incomes, or unanticipated components in a firm's stock return shift its initial market valuation. 

A classic example of such an instrument is a student's quarter of birth \citep{angrist1991does}. 
Let $Y_{i,t}$ denote a student's academic performance (e.g., GPA) in grade $t$, 
$G_i$ the grade in which the student received a treatment (e.g., assignment to a small class), and $Z_i$ the student's quarter of birth.
The quarter of birth typically determines a student's age relative to classmates, and those older tend to perform better academically in early grades \citep{bedard2006persistence, elder2009kindergarten}.
The latter paper attributed this to skills accumulated \emph{before} school entry, rather than to a greater ability to learn. Under this ``head-start'' interpretation, the quarter of birth shifts the initial academic performance, and may well be uncorrelated with the student's FEs and the treatment timing.

\vspace{.05cm}

\begin{remark}
    The initial condition $Y_{i,0}$ need not be an actual start of a process; it may be snatched from the middle of an ongoing series when $Z_i$ provided a one-time exogenous shift.
    To see this, consider an autoregressive process of untreated outcomes which started before the sampling period: \( \widetilde Y^u_{i,s} = \widetilde f_s(\widetilde Y^u_{i,s-1},\gamma_i, \lambda_i, \varepsilon_{i,s}) \) for $s=-2,-1,0$, with $\widetilde Y^u_{i,-3}$ being the actual starting point. 
    By recursive substitution, the reduced form at $ t = 0 $ is \(\widetilde Y^u_{i,0} = f_0(\widetilde Y^u_{i,-3},\gamma_i,\lambda_i,\varepsilon_{i,-2},\ldots,\varepsilon_{i,0})\). 
    Suppose a one-time shift by $Z_i$ took place at $t=0$, and led to the observed initial condition $ Y_{i,0} = h(Z_i,\xi_i)$, where $h$ is strictly increasing in $\xi_i \equiv \widetilde Y^u_{i,0}$.
    That is, $\xi_i$ is the untreated outcome at $t=0$ absent the shift by the instrument.
    The untreated outcomes for $t=1,\ldots,T$ then follow from \eqref{eq:y0}, with $Y_{i,0}$ being the observed initial condition.
    Suppose treatment timing is determined by $\bm\omega_i^T$ as discussed after \Cref{assn:A3}. 
    The conditional independence conditions in Assumptions~\ref{assn:A2}(ii) and \ref{assn:A3}(ii) hold if $Z_i$ is jointly independent of $(\bm\varepsilon_i^T,\bm\omega_i^T)$ and the arguments in $f_0(\cdot)$. 
    \Cref{assn:A3}(i) holds if, in addition, $\bm\varepsilon_i^T$ has zero mean given $\bm\omega_i^T$ and the arguments in $ f_0(\cdot)$.
    These conditions rule out correlation between $\bm\varepsilon_i^T$ and pre-sample noises, but allow arbitrary dependence among $\widetilde Y^u_{i,-3}$, $\bm\omega_i^T$ and $(\gamma_i,\lambda_i)$. \hfill $\square$
\end{remark}

\subsubsection{Decomposing the joint moments of pre-treatment outcomes} \label{subsec:decompose2}

Next, we show the joint moments of pre-treatment outcomes conditional on $(Y_{i,0},V_i,G_i)$ are polynomials in $Y_{i,0}$, whose two leading coefficients are determined by the FE moments in \eqref{defn:FE-moments} and the time trends (\Cref{lm:poly-structure}).
Later we will recover these coefficients in \Cref{subsec:time-trends} under the following condition.

\vspace{.05cm}

\begin{assn} \label{assn:A4}
    Conditional on $V_i$ and $G_i$, the support of $(1,Y_{i,0},Y_{i,0}^2,\ldots,Y_{i,0}^K)$ is not contained in a proper linear subspace of $ \mathbb R^{K+1} $ for a known, positive integer $K\geq 2$.
\end{assn}

\vspace{.05cm}

\Cref{assn:A4} posits that the instrument induces sufficient variation in $Y_{i,0} = h(Z_i,\xi_i)$ after controlling for $\xi_i$, or equivalently $V_i$ under \Cref{assn:A2}. The support of the instruments limits how large the integer $K$ can be.\footnote{ 
    Conditional on $(V_i,G_i)$, the initial condition varies only with the instrument $Z_i$. 
    If $Z_i$ has a discrete support with cardinality $\mathrm L_z$, then $Y_{i,0}$ takes at most $\mathrm L_z$ distinct values conditional on $(V_i,G_i)$. 
    \Cref{assn:A4} requires at least $K+1$; hence $K$ cannot exceed $\mathrm L_z-1$.
    If $Z_i$ is continuously distributed and shifts $Y_{i,0}$ continuously, then in general \Cref{assn:A4} could hold for \emph{any} positive integer $K$.}
This condition is testable in principle, because the joint distribution of $(Y_{i,0},V_i,G_i)$ is identified from the data. 

\vspace{.05cm}

\begin{remark}
    In practice, one does not need to find the largest $K^*$ that satisfies \Cref{assn:A4}. If this condition is satisfied for some largest possible $K^*$, then it also holds for any smaller $K \leq K^*$. Thus, a researcher can simply pick a small or moderate integer below this maximum while implementing the method in this paper. 
    A larger $K$ extends the horizon over which $\mathrm{ATT}(t,g)$ is identified for early cohorts; see \Cref{th:identification}.  \hfill  $\square$
\end{remark}

For any $g\in\mathcal G$ and positive integers $s$ ({\it including } $ s \ge g $) and $K$, define a collection of distinct {\it multisets} that consist of {\it unordered} time indices:
$$\mathcal I_g(s;K)\equiv\{\ \{\tilde t_1,\ldots,\tilde t_J\}:\ 1\leq J\leq K, \ \tilde t_j\in\{1,\ldots,g-1\}, \ \tsum_{j=1}^J \tilde t_j=s\ \}.$$
Each multiset $\btt \equiv \{\tilde t_1,\ldots,\tilde t_J\} $ may contain identical time indices, i.e., $\tilde t_j = \tilde t_{j'}$ for $j \neq j'$.
(For notational simplicity, we adopt the conventions that an empty sum is zero and an empty product is one, so that $\gamma_i^0\equiv 1$ and $\mu_{\gamma^0}(\cdot,g)\equiv 1$.)
For any $\tilde{\bm t}\in \mathcal I_g(s;K)$, let $J(\btt) \equiv |\btt|$ denote its cardinality, and define the $\btt$-th order conditional mixed moment of pre-treatment outcomes 
\begin{equation} \label{eq:m_g}
    m_g(Y_{i,0},V_i;\btt) \equiv \mathbb E[\,Y_i(\btt) \mid Y_{i,0}, V_i, G_i = g \,], 
    \text{ where } Y_i(\btt) \equiv \tprod\nolimits_{j=1}^{J(\btt)} Y_{i,\tilde t_j}.
\end{equation} 
Throughout, we maintain that $\mathbb E[\,|Y_i(\btt)| \mid G_i=g\,] < \infty$ for every $\btt\in\mathcal I_g(s;K)$, positive integer $s$ and $ g\in\mathcal G$, so that $m_g(Y_{i,0},V_i;\btt)$ in \eqref{eq:m_g} is well defined.

\vspace{.5cm}

\noindent \textbf{Example 1. ($K=3$, $g=3$, $T=5$)}\;
With $g=3$, there are two pre-treatment periods 1 and 2. We enumerate the collections of the distinct {\it multisets} of time indices in $\mathcal I_g(s;K)$ for $1\le s\le T$ as follows:
\[
\begin{array}{c|c|c|c|c}
s & \mathcal I_g(s;K) & | \;\mathcal I_g(s;K)\; |& \{J(\btt) : \btt \in \mathcal I_g(s;K) \} & \{Y_i(\btt) : \btt \in \mathcal I_g(s;K) \} \\[2pt]\hline\rule{0pt}{11pt}
1 & \{\, \{1\} \,\} & 1 & \{\,1\,\} & \{\,Y_{i,1}\,\} \\
2 & \{\,\{1,1\}, \{2\} \,\} & 2 & \{\,2, 1 \,\} & \{\,(Y_{i,1})^2, Y_{i,2}\,\} \\
3 & \{\,\{1,1,1\}, \{1,2\} \,\} & 2 & \{\,3, 2 \,\} & \{\, (Y_{i,1})^3, Y_{i,1}Y_{i,2}\,\} \\
4 & \{\,\{1,1,2\}, \{2,2\} \,\} & 2 & \{\,3, 2 \,\} & \{\, (Y_{i,1})^2 Y_{i,2}, (Y_{i,2})^2\,\} \\
5 & \{\,\{1,2,2\} \,\} & 1 & \{\,3\,\}& \{\, Y_{i,1}(Y_{i,2})^2\,\}
\end{array}
\]
The union of collections $\bigcup_{s=1}^T \mathcal I_g(s;K)$ consists of eight multisets in total. \hfill $\blacksquare$
 
\vspace{.5cm}
 
\begin{lemma} \label{lm:poly-structure}
    Suppose Assumptions \ref{assn:A2} and \ref{assn:A3} hold. For any $g\in\mathcal G$ and integers $s,K>0$,
    \[
        m_g(Y_{i,0},V_i;\btt) = \tsum_{j=0}^{J(\btt)} \, \alpha_{g,j}(V_i;\btt)\, Y_{i,0}^j\, \text{ for all } \, \btt\in\mathcal I_g(s;K),
    \]
    where the two leading coefficients are
    \begin{equation} \label{eq:aJ}
        \alpha_{g,J(\btt)}(V_i;\btt) = \mu_{\gamma^{s}}(V_i,g)
    \end{equation}
    and 
    \begin{equation} \label{eq:aJm1}
        \alpha_{g,J(\btt)-1}(V_i;\btt) = J(\btt) \,\mu_{\lambda\gamma^{s-1}}(V_i,g) + \mathcal L_{g,s-1}(V_i;\btt),
    \end{equation}
    with
    \[
        \mathcal L_{g,s-1}(V_i;\btt) \equiv \tsum_{j=1}^{J(\btt)}\left[\tsum_{r=0}^{\tilde t_j-2}\mu_{\lambda\gamma^{s-\tilde t_j+r}}(V_i,g) + \tsum_{r=1}^{\tilde t_j}\delta_r\,\mu_{\gamma^{s-r}}(V_i,g)\right].
    \]    
\end{lemma}

By this lemma, the conditional mixed moment of pre-treatment outcomes $m_g(Y_{i,0},V_i;\btt)$, which is directly identifiable from the observed data, must be a polynomial of degree at most $J(\btt)$ in $Y_{i,0}$ conditional on $V_i$ and $G_i=g$.

\Cref{lm:poly-structure} establishes that the second leading coefficient $ \alpha_{g,J(\btt)-1}$ involves only the {\it pre-treatment} time trends, which enter bilinearly with the moments $\mu_{\gamma^\tau}(\cdot,g)$, because $\tilde t_j\leq g-1$ for all $j$ by construction of $\mathcal I_g(s;K)$. These two leading coefficients also admit a recursive representation, because $\mathcal L_{g,s-1}(V_i;\btt)$ depends only on the pre-treatment trends $\bm\delta^{g-1}$ and the moments $\mu_{\gamma^\tau}(\cdot,g)$ and $\mu_{\lambda\gamma^{\tau-1}}(\cdot,g)$ for $\tau=1,\ldots,s-1$.\footnote{
     As shown in the proof, the sum $\tsum\nolimits_{r=0}^{\tilde t_j-2}\mu_{\lambda\gamma^{s-\tilde t_j+r}}(V_i,g)$ is empty, and hence zero, when $\tilde t_j=1$.} 
Both properties are crucial for identifying the time trends and the conditional FE moments. 

\subsubsection{Recovering the time trends and the FE moments} \label{subsec:time-trends}

Under \Cref{assn:A4}, we recover $ \{\alpha_{g,j}(V_i;\,\btt):j=0,1,\ldots,J(\btt)\} $ as the {\it reduced-form} coefficients in a regression of $ Y_i(\btt) $ on $ \{\,Y_{i,0}^j:j = 0,1,\ldots,J(\btt)\,\} $ conditional on $V_i$ and the treatment cohort $G_i=g$. 
\Cref{lm:poly-structure} shows that the two leading reduced-form coefficients are determined by the time trends and high-order FE moments.

To simplify notation, we suppress the integer $K$ in $\mathcal I_g(s;K)$ from here on.
For each $g\in\mathcal G$, let $T_g\equiv\min\{T,\,K(g-1)\}$, which is the largest $s\le T$ for which $\mathcal I_g(s)$ is non-empty, and let $\mathcal Q_g\equiv\bigcup_{s=1}^{T_g}\mathcal I_g(s)$.
Since $\mathcal Q_g$ contains every multiset with $s\le t$ for any horizon $t\le T_g$, we stack all of them into a single system for each cohort, and index the stacked objects by $g$ alone.
We write (\ref{eq:aJ}) concisely in matrix notation as
\begin{equation} \label{eq:stack1}
  \ag{1}(\cdot) \;=\; \cg{1}\,\mg{1}(\cdot),
\end{equation}
where $\mg{1}(\cdot) \equiv  \big(\mu_\gamma(\cdot,g),\,\mu_{\gamma^2}(\cdot,g),\,\ldots,\,\mu_{\gamma^{T_g}}(\cdot,g)\big)'$,
$\ag{1}(\cdot)$ is a $|\mathcal Q_g|\times 1$ vector of functions (of $V_i$) formed by stacking $\alpha_{g,J(\btt)}(\cdot\,;\btt)$ over $\btt \in \mathcal Q_g$, and $\cg{1}$ is a $|\mathcal Q_g|\times T_g$ selection matrix.
Specifically, each row corresponds to a $\btt\in\mathcal Q_g$, and is a unit vector with the $s$-th component being one (recall $s=\tsum_{j=1}^{J(\btt)}\,\tilde t_j$ by definition).

Moreover, with $ \dtil^{g-1} \equiv (\delta_2,\ldots,\delta_{g-1})' $, we write (\ref{eq:aJm1}) as
\begin{equation} \label{eq:stack2}
  \ag{2} (\cdot) - \bg(\cdot;\,\mg{1}) \, \dtil^{\,g-1} \;  = \; \cg{2}\,\mg{2}(\cdot),
\end{equation}
where $\mg{2}(\cdot) \equiv \big(\mu_\lambda(\cdot,g),\,\mu_{\lambda\gamma}(\cdot,g),\,\ldots,\,\mu_{\lambda\gamma^{T_g-1}}(\cdot,g)\big)'$,
$\ag{2}(\cdot)$ is a $|\mathcal Q_g|\times 1$ vector of functions stacking $\alpha_{g,J(\btt)-1}(\cdot;\btt)$ over $\btt\in\mathcal Q_g$, and $\cg{2}$ is a $|\mathcal Q_g|\times T_g$ matrix of non-negative integers.
Specifically, the $q$-th component in the row that corresponds to $\btt$ in $\cg{2}$ is:\footnote{When $\tilde t_j=1$, the inequality in the indicator function cannot hold, so the indicator is zero, which is consistent with the vanishing of the first inner sum in $ \mathcal L_{g,s-1}$ for such $j$.}
\begin{equation*} %
  J(\btt)\cdot\mathbf{1}\{q=s\}  \; + \; \tsum_{j=1}^{J(\btt)}\mathbf{1}\bigl\{s-\tilde t_j + 1\leq q \leq s-1\bigr\}.
\end{equation*}
Furthermore, $\bg$ is a $|\mathcal Q_g|\times (g-2)$ matrix determined by the terms in $\mg{1}$ that interact with earlier pre-treatment trends in $\mathcal L_{g,s-1}$ in (\ref{eq:aJm1}). 
Specifically, with $\mu_{\gamma^0}(\cdot,g)\equiv1$, the component in the row that corresponds to $\btt$ and in the column that corresponds to $r\in\{2,\ldots,g-1\}$ is
\begin{equation} \label{eq:B-entry}
    \#\{\,j:\tilde t_j\ge r\,\}\;\mu_{\gamma^{s-r}}(\cdot,g),
\end{equation}
because, with $\tilde t_j\le g-1$ for all $j$, %
$\tsum_{j=1}^{J(\btt)}\tsum_{r=1}^{\tilde t_j}\delta_r\,\mu_{\gamma^{s-r}}(\cdot,g)=\tsum_{r=2}^{g-1}\#\{j:\tilde t_j\ge r\}\,\mu_{\gamma^{s-r}}(\cdot,g)\,\delta_r$, where $\delta_1=0$. The component is zero when $\tilde t_j<r$ for all $j$. By construction, $\bg$ has no columns when $g=2$.
 
\vspace{.5cm}

\noindent \textbf{Example 1 (Continued).}\;
We specify the systems \eqref{eq:stack1} and \eqref{eq:stack2} for the case with $K=3$, $g=3$, $T=5$, so that $T_g=\min\{5,6\}=5$, as follows.

By (\ref{eq:aJ}), the leading reduced-form coefficients $\alpha_{g,J(\btt)}(\cdot;\btt)$ for $\btt\in\mathcal Q_g$ are 
\[
  \underbrace{\begin{pmatrix*}[l]
    \alpha_{g,J(\btt)}\big(\cdot\,;\,\{1\}\big) \\[2pt]
    \alpha_{g,J(\btt)}\big(\cdot\,;\,\{1,1\}\big) \\[2pt]
    \alpha_{g,J(\btt)}\big(\cdot\,;\,\{2\}\big) \\[2pt]
    \alpha_{g,J(\btt)}\big(\cdot\,;\,\{1,1,1\}\big) \\[2pt]
    \alpha_{g,J(\btt)}\big(\cdot\,;\,\{1,2\}\big) \\[2pt]
    \alpha_{g,J(\btt)}\big(\cdot\,;\,\{1,1,2\}\big) \\[2pt]
    \alpha_{g,J(\btt)}\big(\cdot\,;\,\{2,2\}\big) \\[2pt]
    \alpha_{g,J(\btt)}\big(\cdot\,;\,\{1,2,2\}\big)
  \end{pmatrix*}}_{\ag{1}(\cdot)}
  =
  \underbrace{\begin{pmatrix}
    1 & 0 & 0 & 0 & 0 \\
    0 & 1 & 0 & 0 & 0 \\
    0 & 1 & 0 & 0 & 0 \\
    0 & 0 & 1 & 0 & 0 \\
    0 & 0 & 1 & 0 & 0 \\
    0 & 0 & 0 & 1 & 0 \\
    0 & 0 & 0 & 1 & 0 \\
    0 & 0 & 0 & 0 & 1
  \end{pmatrix}}_{\cg{1}}
  \underbrace{\begin{pmatrix}
    \mu_\gamma(\cdot\,,\,g) \\ \mu_{\gamma^2}(\cdot\,,\,g) \\ \mu_{\gamma^3}(\cdot\,,\,g) \\ \mu_{\gamma^4}(\cdot\,,\,g) \\ \mu_{\gamma^5}(\cdot\,,\,g)
  \end{pmatrix}}_{\mg{1}(\cdot)}.
\]

By (\ref{eq:aJm1}), the second leading coefficients $\alpha_{g,J(\btt)-1}(\cdot;\btt)$ for $\btt\in\mathcal Q_g$ are
\[
  \underbrace{\begin{pmatrix*}[l]
    \alpha_{g,J(\btt)-1}\big(\cdot\,;\,\{1\}\big) \\[2pt]
    \alpha_{g,J(\btt)-1}\big(\cdot\,;\,\{1,1\}\big) \\[2pt]
    \alpha_{g,J(\btt)-1}\big(\cdot\,;\,\{2\}\big) \\[2pt]
    \alpha_{g,J(\btt)-1}\big(\cdot\,;\,\{1,1,1\}\big) \\[2pt]
    \alpha_{g,J(\btt)-1}\big(\cdot\,;\,\{1,2\}\big) \\[2pt]
    \alpha_{g,J(\btt)-1}\big(\cdot\,;\,\{1,1,2\}\big) \\[2pt]
    \alpha_{g,J(\btt)-1}\big(\cdot\,;\,\{2,2\}\big) \\[2pt]
    \alpha_{g,J(\btt)-1}\big(\cdot\,;\,\{1,2,2\}\big)
  \end{pmatrix*}}_{\ag{2}(\cdot)}
  -
  \underbrace{\begin{pmatrix*}[c]
    0 \\  0 \\  1 \\  0 \\  \mu_\gamma(\cdot,g) \\  \mu_{\gamma^2}(\cdot,g) \\  2\mu_{\gamma^2}(\cdot,g) \\  2\mu_{\gamma^3}(\cdot,g)
  \end{pmatrix*}}_{\bg(\cdot\,;\,\mg{1})}
  \delta_2
  =
  \underbrace{\begin{pmatrix}
    1 & 0 & 0 & 0 & 0 \\
    0 & 2 & 0 & 0 & 0 \\
    1 & 1 & 0 & 0 & 0 \\
    0 & 0 & 3 & 0 & 0 \\
    0 & 1 & 2 & 0 & 0 \\
    0 & 0 & 1 & 3 & 0 \\
    0 & 0 & 2 & 2 & 0 \\
    0 & 0 & 0 & 2 & 3
  \end{pmatrix}}_{\cg{2}}
  \underbrace{\begin{pmatrix}
    \mu_\lambda(\cdot,g) \\ \mu_{\lambda\gamma}(\cdot,g) \\ \mu_{\lambda\gamma^2}(\cdot,g) \\ \mu_{\lambda\gamma^3}(\cdot,g) \\ \mu_{\lambda\gamma^4}(\cdot,g)
  \end{pmatrix}}_{\mg{2}(\cdot)}.
\]
The constant coefficient matrices $\cg{1}$, $\cg{2}$, and the mapping $\bg$, are determined by $\mathcal Q_g$.
\hfill $\blacksquare$

\vspace{.25cm}

The bilinear system of \eqref{eq:stack1} and \eqref{eq:stack2} admits a triangular structure which enables sequential (analytical) identification of these structural parameters. We establish this identification result through an inductive argument in Appendix A.

\vspace{.05cm}

\begin{theorem} \label{th:identification}
    Suppose Assumptions \ref{assn:A2}, \ref{assn:A3} and \ref{assn:A4} hold. The time trends $\bm\delta^T$ and the conditional FE moments $\mu_{\gamma^s}(\cdot,g)$ and $\mu_{\lambda\gamma^{s-1}}(\cdot,g)$ for any $g\in\mathcal G$ and $ 1 \le s\le K(g-1)$ are identified. 
\end{theorem}

\vspace{.05cm}

By \Cref{th:identification}, $\E[Y_{i,t}(\infty)\,|\,G_i=g]$, and hence $\mathrm{ATT}(t,g)$, are identified for $g\in\mathcal G\setminus\{\infty\}$ and $t = g,g+1,\ldots,T_g$.
To see this, substitute \eqref{eq:avg-mu} into \eqref{eq:ATT-formula}, integrate out $Y_{i,0}$ conditional on $G_i=g$ to obtain $\E[\,Y_{i,t}(\infty)\,|\,G_i =g\,] $, and subtract it from $\E(Y_{i,t}\,|\,G_i=g)$. 
Then
\begin{align} \label{eq:ATT-closed-form}
    \mathrm{ATT}(t,g) \, = \, \E(Y_{i,t}\mid G_i=g) - \left(\,\overline{\mu}_{0,t,g} + \tsum_{r=1}^{t}\overline{\mu}_{2,r,g} + \tsum_{r=1}^{t}\delta_r\,\overline{\mu}_{1,t-r,g}\,\right),
\end{align}
where
\begin{align*}
    \overline{\mu}_{0,t,g} \equiv \E_g[\,\mu_{\gamma^t}(V_i,g)\,Y_{i,0} \,], \quad
    \overline{\mu}_{1,t,g} \equiv \E_g[\,\mu_{\gamma^t}(V_i,g) \,], \quad
    \overline{\mu}_{2,t,g} \equiv \E_g[\,\mu_{\lambda\gamma^{t-1}}(V_i,g) \,]
\end{align*}
with location normalization $\delta_1=0$ as before. %
Each $\overline{\mu}$ term integrates out $(Y_{i,0},V_i)$, and the conditional FE moments are identified by \Cref{th:identification}.

If \Cref{assn:A4} holds with $K\ge T$ (e.g., when a continuous instrument makes $Y_{i,0}$ continuously distributed conditional on $V_i$ and $G_i$ so that \Cref{assn:A4} holds for a large integer $K$), then $T_g=T$ for all $g\in\mathcal G$ and $\mathrm{ATT}(t,g)$ is identified for every $g\in\mathcal G\setminus\{\infty\}$ and $t\in\{g,\ldots,T\}$.

\subsection{Using additive errors as control functions} \label{subsec:additive-h}

A special case of \Cref{assn:A2} is when $h(\cdot)$ is additively separable in $\xi_i$. 

\vspace{.25cm}

\begin{assnp}{assn:A2} \label{assn:A2p}
    (i) \(Y_{i,0} = h_0(Z_i;\beta_0) + \xi_i\), where $h_0(\cdot)$ is known up to a finite-dimensional $\beta_0$ with $ \Pr\{h_0(Z_i;\beta)\neq h_0(Z_i;\beta_0)\,|\,G_i=\infty\}> 0 $ for all $ \beta \neq \beta_0$, and $\E(\xi_i\,|\,G_i=\infty)=0$. 
    (ii) \Cref{assn:A2}(ii) holds. %
\end{assnp}

Under \Cref{assn:A2p}, we use the additive errors as the control functions. That is,
\begin{equation*} %
    V_i \equiv \xi_i.
\end{equation*}
Unlike the control function in \eqref{eq:defn-CF}, $V_i\equiv\xi_i$ is not normalized to be uniform for each cohort, and its support given $G_i$ may in general vary with $G_i$.

Besides, the conditional independence ``$(\gamma_i,\lambda_i,\xi_i)\perp Z_i\mid G_i$'' is maintained in \Cref{assn:A2p}.
Therefore, \Cref{lm:CF-properties}, \Cref{lm:poly-structure} and \Cref{th:identification} remain valid, with \Cref{assn:A2} replaced by \Cref{assn:A2p} and the control functions being $ V_i \equiv \xi_i $.\footnote{
    \Cref{lm:ATT} is unaffected, because it is stated under \Cref{assn:A1}, which involves neither $Z_i$ nor $\xi_i$.}

%% file: sections/03_estimation.tex
\section{Estimation of ATT(t,g)} \label{sec:est}
 
The sample consists of independent and identically distributed (i.i.d.)\ units indexed by $i = 1, \ldots, n$. 
Fix a treatment cohort $ g \in \mathcal{G}\setminus\{\infty\}$ and a post-treatment period $t\in\{g,\ldots,T_g\}$, where $T_g\equiv\min\{T,K(g-1)\}$ is the horizon over which $\mathrm{ATT}(t,g)$ is identified (\Cref{subsec:time-trends}). 
Our estimator for $\mathrm{ATT}(t,g)$ is:
\begin{equation} \label{defn:estimator}
    \widehat{\mathrm{ATT}}(t, g) = \tfrac{1}{n_g}\left(\tsum\nolimits_{\{i: G_i=g\}} Y_{i,t}\right) - \widehat{\mu}_\infty(t,g),
\end{equation}
where $n_g \equiv \sum_{i=1}^{n} \mathbf{1}\{G_i = g\}$ is the number of sample units in a treatment cohort $g\in\mathcal G$, and $\widehat\mu_\infty(t,g)$ is an analog estimator for the counterfactual mean $\mathbb E[\,Y_{i,t}(\infty)\mid G_i = g\,]$:
\begin{equation} \label{eq:est-mu-infty}
    \widehat{\mu}_\infty(t,g) \equiv \widehat{\overline\mu}_{0,t,g} + \tsum_{r=1}^{t}\widehat{\overline\mu}_{2,r,g} + \tsum_{r=1}^{t}\widehat\delta_r\,\widehat{\overline\mu}_{1,t-r,g},
\end{equation}
where $\widehat\delta_r$ estimates the time trend $\delta_r$, with $\widehat\delta_1\equiv0$ by normalization, and each $\widehat{\overline\mu}_{j,s,g}$ ($j=0,1,2$) estimates an integrated moment $\overline\mu_{j,s,g}$ in \eqref{eq:ATT-closed-form}, with $\widehat{\overline\mu}_{1,0,g}=1$ by construction since $\mu_{\gamma^0}\equiv 1$.

These estimates $ \widehat{\overline \mu}_{j,s,g} $ are obtained in two steps. We first estimate the reduced-form coefficients $ \ag{j}(\cdot) $ for $j=1,2$ in \eqref{eq:stack1} and \eqref{eq:stack2} by sieve regressions (\Cref{sec:est-rfc}).
We then average the system of $ \ag{j}(\cdot) $ over the units within each cohort $g$, and apply classical minimum distance (CMD) to estimate the time trends and the integrated moments in closed form (\Cref{sec:md}), exploiting the over-identifying restrictions.

Before these two steps, we construct the control function $V_i$ for each $i$ in the sample.
Under \Cref{assn:A2}, we may estimate $V_i$ in \eqref{eq:defn-CF} by a kernel regression of $\mathbf 1\{Y_{j,0}\leq Y_{i,0}\}$ on $Z_j$ among the units $j$ with $G_j=G_i$, evaluated at $Z_j=Z_i$. 

Throughout \Cref{sec:est} and the remainder of the paper, we adopt the specification in \Cref{assn:A2p} with $Y_{i,0} = h_0(Z_i;\beta_0) + \xi_i$ and construct the control functions as:
\begin{equation} \label{eq:Vhat}
    \widehat V_i \;\equiv\; \widehat\xi_i \; \equiv \; Y_{i,0} - h_0(Z_i;\widehat\beta),
\end{equation} 
where $\widehat\beta$ is part of the nonlinear least squares (NLS) estimator:
\[  (\widehat\beta',\; \widehat c')' \;=\; \arg\min_{\beta\in\mathcal B,\; c\in\mathbb R^{T-1}}\; \tfrac{1}{n}\tsum\nolimits_{i=1}^{n}
\left[\,Y_{i,0} - h_0(Z_i;\beta) - \tsum\nolimits_{g'\in\mathcal{G}\backslash\{\infty\}}\; \mathbf{1}\{G_i=g'\}\,c_{g'} \,\right]^2, \]
with $\mathcal B$ being the parameter space of $\beta_0$.

It is essential that this NLS estimator include the cohort-specific intercepts $c\in\mathbb R^{T-1}$. 
This is because, under \Cref{assn:A2}(ii), \( \E_g(Y_{i,0} \mid Z_i)  = h_0(Z_i;\beta_0) + c_g\), where \(c_g \equiv \E_g(\,\xi_i\,) \) for $g\in\mathcal{G}$. Both \Cref{assn:A2} and \Cref{assn:A2p} permit endogenous selection into treatment cohorts through $\xi_i$, so $c_g$ generally varies across $g\in\mathcal G$. 
We set $c_\infty=0$ in the NLS estimator by way of location normalization, which is without loss of generality when $h_0$ contains an intercept. 
Not including cohort-specific intercepts in a pooled NLS would in general result in an inconsistent estimator for $\beta_0$ due to the omitted variable bias.

\subsection{Sieve estimation of reduced-form coefficients} \label{sec:est-rfc}

The first step is to construct a sieve regression estimator for the reduced-form coefficients $\{\alpha_{g,j}(\cdot\,;\tilde{\bm t}): j=0,1,\ldots,J(\btt)\}$.
Define a vector of basis functions (e.g., B-splines, polynomials):
$$\mathrm{p}^{L_n}(v) \equiv ( p_1(v),\ \dots, \ p_{L_n}(v) )' \, \text{ with } \, p_l:\mathbb R \to \mathbb R \,\text{ for }\, l=1,\ldots,L_n,$$
where $L_n \to \infty$ as $n \to \infty$, at a rate restricted by \Cref{ass:growth} in Appendix~B. 
For each $i$ with $G_i=g$ and $ \tilde{\bm t}\in\mathcal Q_g $, define
\[  W_i(\bt)\;\equiv\;\bigl(1,\,Y_{i,0},\,Y_{i,0}^{2},\,\dots,\,Y_{i,0}^{J(\btt)}\bigr)^{\!\prime}\in\mathbb R^{J(\bt)+1}, \]
and 
\[  \widehat{X}_i(\btt)\;\equiv\;W_i(\bt)\otimes \pLn(\widehat V_i)\;, \quad Y_i(\btt)\equiv\tprod_{j=1}^{J(\btt)}Y_{i,\tilde t_j}. \]
Then obtain a vector of $[J(\bt)+1]L_n$ sieve coefficients
\begin{equation} \label{eq:RF-OLS}
    \widehat{\mathrm a}_g(\btt) \equiv \left(\tsum_{\{i:G_i=g\}} \widehat X_i(\btt) \widehat X_i(\btt)'\right)^{-1}
    \left(\tsum_{\{i:G_i=g\}} \widehat X_i(\btt)\,Y_i(\btt)\right).
\end{equation}
Partition this into ordered sub-vectors: 
\[\widehat{\mathrm a}_g(\btt) \equiv \bigl(\,\widehat{\mathrm a}_{g,0}(\btt)',\, \widehat{\mathrm a}_{g,1}(\btt)',\, \ldots, \widehat{\mathrm a}_{g,J(\btt)}(\btt)'\,\bigr)',\]
where $\widehat{\mathrm a}_{g,j}(\btt)\in\mathbb R^{L_n}$ for $j=0,1,\ldots,J(\btt)$.
Our sieve OLS estimator for $\alpha_{g,j}(\cdot;\btt)$ is 
\[ \widehat{\alpha}_{g,j}(v\,;\btt) \equiv \mathrm p^{L_n}(v)'\, \widehat{\mathrm a}_{g,j}(\tilde{\bm t}) \, \text{ for } \, j = 0,1,\ldots,J(\btt).\] 
Stack $\widehat{\alpha}_{g,J(\btt)}(\cdot\,;\,\btt)$ and $\widehat{\alpha}_{g,J(\btt)-1}(\cdot\,;\,\btt)$ over $\btt\in\mathcal Q_g$ to construct $\widehat{\mathrm A}_{1,g}(\cdot)$ and $\widehat{\mathrm A}_{2,g}(\cdot)$ respectively.

\subsection{Minimum-distance estimation of trends and FE moments}
\label{sec:md}

To estimate the time trends $\bm\delta^T$ and the integrated moments $\overline\mu_{j,s,g}$ for $j\in\{0,1,2\}$ in \eqref{eq:est-mu-infty}, we apply a CMD estimator to \eqref{eq:stack1}--\eqref{eq:stack2} after averaging over units within each treatment cohort. This exploits the over-identification mentioned in \Cref{subsec:general-iden}.

\paragraph{(Averaging reduced-form coefficients.)}
Integrating out $V_i$ in \eqref{eq:stack1}--\eqref{eq:stack2} using its conditional law given $G_i=g$ leads to an integrated system:
\begin{align}
    \oag{1} \; = & \; \cg{1}\,\omg{1}, \label{eq:int-sys1} \\ %
    \oag{2} - \obg \; \dtil^{\,g-1} \; = & \; \cg{2}\,\omg{2}, \label{eq:int-sys2}
\end{align}
where $\oag{j} \equiv \E_g[\ag{j}(V_i)]$, $\omg{j} \equiv \E_g[\mg{j}(V_i)]$ for $j=1,2$, and $\obg \equiv \E_g[\bg(V_i;\,\mg{1})]$.
Moreover, by multiplying both sides of \eqref{eq:stack1} by $Y_{i,0}$ and integrating out $(V_i,Y_{i,0})$ using their conditional law given $G_i=g$, we get
\begin{equation} \label{eq:int-sys0} 
    \oag{0} = \cg{1}\,\omg{0},
\end{equation}
where $ \oag{0} \equiv \E_g[\ag{1}(V_i)\,Y_{i,0}] $ and $ \omg{0} \equiv \E_g[\mg{1}(V_i)\,Y_{i,0}] $.
By construction, for $j\in\{0,1,2\}$, the $s$-th element of $ \omg{j} $ is $ \overline\mu_{j,s,g} $.

Integrating out $V_i$ in \eqref{eq:stack1}--\eqref{eq:stack2} preserves the identification of the time trends and the integrated moments $\overline\mu_{j,s,g}$ for $j=1,2$.
To see this, note that, by \Cref{lm:poly-structure} and  \eqref{eq:B-entry}, the matrices $\cg{1}$ and $\cg{2}$ are constant, and each entry of $\bg(V_i;\,\mg{1})$ is affine in the entries of $\mg{1}(V_i)$ with constant coefficients. Let $\mathrm B_g(\mathrm m)$ denote the same matrix with a generic vector $\mathrm m\equiv(\mathrm m_1,\ldots,\mathrm m_{T_g})'$ in place of $\mg{1}(\cdot)$, and with $\mathrm m_0\equiv1$ in place of $\mu_{\gamma^0}$. Then $\bg(v;\mg{1})=\mathrm B_g(\mg{1}(v))$ for every $v$ and, by the linearity of expectations, $\obg = \bg(\omg{1})$; the system \eqref{eq:int-sys1}--\eqref{eq:int-sys2} thus retains the triangular structure of \eqref{eq:stack1}--\eqref{eq:stack2}. %
The proof of \Cref{th:identification} thus applies to the system \eqref{eq:int-sys1}--\eqref{eq:int-sys2}, only with $\overline\mu_{1,s,g}$ and $\overline\mu_{2,s,g}$ in place of $\mu_{\gamma^s}(\cdot,g)$ and $\mu_{\lambda\gamma^{s-1}}(\cdot,g)$, respectively.
Finally, $\omg{0}$ is identified directly from $\oag{0} = \cg{1}\,\omg{0}$, with $\cg{1}$ having full column rank. %

We estimate $ \overline{\mathrm{A}}_{j,g} $ by the cohort averages of the sieve estimates from \Cref{sec:est-rfc}: %
\begin{align} \label{eq:Abar-hat}
    \widehat{\overline{\mathrm A}}_{j,g} \equiv \tfrac{1}{n_g}\tsum_{\{i:G_i=g\}} \widehat{\mathrm A}_{j,g}(\widehat V_i) \text{ for } j=1,2, \; \text{ and } \; 
    \widehat{\overline{\mathrm A}}_{0,g} \equiv \tfrac{1}{n_g}\tsum_{\{i:G_i=g\}} \widehat{\mathrm A}_{1,g}(\widehat V_i)\,Y_{i,0}. %
\end{align}

\paragraph{(Estimating time trends and FE moments.)}
Let $\widehat\Xi_{j,g}$ for $j\in\{0,1,2\}$ denote symmetric, positive-definite matrices of dimension $|\mathcal Q_g|$. (These may be data-dependent, as we discuss below.) 
Apply these weights in CMD estimation using \eqref{eq:int-sys1} and \eqref{eq:int-sys0} to get:
\begin{equation} \label{eq:M1-hat}
    \widehat{\overline{\mathrm M}}_{j,g} \;\equiv\; \bigl(\,\mathrm C_{1,g}'\,\widehat\Xi_{j,g}\,\mathrm C_{1,g}\,\bigr)^{-1} \mathrm C_{1,g}'\,\widehat\Xi_{j,g}\;\widehat{\overline{\mathrm A}}_{j,g} \quad \text{for } j = 0,1.
\end{equation}

Next, we estimate time trends by pooling across all cohorts $g'\neq2$ in \eqref{eq:int-sys2}.
For each $g'\in\mathcal G\setminus\{2\}$, let $\mathrm S_{g'}$ be the $(g'-2)\times(T-1)$ selection matrix $[\,\mathrm I_{g'-2},\,0\,]$, such that $\dtil^{\,g'-1} = \mathrm S_{g'}\,\dtil^{\,T}$. 
By convention, $g'-1\equiv T$ when $g'=\infty$; so, $\mathrm S_\infty$ is the $(T-1)\times(T-1)$ identity matrix.\footnote{The cohort $g'=2$ has no pre-treatment trend ($\dtil^{\,1}$ is empty), but contributes to the FE moments.}
By \Cref{lm:poly-structure} and \eqref{eq:B-entry}, each entry of $\mathrm B_{g'}(v;\,\mathrm M_{1,g'})$ is an affine combination of the entries of $\mathrm M_{1,g'}(v)$ with \emph{known} constant coefficients. So, $\overline{\mathrm B}_{g'} = \mathrm B_{g'}(\overline{\mathrm M}_{1,g'})$, which we estimate by $\widehat{\overline{\mathrm B}}_{g'}\equiv \mathrm B_{g'}\bigl(\widehat{\overline{\mathrm M}}_{1,g'}\bigr)$. 

The criterion function for estimating the time trends $\dtil^{\,T}$ and the FE moments $\overline{\mathrm M}_{2,g'}$ of the cohorts $g'\neq2$ is:
\begin{equation*}
    \widehat{\mathrm Q}\bigl(\dtil^{\,T},\{\overline{\mathrm M}_{2,g'}\}\bigr) \;\equiv\; \tsum_{g'\in\mathcal G\setminus\{2\}}\, \frac{n_{g'}}{n}\,
    \bigl\|\; \widehat{\overline{\mathrm A}}_{2,g'} - \widehat{\overline{\mathrm B}}_{g'}\, \mathrm S_{g'}\,\dtil^{\,T} - \mathrm C_{2,g'}\,\overline{\mathrm M}_{2,g'} \;\bigr\|^2_{\widehat\Xi_{2,g'}},
\end{equation*}
where $ \|\,x\,\|^2_{\Xi} \equiv x'\,\Xi\, x $. 
We derive the closed form of this CMD estimator by profiling out $\{\overline{\mathrm M}_{2,g'}\}$.
For any $\dtil^{\,T}$, define $$\widehat{\mathrm r}_{g'}(\dtil^{\,T}) \equiv \widehat{\overline{\mathrm A}}_{2,g'} - \widehat{\overline{\mathrm B}}_{g'}\,\mathrm S_{g'}\,\dtil^{\,T}.$$
Each $\overline{\mathrm M}_{2,g'}$ enters only the $g'$-th term of $\widehat{\mathrm Q}$, so for fixed $\dtil^{\,T}$ the criterion is minimized, cohort by cohort, at
\begin{equation*}
    \widetilde{\mathrm M}_{2,g'}(\dtil^{\,T}) \;\equiv\; \bigl(\,\mathrm C_{2,g'}'\,\widehat\Xi_{2,g'}\,\mathrm C_{2,g'}\,\bigr)^{-1}\mathrm C_{2,g'}'\,\widehat\Xi_{2,g'}\;\widehat{\mathrm r}_{g'}(\dtil^{\,T}).
\end{equation*}
The concentrated residual is $\widehat{\mathrm r}_{g'}(\widetilde{\bm\delta}^T) - \mathrm C_{2,g'}\widetilde{\mathrm M}_{2,g'}(\widetilde{\bm\delta}^T) = (\mathrm I - \widehat\Pi_{g'})\,\widehat{\mathrm r}_{g'}(\widetilde{\bm\delta}^T)$, where
\begin{equation*}
    \widehat\Pi_{g'} \;\equiv\; \mathrm C_{2,g'}\bigl(\,\mathrm C_{2,g'}'\,\widehat\Xi_{2,g'}\,\mathrm C_{2,g'}\,\bigr)^{-1}\mathrm C_{2,g'}'\,\widehat\Xi_{2,g'}.
\end{equation*}
Since $\widehat\Xi_{2,g'}$ is symmetric, $\widehat\Xi_{2,g'}\widehat\Pi_{g'} = \widehat\Pi_{g'}'\widehat\Xi_{2,g'} = \widehat\Pi_{g'}'\widehat\Xi_{2,g'}\widehat\Pi_{g'}$.
Hence
$(\mathrm I - \widehat\Pi_{g'})'\,\widehat\Xi_{2,g'}\,(\mathrm I - \widehat\Pi_{g'}) = \widehat{\mathrm H}_{g'}$, where
\begin{equation*}
    \widehat{\mathrm H}_{g'} \;\equiv\; \widehat\Xi_{2,g'} (\mathrm I - \widehat{\mathrm \Pi}_{g'})
\end{equation*}
is the \emph{weighted annihilator} of $\mathrm C_{2,g'}$.
The concentrated criterion is therefore $$\tsum_{g'\in\mathcal G\setminus\{2\}} \tfrac{n_{g'}}{n}\,\widehat{\mathrm r}_{g'}(\dtil^{\,T})'\,\widehat{\mathrm H}_{g'}\,\widehat{\mathrm r}_{g'}(\dtil^{\,T}).$$
Setting its gradient to zero and solving for the minimizer yields
\begin{equation} \label{eq:delta-hat}
    \widehat{\bm\delta}\,^T \;\equiv\; \left(\,\tsum_{g'\in\mathcal G\setminus\{2\}} \tfrac{n_{g'}}{n}\, \mathrm S_{g'}'\,\widehat{\overline{\mathrm B}}_{g'}'\;\widehat{\mathrm H}_{g'}\,\widehat{\overline{\mathrm B}}_{g'}\,\mathrm S_{g'}\,\right)^{-1}
    \left(\tsum_{g'\in\mathcal G\setminus\{2\}} \tfrac{n_{g'}}{n}\, \mathrm S_{g'}'\,\widehat{\overline{\mathrm B}}_{g'}'\;\widehat{\mathrm H}_{g'}\;\widehat{\overline{\mathrm A}}_{2,g'}\right)\,.
\end{equation}
This vector estimates $\dtil^{\,T}\equiv(\delta_2,\ldots,\delta_T)'$. For convenience, we write $\widehat{\bm\delta}\,^T\equiv(\widehat\delta_2,\ldots,\widehat\delta_T)'$ and set $\widehat\delta_1\equiv0$.
Thus, for every $g\in\mathcal G$, the CMD estimator for $ \overline{\mathrm M}_{2,g} $ is 
\begin{equation} \label{eq:M2-hat-final}
    \widehat{\overline{\mathrm M}}_{2,g} \equiv \widetilde{\mathrm M}_{2,g}(\widehat{\bm\delta}^{\,T}) = \bigl(\,\mathrm C_{2,g}'\,\widehat\Xi_{2,g}\,\mathrm C_{2,g}\,\bigr)^{-1} \mathrm C_{2,g}'\,\widehat\Xi_{2,g}\,\bigl(\,\widehat{\overline{\mathrm A}}_{2,g} - \widehat{\overline{\mathrm B}}_{g}\,\mathrm S_{g}\,\widehat{\bm\delta}\,^T\,\bigr).
\end{equation}
For $g=2$, the last parenthesis in \eqref{eq:M2-hat-final} reduces to $\widehat{\overline{\mathrm A}}_{2,2}$.\footnote{This is because cohort $g=2$ has no pre-treatment trend other than $\delta_1=0$ ($\mathrm B_2$ and $\mathrm S_2$ are empty), so that \eqref{eq:int-sys2} reduces to $\overline{\mathrm A}_{2,2}=\mathrm C_{2,2}\,\overline{\mathrm M}_{2,2}$, with $\widehat{\overline{\mathrm M}}_{2,2}$ minimizing $\|\widehat{\overline{\mathrm A}}_{2,2}-\mathrm C_{2,2}\,\overline{\mathrm M}_{2,2}\|^2_{\widehat\Xi_{2,2}}$.} 
The matrix inverted in \eqref{eq:delta-hat} is positive definite, and hence invertible, in every sample in which the never-treated cohort is observed and the weights $\widehat\Xi_{2,g'}$ are positive definite. The matrices $\mathrm C_{1,g}'\,\widehat\Xi_{j,g}\,\mathrm C_{1,g}$ in \eqref{eq:M1-hat} and $\mathrm C_{2,g}'\,\widehat\Xi_{2,g}\,\mathrm C_{2,g}$ in \eqref{eq:M2-hat-final} are positive definite for any positive-definite weights, because $\cg{1}$ and $\cg{2}$ have full column rank. %

\paragraph{(Choice of weights.)}
The estimators \eqref{eq:M1-hat}--\eqref{eq:M2-hat-final} are consistent for any sequence of weight matrices $\widehat\Xi_{j,g}$ whose probability limits are symmetric and positive definite.
In implementation we propose to use diagonal weights whose entries are reciprocals of preliminary variance estimates of the corresponding entries of $\sqrt{n}\,\widehat{\overline{\mathrm A}}_{j,g}$.\footnote{
    This stabilizes the contribution of the higher-order rows, which involve products of up to $K$ outcomes and are therefore estimated with more noise, while avoiding the finite-sample fragility of fully optimal weighting based on a large estimated covariance matrix.}
We can construct such a variance estimator through the nonparametric bootstrap,
which \Cref{sec:mc} implements.

\vspace{.5cm}

\begin{remark} \label{rem:onestep}
(One-step Efficient Estimation.) The estimators \eqref{eq:M1-hat}, \eqref{eq:delta-hat} and \eqref{eq:M2-hat-final} are computed sequentially: $\widehat{\overline{\mathrm M}}_{1,g'}$ is obtained from \eqref{eq:int-sys1} alone and then held fixed when \eqref{eq:int-sys2} is used to estimate $\dtil^{\,T}$ and $\overline{\mathrm M}_{2,g'}$. This keeps every step in closed form, but it is generally not efficient. 
Nonetheless, we \emph{can} construct a closed-form, efficient CMD estimator through a single Gauss--Newton iteration.
For $g\in\mathcal G$, let $\overline{\mathbf A}_g\equiv\bigl(\,\overline{\mathrm A}_{0,g}',\,\overline{\mathrm A}_{1,g}',\,\overline{\mathrm A}_{2,g}'\,\bigr)'$. Stack $\overline{\mathbf A}\equiv\bigl(\overline{\mathbf A}_{g'}\bigr)_{g'\in\mathcal G}$ and $\theta\equiv\bigl(\,\{\overline{\mathrm M}_{j,g'}\}_{j,g'},\,\dtil^{\,T}\,\bigr)$, and write \eqref{eq:int-sys1}--\eqref{eq:int-sys0} for all cohorts in the form of $\overline{\mathbf A}=h^\dagger(\theta)$, where $h^\dagger$ is known, with its component functions being linear or bilinear in $\theta$.
Let $\widehat\theta$ collect our initial CMD estimates (which use non-optimal, diagonal weights), and $\widehat{\overline{\mathbf A}}$ the stacked estimates of $\overline{\mathbf A}$, with asymptotic variance $\Omega$ (defined in \eqref{eq:stack-pi} of Appendix~B). %
The one-step, efficient CMD estimator is
\begin{equation} \label{eq:one-step}
    \widehat\theta^{\,*} \;\equiv\; \widehat\theta + \bigl(\widehat{\mathrm G}'\,\widehat\Omega^{-1}\widehat{\mathrm G}\bigr)^{-1}\widehat{\mathrm G}'\,\widehat\Omega^{-1}\bigl[\,\widehat{\overline{\mathbf A}} - h^\dagger(\widehat\theta)\,\bigr], \qquad \widehat{\mathrm G}\equiv \partial h^\dagger(\theta)/\partial\theta'\big|_{\theta=\widehat\theta}.
\end{equation}
In the Supplemental Appendix (Corollary~SA1), we show that $\widehat\theta^{\,*}$ is $\sqrt n$-consistent and asymptotically normal whenever $\widehat\Omega$ has a positive-definite probability limit, and it is efficient when that limit is $\Omega$, which requires $\widehat\Omega$ to account for the sieve regressions, the averaging and the first-stage estimation.\footnote{\Cref{sec:mc} uses a bootstrap estimate $\widehat\Omega$ that is block diagonal across cohorts. Because the first-stage estimate $\widehat\beta$ is common to all cohorts, $\Omega$ is not block diagonal, so the one-step estimator of \Cref{sec:mc} is consistent and asymptotically normal but not fully efficient.}
\hfill $\square$
\end{remark}

\subsection{Asymptotic distribution of the ATT(t,g) estimator}
\label{subsec:asymptotics}

Our final estimator for $\mathrm{ATT}(t,g)$, with $t\in\{g,\ldots,T_g\}$, is \eqref{defn:estimator}, where the components of $\widehat\mu_\infty(t,g)$ in \eqref{eq:est-mu-infty} are read off from the CMD estimates in \Cref{sec:md}: $\widehat{\overline\mu}_{j,s,g}$ is the $s$-th element of $\widehat{\overline{\mathrm M}}_{j,g}$ in \eqref{eq:M1-hat} for $j=0,1$ and in \eqref{eq:M2-hat-final} for $j=2$, and $\widehat\delta_r$ is the $(r-1)$-th element of $\widehat{\bm\delta}\,^T$ in \eqref{eq:delta-hat} for $r\ge 2$.
Because each of these estimates is linear in the cohort averages $\widehat{\overline{\mathrm A}}_{j,g'}$ given $\widehat{\overline{\mathrm B}}_{g'}$ and the weights, and $\widehat{\overline{\mathrm B}}_{g'}$ is in turn affine in $\widehat{\overline{\mathrm M}}_{1,g'}$, the estimator $\widehat{\mathrm{ATT}}(t,g)$ is a smooth function of the sample mean $n_g^{-1}\tsum_{\{i:G_i=g\}}Y_{i,t}$ and the averages $\widehat{\overline{\mathrm A}}_{j,g'}$, which depend on the first-stage estimate $\widehat\beta$ through $\widehat V_i$.

Let $\mu_\infty(t,g)\equiv\E_g[Y_{i,t}(\infty)]$, so that
\begin{equation} \label{eq:mu-pop}
   \mathrm{ATT}(t,g) \;=\; \E_g(Y_{i,t}) - \mu_\infty(t,g),
\end{equation}
with $\mu_\infty(t,g)$ decomposed as in the parenthesis on the right-hand side of \eqref{eq:ATT-closed-form}.

We derive the asymptotic distribution of this estimator for $\mathrm{ATT}(t,g)$ when the control function is $\xi_i$ under \Cref{assn:A2p} and estimated by $\widehat V_i$ in \eqref{eq:Vhat}. Throughout this section, we maintain the identifying conditions from \Cref{sec:identification}. 
Let
\begin{equation} \label{eq:pi-i}
   \pi_i(t,g)\;\equiv\;\mu_{\gamma^{t}}(V_i,g)\,Y_{i,0}+\tsum_{r=1}^{t}\mu_{\lambda\gamma^{r-1}}(V_i,g)+\tsum_{r=1}^{t}\delta_r\,\mu_{\gamma^{t-r}}(V_i,g),
\end{equation}
with $\mu_{\gamma^0}\equiv1$, so that $\E_g[\pi_i(t,g)]=\mu_\infty(t,g)$ by \eqref{eq:ATT-closed-form}. By the reduced form \eqref{eq:red-y0}, \Cref{lm:CF-properties} and \eqref{eq:CF-mean-zero}, $\pi_i(t,g)=\E[\,Y_{i,t}(\infty)\mid Y_{i,0},V_i,G_i=g\,]$.

Define
\begin{equation}\label{eq:att-gamma}
   \psi^{(\gamma)}_{t,g,i}\;\equiv\;\tfrac{\bone\{G_i=g\}}{p_g}\,[\,Y_{i,t}-\pi_i(t,g) -\mathrm{ATT}(t,g)\,],
\end{equation}
where $p_g\equiv\Pr\{G_i=g\}$. This would be the influence function for an \emph{infeasible (oracle)} estimator $n_g^{-1}\tsum_{\{i:G_i=g\}}[Y_{i,t}-\pi_i(t,g)]$, in which the control functions $V_i$, the time trends and the FE moments in \eqref{eq:pi-i} were known.
The actual, feasible estimator replaces the infeasible average $n_g^{-1}\tsum_{\{i:G_i=g\}}\pi_i(t,g)$ with $\widehat\mu_\infty(t,g)$ in \eqref{eq:est-mu-infty}. Its influence function therefore includes an adjustment for the estimation of time trends and FE moments, which we denote by $\breve\psi^{\mu}_{t,g,i}$. 
This adjustment accounts for the sieve estimation behind the $\widehat{\overline{\mathrm A}}$'s, for the estimation of the control functions through $\widehat\beta$, and for the pooled CMD estimation of $\bm\delta^T$. We define $\breve\psi^{\mu}_{t,g,i}$ in \eqref{eq:psi-mu-adj} of Appendix~B.

\vspace{.25cm}

\begin{theorem}%
    \label{thm:att}
    Suppose Assumptions \ref{assn:A2p}, \ref{assn:A3} and \ref{assn:A4} hold. Under Assumptions~\ref{ass:N}--\ref{ass:weightmat} in Appendix~B, for every $g\in\mathcal G\setminus\{\infty\}$ and $t\in\{g,\ldots,T_g\}$,
    \begin{equation}
        \sqrt n\bigl(\widehat{\mathrm{ATT}}(t,g)-\mathrm{ATT}(t,g)\bigr)\;=\;
        \tfrac1{\sqrt n}\tsum_{i=1}^{n}\psi^{\mathrm{ATT}}_{t,g,i} \; + \; o_p(1),
    \end{equation}
    where 
    \begin{equation}
        \psi^{\mathrm{ATT}}_{t,g,i}\; \equiv \;\psi^{(\gamma)}_{t,g,i}\;-\;\breve\psi^{\,\mu}_{t,g,i}
    \end{equation}
    are i.i.d.\ with zero mean and finite second moment.
\end{theorem}

\vspace{.25cm}

By the Lindeberg--L\'evy Central Limit Theorem,
$$ \tfrac1{\sqrt n}\sum\nolimits_i\psi^{\mathrm{ATT}}_{t,g,i}\xrightarrow{d}\mathcal N(0,\mathrm V_{t,g}) \quad \text{ with } \quad \mathrm V_{t,g} \equiv \Var(\psi^{\mathrm{ATT}}_{t,g,i}).$$
By \Cref{thm:att}, $\sqrt n\,(\widehat{\mathrm{ATT}}(t,g)-\mathrm{ATT}(t,g))$ has the same limiting distribution.
In principle, $ \mathrm V_{t,g}$ may be consistently estimated using the analog principle. Most population objects in $\psi^{\mathrm{ATT}}_{t,g,i}$ already have sample analogs as we construct the estimator $ \widehat{\mathrm{ATT}}(t,g)$. %
With a consistent estimator $\widehat{\mathrm V}_{t,g}$ for the limiting variance, one can use $\widehat{\mathrm V}_{t,g}^{-1/2}\sqrt n(\widehat{\mathrm{ATT}}(t,g)-\mathrm{ATT}(t,g))\xrightarrow{d}\mathcal N(0,1)$ as a basis for inference on $\mathrm{ATT}(t,g)$, provided $\mathrm V_{t,g}>0$.

Defining such an estimator for $\mathrm V_{t,g}$ and establishing its consistency would, however, require more conditions and formalism than we develop here. 
For inference, we recommend the nonparametric bootstrap.
Resample $n$ units with replacement and recompute $\widehat{\mathrm{ATT}}(t,g)$ in each resample, repeating every step of the estimator from the first-stage estimate $\widehat\beta$ on, with the sieve dimension $L_n$ and the weight matrices held at their full-sample values. 
The bootstrap standard error $\mathrm{SE}^{*}$ is the standard deviation of the resampled estimates, and a confidence interval of nominal level $1-a$ is $\widehat{\mathrm{ATT}}(t,g)\pm z_{1-a/2}\,\mathrm{SE}^{*}$, where $z_{a'}$ is the $a'$-quantile of the standard normal distribution. %

We do not establish the validity of this bootstrap in this paper. For semiparametric estimators that depend on nonparametrically estimated functions, \citet{chen2003} give conditions under which the nonparametric bootstrap consistently estimates the limiting distribution. 
\citet{mammen2016} show how to verify these conditions for three-step estimators of the type studied by \citet{hahn2013asymptotic}, in which a conditional expectation is estimated by local polynomial regression on covariates generated in a first step, parametric and nonparametric. 
Their analysis does not cover series regressions; we leave the verification of these conditions for $\widehat{ATT}(t,g)$ to future work. 
Moreover, consistency of the bootstrap distribution does not imply consistency of $\mathrm{SE}^{*}$; when the former holds, the interval above is potentially conservative \citep{hahn2021}.

%% file: sections/04_mc.tex
\section{Monte Carlo Simulation} \label{sec:mc}

This section studies the estimator of \Cref{sec:est} when treatment timing is selected on the persistence in potential outcomes, the fixed effects and the initial condition, so that parallel trends fails while the identifying conditions in \Cref{sec:identification} hold.

Let $T=5$ with $\Pr\{G_i=g\}=0.2$ for each $g\in \mathcal G \equiv \{2,3,4,5,\infty\}$.
Untreated outcomes follow \eqref{eq:y0} with time trends $(\delta_1,\ldots,\delta_5)=(0,\,0.5,\,-0.3,\,0.8,\,-0.5)$ where $\delta_1=0$ by location normalization, and $\varepsilon_{i,t}$ are i.i.d.\ $\mathcal N(0,1)$, independent of everything else.
The initial condition is $Y_{i,0}=h_0(Z_i;\beta_0)+\xi_i$, with $Z_i=(Z_{i,1},Z_{i,2})'\sim\mathcal N(0,\mathrm I)$ independent of $(\xi_i,\gamma_i,\lambda_i,G_i)$. 
We consider two designs: (D1) with $h_0(z;\beta)=\beta'z$; (D2) with $h_0(z;\beta)=\beta_1z_1+\exp(\beta_2z_2)$. In both designs, $\beta_0=(1,\,0.5)'$. %

Treatment timing is correlated with the initial condition and fixed effects. 
Given $G_i=g$, 
\begin{align*}
  \xi_i \sim \mathcal N(c_g,\,1), \quad 
  \gamma_i  = 0.9\,\times(0.3\,U_i+0.7\,W_i), \quad 
  \lambda_i = a_g+0.5\,\xi_i+\gamma_i+0.5\,e_i,
\end{align*}
where \(U_i\equiv\Phi(\xi_i-c_g), \; W_i\sim\mathrm{Beta}\big(15\,\vartheta_g,\,15\,(1-\vartheta_g)\big)\), and \(e_i\sim\mathcal N(0,1)\). 
Here, $\Phi$ is the standard normal distribution function, and $W_i$ and $e_i$ are independent of each other and of $\xi_i$.
The cohort parameters, indexed by $ g\in\{2,\ldots,5,\infty\}$, are $ c=(1,\,0.75,\,0.5,\,0.25,\,0)$, $\vartheta=(0.6,\,0.55,\,0.5,\,0.45,\,0.4)$, and $ a = (0.6,\,0.4,\,0.2,\,0,\,-0.2)$. 
Under this design, the cohorts are ordered in terms of outcome persistence through $\gamma_i$, which is bounded away from one, and correlated with $\xi_i$. 
The design satisfies the conditions in \Cref{sec:identification} with $V_i=\xi_i$, but violates parallel trends.\footnote{
    With persistent outcomes, a unit's untreated trend depends on its initial condition and the persistence $\gamma_i$; under our design, the treatment timing is correlated with both. 
    In a special case with no dynamics ($\gamma_i\equiv0$), the fixed effects would difference out, and parallel trends would hold for $t\ge 2$.}

For $g\in\mathcal G\setminus\{\infty\}$ and $t\ge g$, the treated potential outcome is specified as
\[
  Y_{i,t}(g) - Y_{i,t}(\infty) = \theta_0+\theta_1\,(t-g)+\theta_2\,\lambda_i+\eta_i,
\]
with $(\theta_0,\theta_1,\theta_2)=(1,\,0.5,\,0.8)$ and $\eta_i\sim\mathcal N(0,\,0.5^2)$, independent of other variables. %
Hence \(  \mathrm{ATT}(t,g)=1+0.5\,(t-g)+0.8\,\E_g(\lambda_i) \), so the effect grows with the time since adoption and loads on the fixed effect that is correlated with treatment timing. %
Such correlation between treatment selection and effects is allowed under \Cref{assn:A1} and \Cref{assn:A3}.

Since \Cref{assn:A4} holds for every positive integer $K$ in this design, $\mathrm{ATT}(t,g)$ is identified for every $g\in\mathcal G\setminus\{\infty\}$ and $t\in\{g,\ldots,T\}$.  
The highest power $K$ of initial conditions in estimation determines the counterfactual horizon $T_g=\min\{T,K(g-1)\}$ as in \Cref{subsec:time-trends}: %

\begin{table}[htbp] \label{tab:mc-scope}
  \centering
  Target $ \mathrm{ATT}(t,g)$: $ T = 5, K = 3 $ \\
  \medskip
  \begin{tabular}{cclcl}
  \hline
  $g$ & $T_g$ & $\{t:\, g\le t\le T_g\}$ \\ \hline
  2 & 3 & $\{2, 3\}$ \\
  3 & 5 & $\{3, 4, 5\}$ \\
  4 & 5 & $\{4, 5\}$ \\
  5 & 5 & $\{5\}$ \\
  \hline
  \end{tabular}
\end{table}

For each design and sample size $n\in\{500,\,1000,\,2000,\,4000\}$, we simulate $ R = 200 $ sample panels, and apply our estimator in \Cref{sec:est} to each sample using $K=3$. %
The control function is estimated by $\Vhat_i$ in \eqref{eq:Vhat}, where $\widehat\beta$ is the NLS estimator of \Cref{sec:est}, with cohort intercepts $c_g$ and normalization $c_\infty=0$.
The sieve regressions \eqref{eq:RF-OLS} use polynomial basis functions: in cohort $g$, $\mathrm p^{L_g}(v)$ consists of $L_g$ polynomials in $v$ of degrees up to  $L_g-1$. %
For numerical stability, we choose them to be orthonormal over the cohort's sample. %
The number of terms grows slowly with the cohort size: $L_g=\lfloor 1.2\,n_g^{1/4}\rfloor$, which gives $L_g=3$ at $n=500$, %
$L_g=4$ at $n=1000$, $L_g=5$ at $n=2000$, and $L_g=6$ at $n=4000$.

We consider two estimators of the time trends and FE moments: the minimum-distance estimators \eqref{eq:M1-hat}--\eqref{eq:M2-hat-final} with diagonal weights, and the one-step estimator.
First, we apply \emph{diagonal} weights, setting $\widehat\Xi_{j,g}$ to the diagonal matrix of the reciprocals of bootstrap variance estimates of the entries of $\sqrt n\,\widehat{\overline{\mathrm A}}_{j,g}$.\footnote{
  We obtain variance estimates using the nonparametric bootstrap: resample the $n$ units with replacement $B=200$ times and, in each resample, re-estimate $\widehat\beta$, $\Vhat_i$, the sieve regressions (with $L_g$ held at its value in the original sample) and the cohort averages.}
Then, we calculate the \emph{one-step} estimator (\Cref{rem:onestep}), which starts from the estimates with diagonal weights and uses the bootstrap covariance matrix of $(\widehat{\overline{\mathrm A}}_{0,g}',\widehat{\overline{\mathrm A}}_{1,g}',\widehat{\overline{\mathrm A}}_{2,g}')'$ as the block of cohort $g$ in $\widehat\Omega$ in \eqref{eq:one-step}, which is block diagonal across cohorts.

\Cref{tab:mc-trends} reports the bias, standard deviation (SD) and root mean squared error (RMSE) of the estimates of the time trends for $K=3$ (the highest power of the initial condition used in estimation).
With diagonal weights, the empirical bias of $\widehat\delta_r$ is small and vanishing as the sample size grows. Its standard deviation falls by a factor between $1.9$ and $2.3$ from $n=500$ to $n=4000$. %
The one-step estimator is much more precise. Its empirical biases are small, and for all sample sizes, its standard deviation is much smaller than that with diagonal weights, by a factor between $1.6$ and $2.7$ in D1 and between $3.0$ and $5.6$ in D2.

\begin{table}[htbp]
  \centering
  \caption{Time trend estimators $\widehat\delta_r$ with $K=3$}
  \label{tab:mc-trends}
  \medskip
  {\footnotesize \setlength{\tabcolsep}{4pt}
  \input{results/simulation/2026-nov/table2b}}
  \par\medskip
  \begin{minipage}{\textwidth}
    \footnotesize \emph{Notes:} Diagonal: \eqref{eq:delta-hat} with diagonal weights using bootstrap variance estimates. One-step: \eqref{eq:one-step}, updated from initial estimates using diagonal weights. 
    Bias, SD and RMSE are calculated from $R=200$ sample replications. The Monte Carlo standard error of a bias is $\mathrm{SD}/\sqrt{R}$.
  \end{minipage}
\end{table}

\begin{table}[htbp]
  \centering
  \caption{Estimators $\widehat{\mathrm{ATT}}(t,g)$ with $K=3$}
  \label{tab:mc-att-g23}
  \medskip
  {\footnotesize \setlength{\tabcolsep}{4pt}
  (a) Cohort $g=2$\par\smallskip
  \input{results/simulation/2026-nov/table3_2a}\par\bigskip
  (b) Cohort $g=3$\par\smallskip
  \input{results/simulation/2026-nov/table3_2b}}
  \par\medskip
  \begin{minipage}{\textwidth}
    \footnotesize \emph{Notes:} Diagonal and One-step as in \Cref{tab:mc-trends}. %
  \end{minipage}
\end{table}

\begin{table}[htbp]
  \centering
  \caption{Estimators $\widehat{\mathrm{ATT}}(t,g)$ with $K=3,g\in\{4,5\}$}
  \label{tab:mc-att-g45}
  \medskip
  {\footnotesize \setlength{\tabcolsep}{4pt}
  \input{results/simulation/2026-nov/table3_2c}}
  \par\medskip
  \begin{minipage}{\textwidth}
    \footnotesize \emph{Notes:} Diagonal and One-step estimators as in \Cref{tab:mc-trends}.
  \end{minipage}
\end{table}

\Cref{tab:mc-att-g23,tab:mc-att-g45} report the estimates of the eight target causal parameters $\mathrm{ATT}(t,g)$ using $K=3$.
With diagonal weights, the bias in $\widehat{\mathrm{ATT}}(t,g)$ is diminishing with sample size: none exceeds $0.043$ in absolute value at $n=4000$.
The one-step estimator has a smaller RMSE than the estimator using diagonal weights in all cases. At $n=4000$, the reduction is between $7\%$ and $46\%$ in D1 and between $21\%$ and $70\%$ in D2. %
Within a cohort, the estimates are less precise in later periods, because $\widehat\mu_\infty(t,g)$ in \eqref{eq:est-mu-infty} sums more estimated trends and moments as the horizon $t-g$ grows. %
The two targets $\mathrm{ATT}(3,2)$ and $\mathrm{ATT}(5,3)$ are estimated with the least precision.
Their counterfactual means involve the moments $\overline\mu_{j,t,g}$ with $t>2(g-1)$, which only enter the reduced-form coefficients when $J(\btt)=3$.

\begin{figure}[htbp]
  \centering
  \caption{RMSE of $\widehat{\mathrm{ATT}}(t,g)$ against $n$, on logarithmic scales: $K=3$}
  \label{fig:mc-rmse}
  \medskip
  \includegraphics[width=\textwidth]{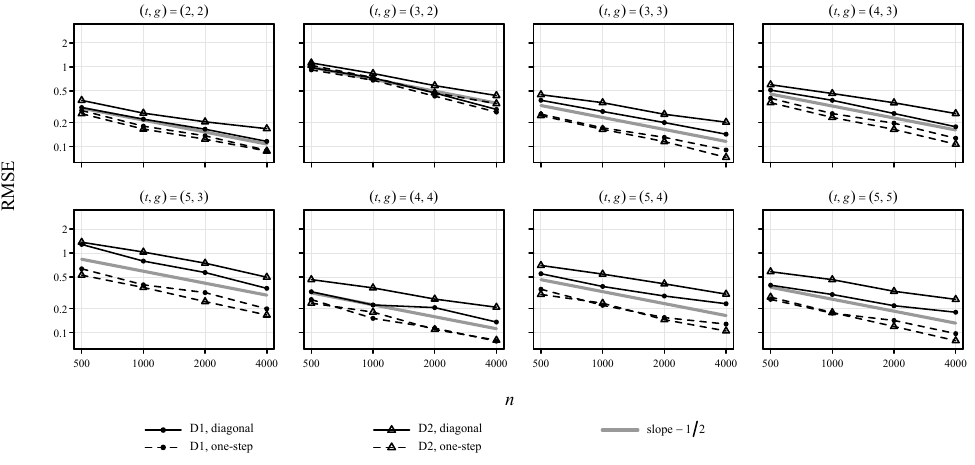}
  \par\medskip
  \begin{minipage}{\textwidth}
    \footnotesize \emph{Notes:} The RMSEs of \Cref{tab:mc-att-g23,tab:mc-att-g45}. Solid lines: diagonal weights; dashed lines: one-step; filled circles: D1; open triangles: D2. The gray line in each panel has slope $-1/2$, the $\sqrt n$ rate of \Cref{thm:att}.
  \end{minipage}
\end{figure}

\begin{figure}[htbp]
  \centering
  \caption{Sampling distributions of $\widehat{\mathrm{ATT}}(t,g)$ against the standard normal}
  \label{fig:mc-qq}
  {\small $K=3$, $n=4000$\par}
  \medskip
  \includegraphics[width=\textwidth]{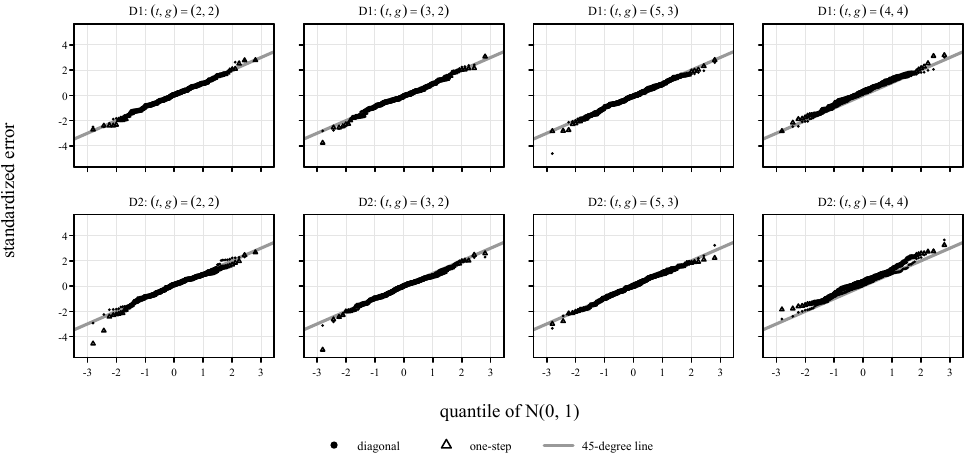}
  \par\medskip
  \begin{minipage}{\textwidth}
    \footnotesize \emph{Notes:} $R=200$ replications in each panel. Filled circles: diagonal weights; open triangles: one-step estimator. The standardized estimation error in a replication is $(\widehat{\mathrm{ATT}}(t,g)-\mathrm{ATT}(t,g))/\mathrm{SD}$, with SD the standard deviation of the $200$ estimates. The gray line is the 45-degree line. %
  \end{minipage}
\end{figure}

\Cref{fig:mc-rmse} plots the RMSEs in \Cref{tab:mc-att-g23,tab:mc-att-g45} against $n$ on logarithmic scales.
The least-squares slopes of these lines lie between $-0.39$ and $-0.60$ with diagonal weights and between $-0.46$ and $-0.60$ with the one-step estimator; the parametric rate corresponds to $-1/2$.
\Cref{fig:mc-qq} shows that the sampling distributions of the ATT estimators at $n=4000$ are close to the normal distribution.
Each panel sorts standardized estimation errors $(\widehat{\mathrm{ATT}}(t,g)-\mathrm{ATT}(t,g))/\mathrm{SD}$ from $R=200$ replications, where SD is the standard deviation of the estimates across the replications, and plots them against the matching quantiles of $\mathcal N(0,1)$. 
The points mostly align with the 45-degree line, which supports the asymptotic normality in \Cref{thm:att}. The exception is a small upward shift of the one-step estimates of $\mathrm{ATT}(4,4)$, which reflects their bias.

\vspace{.25cm}

In sum, with diagonal weights the estimator has small bias and converges at roughly the $\sqrt n$ rate of \Cref{thm:att} in both designs.
The one-step estimator is markedly more precise, cutting the RMSE of the ATT by $7\%$ to $70\%$ at $n=4000$, at the price of a small positive finite-sample bias for the late cohorts.

%% file: results/simulation/2026-nov/table2b.tex
\begin{tabular}{rrrrrrrrrrrrr}
\hline
 & \multicolumn{6}{c}{D1} & \multicolumn{6}{c}{D2} \\
\cline{2-7} \cline{8-13}
 & \multicolumn{3}{c}{Diagonal} & \multicolumn{3}{c}{One-step} & \multicolumn{3}{c}{Diagonal} & \multicolumn{3}{c}{One-step} \\
\cline{2-4} \cline{5-7} \cline{8-10} \cline{11-13}
$n$ & Bias & SD & RMSE & Bias & SD & RMSE & Bias & SD & RMSE & Bias & SD & RMSE \\ \hline
\multicolumn{13}{l}{$\delta_2 = 0.5$} \\
500 & 0.017 & 0.163 & 0.164 & 0.004 & 0.100 & 0.100 & 0.012 & 0.307 & 0.307 & -0.008 & 0.103 & 0.103 \\
1000 & -0.012 & 0.132 & 0.132 & 0.005 & 0.066 & 0.066 & -0.018 & 0.219 & 0.219 & 0.003 & 0.063 & 0.063 \\
2000 & -0.005 & 0.109 & 0.108 & 0.000 & 0.049 & 0.049 & -0.016 & 0.167 & 0.168 & 0.005 & 0.049 & 0.049 \\
4000 & -0.000 & 0.084 & 0.084 & 0.005 & 0.037 & 0.037 & -0.014 & 0.136 & 0.137 & -0.000 & 0.034 & 0.034 \\
\hline
\multicolumn{13}{l}{$\delta_3 = -0.3$} \\
500 & 0.023 & 0.238 & 0.238 & 0.034 & 0.133 & 0.137 & 0.002 & 0.418 & 0.417 & 0.008 & 0.122 & 0.122 \\
1000 & -0.022 & 0.174 & 0.175 & 0.025 & 0.096 & 0.099 & -0.043 & 0.315 & 0.317 & 0.010 & 0.081 & 0.081 \\
2000 & -0.005 & 0.158 & 0.158 & 0.014 & 0.071 & 0.072 & -0.028 & 0.245 & 0.246 & 0.008 & 0.055 & 0.055 \\
4000 & -0.002 & 0.103 & 0.103 & 0.019 & 0.047 & 0.051 & -0.020 & 0.205 & 0.205 & 0.004 & 0.037 & 0.037 \\
\hline
\multicolumn{13}{l}{$\delta_4=0.8$} \\
500 & 0.032 & 0.281 & 0.282 & 0.020 & 0.150 & 0.151 & 0.011 & 0.494 & 0.493 & 0.003 & 0.137 & 0.137 \\
1000 & -0.009 & 0.208 & 0.208 & 0.020 & 0.093 & 0.095 & -0.032 & 0.376 & 0.377 & 0.006 & 0.101 & 0.101 \\
2000 & -0.003 & 0.186 & 0.186 & 0.005 & 0.072 & 0.071 & -0.032 & 0.292 & 0.293 & 0.005 & 0.069 & 0.069 \\
4000 & -0.005 & 0.130 & 0.129 & 0.009 & 0.048 & 0.049 & -0.021 & 0.230 & 0.230 & -0.002 & 0.048 & 0.048 \\
\hline
\multicolumn{13}{l}{$\delta_5=-0.5$} \\
500 & 0.041 & 0.400 & 0.402 & 0.035 & 0.217 & 0.219 & -0.008 & 0.645 & 0.644 & 0.009 & 0.179 & 0.179 \\
1000 & -0.003 & 0.295 & 0.294 & 0.024 & 0.146 & 0.147 & -0.032 & 0.504 & 0.503 & 0.019 & 0.121 & 0.122 \\
2000 & 0.007 & 0.223 & 0.222 & 0.011 & 0.102 & 0.102 & 0.009 & 0.376 & 0.376 & 0.014 & 0.086 & 0.086 \\
4000 & -0.012 & 0.182 & 0.182 & 0.022 & 0.071 & 0.074 & -0.009 & 0.298 & 0.298 & 0.003 & 0.053 & 0.053 \\
\hline
\end{tabular}

%% file: results/simulation/2026-nov/table3_2a.tex
\begin{tabular}{rrrrrrrrrrrrr}
\hline
 & \multicolumn{6}{c}{D1} & \multicolumn{6}{c}{D2} \\
\cline{2-7} \cline{8-13}
 & \multicolumn{3}{c}{Diagonal} & \multicolumn{3}{c}{One-step} & \multicolumn{3}{c}{Diagonal} & \multicolumn{3}{c}{One-step} \\
\cline{2-4} \cline{5-7} \cline{8-10} \cline{11-13}
$n$ & Bias & SD & RMSE & Bias & SD & RMSE & Bias & SD & RMSE & Bias & SD & RMSE \\ \hline
\multicolumn{13}{l}{$(t,g)=(2,2)$, truth = 2.290} \\
500 & 0.006 & 0.308 & 0.308 & 0.020 & 0.282 & 0.282 & -0.018 & 0.379 & 0.379 & 0.002 & 0.258 & 0.257 \\
1000 & -0.003 & 0.220 & 0.220 & -0.020 & 0.179 & 0.179 & 0.022 & 0.261 & 0.262 & 0.001 & 0.165 & 0.165 \\
2000 & -0.004 & 0.164 & 0.164 & -0.010 & 0.136 & 0.136 & 0.012 & 0.204 & 0.203 & -0.009 & 0.123 & 0.123 \\
4000 & 0.006 & 0.116 & 0.115 & 0.001 & 0.089 & 0.089 & 0.012 & 0.167 & 0.167 & -0.002 & 0.088 & 0.087 \\
\hline
\multicolumn{13}{l}{$(t,g)=(3,2)$, truth = 2.790} \\
500 & 0.068 & 0.977 & 0.977 & 0.064 & 0.916 & 0.916 & -0.061 & 1.122 & 1.121 & -0.057 & 1.045 & 1.044 \\
1000 & 0.032 & 0.726 & 0.725 & -0.024 & 0.680 & 0.679 & 0.172 & 0.809 & 0.825 & 0.109 & 0.726 & 0.732 \\
2000 & -0.019 & 0.470 & 0.469 & -0.041 & 0.427 & 0.428 & 0.005 & 0.582 & 0.580 & -0.041 & 0.471 & 0.471 \\
4000 & 0.007 & 0.292 & 0.291 & -0.017 & 0.270 & 0.270 & -0.001 & 0.437 & 0.436 & -0.032 & 0.344 & 0.344 \\
\hline
\end{tabular}

%% file: results/simulation/2026-nov/table3_2b.tex
\begin{tabular}{rrrrrrrrrrrrr}
\hline
 & \multicolumn{6}{c}{D1} & \multicolumn{6}{c}{D2} \\
\cline{2-7} \cline{8-13}
 & \multicolumn{3}{c}{Diagonal} & \multicolumn{3}{c}{One-step} & \multicolumn{3}{c}{Diagonal} & \multicolumn{3}{c}{One-step} \\
\cline{2-4} \cline{5-7} \cline{8-10} \cline{11-13}
$n$ & Bias & SD & RMSE & Bias & SD & RMSE & Bias & SD & RMSE & Bias & SD & RMSE \\ \hline
\multicolumn{13}{l}{$(t,g)=(3,3)$, truth = 2.005} \\
500 & -0.029 & 0.379 & 0.380 & 0.040 & 0.252 & 0.254 & 0.027 & 0.446 & 0.446 & 0.081 & 0.230 & 0.244 \\
1000 & 0.021 & 0.274 & 0.275 & 0.000 & 0.171 & 0.171 & 0.034 & 0.353 & 0.354 & 0.044 & 0.158 & 0.164 \\
2000 & 0.002 & 0.200 & 0.199 & 0.008 & 0.130 & 0.130 & 0.022 & 0.253 & 0.253 & 0.018 & 0.114 & 0.115 \\
4000 & -0.001 & 0.142 & 0.142 & -0.002 & 0.090 & 0.090 & 0.007 & 0.202 & 0.201 & 0.009 & 0.072 & 0.073 \\
\hline
\multicolumn{13}{l}{$(t,g)=(4,3)$, truth = 2.505} \\
500 & -0.013 & 0.511 & 0.510 & 0.031 & 0.402 & 0.403 & 0.019 & 0.597 & 0.596 & 0.060 & 0.350 & 0.354 \\
1000 & -0.007 & 0.380 & 0.379 & -0.020 & 0.258 & 0.258 & 0.044 & 0.461 & 0.462 & 0.044 & 0.227 & 0.231 \\
2000 & -0.008 & 0.259 & 0.259 & 0.001 & 0.196 & 0.196 & 0.029 & 0.353 & 0.353 & 0.021 & 0.162 & 0.163 \\
4000 & 0.001 & 0.177 & 0.176 & -0.005 & 0.127 & 0.126 & 0.002 & 0.259 & 0.259 & 0.009 & 0.106 & 0.106 \\
\hline
\multicolumn{13}{l}{$(t,g)=(5,3)$, truth = 3.005} \\
500 & 0.008 & 1.288 & 1.285 & -0.025 & 0.636 & 0.635 & 0.008 & 1.373 & 1.369 & 0.035 & 0.528 & 0.528 \\
1000 & 0.036 & 0.795 & 0.793 & -0.053 & 0.396 & 0.399 & -0.025 & 1.033 & 1.031 & 0.012 & 0.370 & 0.369 \\
2000 & 0.021 & 0.571 & 0.570 & -0.027 & 0.318 & 0.319 & -0.010 & 0.749 & 0.747 & 0.013 & 0.246 & 0.246 \\
4000 & -0.011 & 0.361 & 0.360 & -0.017 & 0.199 & 0.199 & -0.043 & 0.497 & 0.498 & 0.002 & 0.167 & 0.166 \\
\hline
\end{tabular}

%% file: results/simulation/2026-nov/table3_2c.tex
\begin{tabular}{rrrrrrrrrrrrr}
\hline
 & \multicolumn{6}{c}{D1} & \multicolumn{6}{c}{D2} \\
\cline{2-7} \cline{8-13}
 & \multicolumn{3}{c}{Diagonal} & \multicolumn{3}{c}{One-step} & \multicolumn{3}{c}{Diagonal} & \multicolumn{3}{c}{One-step} \\
\cline{2-4} \cline{5-7} \cline{8-10} \cline{11-13}
$n$ & Bias & SD & RMSE & Bias & SD & RMSE & Bias & SD & RMSE & Bias & SD & RMSE \\ \hline
\multicolumn{13}{l}{$(t,g)=(4,4)$, truth 1.720} \\
500 & -0.012 & 0.327 & 0.327 & 0.073 & 0.251 & 0.260 & -0.028 & 0.464 & 0.464 & 0.082 & 0.220 & 0.235 \\
1000 & 0.010 & 0.223 & 0.223 & 0.055 & 0.141 & 0.151 & 0.025 & 0.365 & 0.365 & 0.053 & 0.174 & 0.181 \\
2000 & 0.010 & 0.207 & 0.206 & 0.038 & 0.108 & 0.114 & 0.031 & 0.263 & 0.264 & 0.041 & 0.102 & 0.109 \\
4000 & 0.008 & 0.136 & 0.136 & 0.020 & 0.076 & 0.078 & 0.017 & 0.208 & 0.208 & 0.029 & 0.075 & 0.080 \\
\hline
\multicolumn{13}{l}{$(t,g)=(5,4)$, truth 2.220} \\
500 & -0.039 & 0.550 & 0.550 & 0.055 & 0.347 & 0.351 & -0.015 & 0.701 & 0.699 & 0.058 & 0.297 & 0.302 \\
1000 & -0.014 & 0.381 & 0.380 & 0.054 & 0.214 & 0.220 & 0.020 & 0.545 & 0.544 & 0.034 & 0.232 & 0.234 \\
2000 & -0.018 & 0.289 & 0.289 & 0.031 & 0.152 & 0.155 & -0.034 & 0.410 & 0.411 & 0.028 & 0.143 & 0.145 \\
4000 & 0.026 & 0.230 & 0.231 & 0.017 & 0.127 & 0.128 & 0.002 & 0.306 & 0.305 & 0.028 & 0.101 & 0.105 \\
\hline
\multicolumn{13}{l}{$(t,g)=(5,5)$, truth 1.435} \\
500 & -0.026 & 0.395 & 0.395 & 0.077 & 0.251 & 0.262 & 0.024 & 0.584 & 0.583 & 0.091 & 0.265 & 0.279 \\
1000 & -0.014 & 0.302 & 0.301 & 0.049 & 0.169 & 0.176 & -0.001 & 0.465 & 0.464 & 0.043 & 0.174 & 0.179 \\
2000 & -0.015 & 0.218 & 0.218 & 0.027 & 0.140 & 0.142 & -0.036 & 0.330 & 0.331 & 0.017 & 0.118 & 0.119 \\
4000 & 0.020 & 0.180 & 0.180 & 0.025 & 0.094 & 0.097 & -0.005 & 0.262 & 0.262 & 0.015 & 0.078 & 0.079 \\
\hline
\end{tabular}

%% file: sections/05_conclusion.tex
\section{Conclusion} \label{sec:conclusion}

This paper estimates the average treatment effect of the treated, $\mathrm{ATT}(t,g)$, in staggered designs without parallel trends, when untreated outcomes follow a dynamic panel model with unit-specific persistence and fixed effects. Treatment timing may depend on this heterogeneity, an endogenous initial condition, and the treatment effects, but not on transitory shocks. With instruments for the initial condition, cross-moments of pre-treatment outcomes in short panels identify the time trends and the cohort-specific moments of persistence and fixed effects, and hence the counterfactual mean outcomes for treated cohorts.
Using control functions, the estimator has a closed form. It is root-$n$ consistent and asymptotically normal with $T$ fixed. Simulations show the estimator has small bias, with RMSE falling at roughly the root-$n$ rate.
For moderate sample sizes (e.g. $n=4000$), the estimator's sampling distribution is close to normal. %

There are at least two directions for extensions of the method in this paper. 
First, add time-varying covariates $X_{i,t}$ to the data-generating process of untreated outcomes in \eqref{eq:y0}. This requires additional conditions under which control functions can be constructed to provide the kind of exogenous variation exploited for identification in \Cref{th:identification}.
Second, generalize the additive fixed effect $\lambda_i$ in \eqref{eq:y0} to an interactive fixed effect structure $\lambda_i f_t$, where $f_t$ is an unobserved common factor.
In this case, the leading coefficients in the conditional reduced-form regression \Cref{lm:poly-structure} contain information about the latent factors as well. Identification would in general require an order condition that relates the length of pre-treatment window to the number of factors, as seen in the IFE literature reviewed in \Cref{sec:litreview}. I leave estimation and inference in these extended models for future research.

%% file: sections/A_appendix.tex
\section*{Appendix A. Proofs} \label{apx:A}

\setcounter{equation}{0}
\renewcommand{\theequation}{A.\arabic{equation}}
\renewcommand{\theHequation}{A.\arabic{equation}}

\begin{proof}[Proof of Lemma \ref{lm:ATT}]
Fix $t\in\mathcal T$ and $g\in\mathcal G$. By the reduced form of $\bm Y^{u,t}_i$ in (\ref{eq:red-y0}),
\begin{align} 
       \mathbb E(Y^u_{i,t} \ \vert \ G_i = g, Y_{i,0})   
       = & \; \mathbb E\left[\left.\bm{\Gamma}^t_{i,(t)}(\bm 1\lambda_i + \bm\delta^t) + \gamma_i^tY_{i,0} \ \right| \ G_i=g , Y_{i,0}\right] \label{eq:red-y0-3} \nonumber \\
       = & \; \mathbb E(\lambda_i\tsum^{t-1}_{r=0}\gamma_i^r + \tsum_{r=1}^t\delta_r\gamma_i^{t-r} + \gamma_i^tY_{i,0} \mid G_i=g,Y_{i,0} ),
\end{align}
where $\bm{\Gamma}^t_{i,(k)}$ denotes the $k$-th row in the $t$-by-$t$ matrix $\bm{\Gamma}_i^t$.  The first equality holds because 
\begin{align*}
     \mathbb E[\ \bm{\Gamma}^t_{i,(t)}\bm\varepsilon_i^t\ \vert \ G_i=g,Y_{i,0}\ ] 
      = & \ \mathbb E(\ \tsum_{r=1}^t\gamma_i^{t-r}\varepsilon_{i,r}\ \vert \ G_i=g, Y_{i,0}\ ) \\
      = & \ \mathbb E[\ \tsum_{r=1}^t\gamma_i^{t-r}\mathbb E(\varepsilon_{i,r}\vert\gamma_i, G_i=g, Y_{i,0}) \ \vert \ G_i = g, Y_{i,0}\ ] = 0 
\end{align*}
by the law of iterated expectations and \Cref{assn:A1}; 
the second equality holds because the $t$-th row in $ \bm{\Gamma}^t_i $ is $\bm{\Gamma}^t_{i,(t)} = (\gamma_i^{t-1},\gamma_i^{t-2},\ldots,\gamma_i,1)$.
The linearity of conditional expectations implies \eqref{eq:ATT-formula}, with $\gamma_i^0 = 1$.
\end{proof}

\vspace{.25cm}

\begin{proof}[Proof of \Cref{lm:CF-properties}]

\Cref{assn:A2}(ii) implies the fixed effects $(\gamma_i, \lambda_i)$ are independent of $Z_i$ conditional on $\xi_i$ and $G_i$.
By \Cref{assn:A2}(i), $Y_{i,0}=h(Z_i,\xi_i)$, so that conditional on $(\xi_i,G_i)$ the initial condition is a measurable function of $Z_i$ alone. The conditional independence established above therefore implies $(\gamma_i,\lambda_i)\perp Y_{i,0}\mid \xi_i, G_i$.
Combining this with the equivalence between ``conditioning on $(V_i,G_i)=(v,g)$'' and ``conditioning on $ (\xi_i,G_i)=(\mathrm q_{\,\xi\,|\,G=g}(v),g) $'' (as noted following \eqref{eq:defn-CF} in the text), we conclude that under \Cref{assn:A2}:
\begin{equation*} 
    (\gamma_i, \lambda_i) \perp Y_{i,0} \mid V_i, G_i,
\end{equation*}
which implies
\begin{equation*}
    \mathbb E(\lambda_i^\ell\gamma_i^s \mid Y_{i,0}, V_i, G_i = g) = \mathbb E(\lambda_i^\ell\gamma_i^s \mid V_i, G_i = g)
\end{equation*}
for all $g \in \mathcal G$ and non-negative integers $\ell,s$.
\end{proof}

\begin{proof}[Proof of \Cref{lm:poly-structure}]
We first establish (\ref{eq:CF-mean-zero}) and (\ref{eq:CF-indep}) stated in \Cref{sec:identification}. 
Under \Cref{assn:A2}, $Y_{i,0}=h(Z_i,\xi_i)$ and $V_i=F_{\xi\,|\,G=G_i}(\xi_i)$ are functions of $(Z_i,\xi_i,G_i)$. Hence the random vector $(\gamma_i, \lambda_i, Y_{i,0}, V_i, G_i)$ is measurable with respect to the $\sigma$-algebra generated by $(\gamma_i, \lambda_i, Z_i, \xi_i, G_i)$. \Cref{assn:A3}(i) gives $\mathbb{E}(\varepsilon_{i,t} \mid \gamma_i, \lambda_i, Z_i, \xi_i, G_i) = 0$. Then \eqref{eq:CF-mean-zero} holds by the law of iterated expectations.

Next, let $\varphi_{i,g}\equiv \varphi(\lambda_i,\gamma_i,\bm\varepsilon_i^{g-1})$. Under Assumptions~\ref{assn:A2} and \ref{assn:A3},
\begin{align*}
    \mathbb E[\varphi(\lambda_i,\gamma_i,\bm\varepsilon_i^{g-1}) \mid Y_{i,0}, V_i, G_i=g]
    = & \ \mathbb E[\ \mathbb E(\varphi_{i,g}\mid \lambda_i, \gamma_i, Y_{i,0}, V_i, G_i = g )\mid Y_{i,0},V_i,G_i = g ] \\
    = & \ \mathbb E[\ \mathbb E(\varphi_{i,g}\mid \lambda_i, \gamma_i, V_i, G_i=g )\mid Y_{i,0},V_i,G_i=g] \\
    = & \ \mathbb E[\mathbb E(\varphi_{i,g}\mid \lambda_i, \gamma_i, V_i, G_i=g )\mid V_i,G_i=g] \\
    = & \ \mathbb E(\varphi_{i,g}\mid V_i, G_i=g),
\end{align*}
where the first equality is due to the law of iterated expectations, the second due to \Cref{assn:A3}(ii), and the third due to the conditional independence $(\gamma_i,\lambda_i)\perp Y_{i,0}\mid V_i,G_i$ established in the proof of \Cref{lm:CF-properties}; the last is again the law of iterated expectations. 
The second equality also uses $Y_{i,0}=h(Z_i,\xi_i)$ and the equivalence of ``conditioning on $(V_i,G_i)$'' and ``conditioning on $(\xi_i, G_i)$'' under \Cref{assn:A2}.

\medskip

\noindent \textbf{(The polynomial structure of $m_g$.)}
Fix $g\in\mathcal G$, integers $s,K>0$, and $\btt=\{\tilde t_1,\ldots,\tilde t_{J(\btt)}\}\in\mathcal I_g(s;K)$, so that $\tilde t_j\in\{1,\ldots,g-1\}$ for all $j$ and $\sum_{j=1}^{J(\btt)} \tilde t_j = s$.
Conditional on $G_i=g$, the observed outcome in any pre-treatment period $\tilde t_j$ coincides with the untreated potential outcome. By the reduced form in (\ref{eq:red-y0}),
\[
    Y_{i,\tilde t_j} = Y_{i,\tilde t_j}^u = \gamma_i^{\tilde t_j} Y_{i,0} + \psi_{i,\tilde t_j},
\]
where $\psi_{i,t}\equiv\lambda_i(\sum_{r=0}^{t-1}\gamma_i^r)+\sum_{r=1}^{t}\delta_r\gamma_i^{t-r}+\sum_{r=1}^{t}\gamma_i^{t-r}\varepsilon_{i,r}$ is a function of the fixed effects $(\gamma_i,\lambda_i)$, the time trends, and the time-varying errors. Therefore,
\[
    m_g(Y_{i,0},V_i;\btt) = \mathbb E\left[\tprod_{j=1}^{J(\btt)}\bigl(\gamma_i^{\tilde t_j} Y_{i,0} + \psi_{i,\tilde t_j}\bigr)\ \big|\ Y_{i,0},\, V_i,\, G_i=g\right].
\]

Expanding the product over all subsets $\mathcal J_0\subseteq\mathcal J(\btt)\equiv\{1,\ldots,J(\btt)\}$:
\begin{equation}\label{eq:expand_JM}
    \prod_{j=1}^{J(\btt)}\bigl(\gamma_i^{\tilde t_j} Y_{i,0} + \psi_{i,\tilde t_j}\bigr) = \sum_{\mathcal J_0\subseteq\mathcal J(\btt)} \left(\prod_{j\in\mathcal J_0}\gamma_i^{\tilde t_j} Y_{i,0}\right)\left(\prod_{j'\in\mathcal J(\btt)\setminus\mathcal J_0}\psi_{i,\tilde t_{j'}}\right).
\end{equation}
The mean of each summand on the right-hand side of (\ref{eq:expand_JM}) given $Y_{i,0},V_i$ and $G_i=g$ is
\begin{equation*}
    \mathbb E\bigg[ \underbrace{\gamma_i^{\left(\tsum\nolimits_{j\in\mathcal J_0}\tilde t_j\right)} \cdot \prod\nolimits_{j' \in \mathcal{J}(\btt)\setminus\mathcal J_0} \psi_{i,\tilde t_{j'}} }_{\varphi_{i}(\btt,\mathcal J_0)} \bigg| \ Y_{i,0},V_i,G_i=g \bigg]Y_{i,0}^{|\mathcal J_0|} \ = \ \mathbb E[\varphi_{i}(\btt,\mathcal J_0)\mid V_i,G_i=g] Y_{i,0}^{|\mathcal J_0|},
\end{equation*}
where $\varphi_{i}(\btt,\mathcal J_0)$ is determined by $\{\lambda_i,\gamma_i,\bm\varepsilon_i^{g-1}\}$ and $\bm\delta^{g-1}$ because by construction $\tilde t_j\leq g-1$ for all $j$ and $\btt\in\mathcal I_g(s;K)$, so that each $\psi_{i,\tilde t_j}$ involves only $\varepsilon_{i,r}$ and $\delta_r$ with $r\leq g-1$.
The equality above holds because, by \eqref{eq:CF-indep} established above, any function of $(\lambda_i,\gamma_i,\bm\varepsilon_i^{g-1})$ is mean independent of $Y_{i,0}$ given $(V_i,G_i)$ under Assumptions~\ref{assn:A2} and \ref{assn:A3}. (We maintain that each summand on the right-hand side of \eqref{eq:expand_JM} has a finite mean given $G_i=g$; this holds, for instance, if $\gamma_i^{t}Y_{i,0}$ and $\psi_{i,t}$ have finite $K$-th absolute moments given $G_i=g$ for every $t\le g-1$.) %

Summing over the terms with the same power of $Y_{i,0}$, we get
\[
    m_g(Y_{i,0},V_i;\btt) = \tsum_{j=0}^{J(\btt)}\alpha_{g,j}(V_i;\btt)\, Y_{i,0}^{j},
\]
where
\begin{equation} \label{eq:general_def_alpha}
    \alpha_{g,j}(V_i;\btt) = \sum_{\{\mathcal J_0:\ |\mathcal J_0|=j\}} \mathbb E\left[\varphi_{i}(\btt,\mathcal J_0)\ \big|\ V_i, G_i=g\right].
\end{equation}
This establishes the (conditional) polynomial structure of the $\btt$-th order conditional mixed moments of pre-treatment outcomes. %
 
\medskip\noindent
\textbf{(Leading coefficient $\alpha_{g,J(\btt)}$.)}
The unique subset $\mathcal J_0\subseteq \mathcal J(\btt)$ with $|\mathcal J_0|=J(\btt)$ is $\mathcal J_0=\mathcal J(\btt)$. Hence, by (\ref{eq:general_def_alpha}),
\[
    \alpha_{g,J(\btt)}(V_i;\btt) = \mathbb E\left(\gamma_i^{\sum_{j=1}^{J(\btt)} \tilde t_j}\ \bigg|\ V_i, G_i=g\right) = \mu_{\gamma^s}(V_i,g).
\]
 
\medskip
\noindent \textbf{(Second leading coefficient $\alpha_{g,J(\btt)-1}$.)}
There are $J(\btt)$ subsets $\mathcal J_0$  with $|\mathcal J_0|=J(\btt)-1$; each takes the form of $\mathcal J_0 = \mathcal J(\btt)\setminus\{j\}$ for some $j\in\{1,\ldots,J(\btt)\}$.
For each such subset,
\[
    \varphi_{i}(\btt,\mathcal J(\btt)\setminus\{j\}) = \gamma_i^{s-\tilde t_j}\,\psi_{i,\tilde t_j},
\]
because $\sum_{\ell\neq j}\tilde t_\ell = s - \tilde t_j$. Therefore, by (\ref{eq:general_def_alpha}),
\begin{align}
    \alpha_{g,J(\btt)-1}(V_i;\btt) & = \, \tsum\nolimits_{j=1}^{J(\btt)} \mathbb{E}\left( \gamma_{i}^{s-\tilde t_{j}} \psi_{i,\tilde t_{j}} \bigg| V_{i}, G_{i}=g \right) \nonumber \\
    & = \, \tsum_{j=1}^{J(\btt)}\mathbb E\left(\tsum_{r=0}^{\tilde t_j-1}\lambda_i\gamma_i^{s-\tilde t_j+r} + \tsum_{r=1}^{\tilde t_j}\delta_r\gamma_i^{s-r}\ \bigg|\ V_i, G_i=g\right). \nonumber
\end{align}
The second equality above holds because of the mean independence established in \eqref{eq:CF-mean-zero} under Assumptions~\ref{assn:A2} and \ref{assn:A3}(i). %
Consequently, every term involving $\varepsilon_{i,r}$ in $\mathbb E(\gamma_i^{s-\tilde t_j}\psi_{i,\tilde t_j}\mid V_i,G_i=g)$ vanishes, because $\gamma_i^{s-\tilde t_j}\psi_{i,\tilde t_j}$ is linear in $\bm\varepsilon_i^{\tilde t_j}$.\footnote{
    Products of two or more $\psi_{i,\tilde t_{j'}}$, which arise in $\alpha_{g,j}$ for $j\leq J(\btt)-2$, do carry non-vanishing cross-moments in $\bm\varepsilon_i^{g-1}$. This is why \Cref{lm:poly-structure} characterizes only the two leading coefficients.}

Separating the term $r=\tilde t_j-1$ from the first sum (which contributes $\mu_{\lambda\gamma^{s-1}}(V_i,g)$ for each $j$) leads to:
\[
   \alpha_{g,J(\btt)-1}(V_i;\btt) = J(\btt)\,\mu_{\lambda\gamma^{s-1}}(V_i,g) + \underbrace{\tsum_{j=1}^{J(\btt)}\left[\tsum_{r=0}^{\tilde t_j-2}\mu_{\lambda\gamma^{s-\tilde t_j+r}}(V_i,g) + \tsum_{r=1}^{\tilde t_j}\delta_r\,\mu_{\gamma^{s-r}}(V_i,g)\right]}_{\mathcal L_{g,s-1}(V_i;\btt)}.
\]
The derivation above applies to every $\btt\in\mathcal I_g(s;K)$: when $J(\btt)=1$ with $\btt = \{s\}$, the unique subset with $|\mathcal J_0|=J(\btt)-1$ is $\mathcal J_0=\emptyset$, so that $\varphi_i(\btt,\emptyset)=\psi_{i,s}$ and the same expression obtains.

If $J(\btt)\geq 2$, then $\tilde t_j\leq \min\{s-1,g-1\}$ for all $j$, so $\mathcal L_{g,s-1}$ involves only $\mu_{\gamma^\tau}$ and $\mu_{\lambda\gamma^{\tau-1}}$ with $\tau\leq s-1$, and time trends $\delta_r$ with $r\leq g-1$.
If instead $J(\btt)=1$, i.e., $\btt=\{s\}$ with $s\leq g-1$, the moment terms in $\mathcal L_{g,s-1}$ are still of order $\tau\leq s-1$, but its time-trend sum reaches $\delta_s\,\mu_{\gamma^0}=\delta_s$. %
(When $\tilde t_j=1$, $\tsum\nolimits_{r=0}^{\tilde t_j-1}\lambda_i\gamma_i^{s-\tilde t_j+r}=\lambda_i\gamma_i^{s-1}$. Hence the first inner sum in $\mathcal L_{g,s-1}(\cdot;\btt)$ is empty for such $j$. Also, with $\delta_1=0$, the corresponding time-trend term vanishes.)
\end{proof}

\vspace{.25cm}

\begin{proof}[Proof of \Cref{th:identification}]
Fix $g\in\mathcal G$. We prove the claim by induction on $s\ge 1$. This requires two stages.

\noindent\textbf{Stage 1 (pre-treatment induction).} We induct on $s\in\{1,2,\ldots,g-1\}$ to identify $\bm\delta^{g-1}$ together with $\{\mu_{\gamma^\tau}(\cdot,g),\mu_{\lambda\gamma^{\tau-1}}(\cdot,g):\tau=1,\ldots,g-1\}$.

\smallskip
\noindent\emph{Base case ($s=1$).} For $\btt=\{1\}\in\mathcal I_g(1)$, $m_g(Y_{i,0},V_i;\{1\})=\alpha_{g,1}(V_i;\{1\})Y_{i,0}+\alpha_{g,0}(V_i;\{1\})$ is linear in $Y_{i,0}$ given $(V_i,G_i=g)$. (Recall the location normalization $\delta_1=0$.) 
Under \Cref{assn:A4}, we recover $\alpha_{g,1}(\cdot;\{1\})=\mu_\gamma(\cdot,g)$ and $\alpha_{g,0}(V_i;\{1\})=\mu_\lambda(V_i,g)$ from a regression of $Y_{i,1}$ on $Y_{i,0}$ conditional on $(V_i,G_i=g)$. 

\smallskip
\noindent\emph{Inductive step.} Fix $ 2 \le s \le g-1 $. Assume $\{\mu_{\gamma^\tau}(\cdot,g),\mu_{\lambda\gamma^{\tau-1}}(\cdot,g)\}_{\tau=1}^{s-1}$ and $\{\delta_\tau\}_{\tau=1}^{s-1}$ are known. 
Under \Cref{assn:A4}, the reduced-form coefficients $\{\alpha_{g,j}(\cdot;\btt):j=0,1,\ldots,J(\btt)\}$ are identified from the mixed moments of pre-treatment observed outcomes $m_g(Y_{i,0},V_i;\btt)$ for any $\btt\in\mathcal I_g(s)$. 
Pick any $\btt\in\mathcal I_g(s)$ with $J(\btt)\ge 2$ (e.g., $\btt=\{1,s-1\}$ with $J(\btt)=2$). 
Recall by \Cref{lm:poly-structure}, $\alpha_{g,J(\btt)}(\cdot;\btt)=\mu_{\gamma^s}(\cdot,g)$, which identifies $\mu_{\gamma^s}(\cdot,g)$, and
\( \alpha_{g,J(\btt)-1}(\cdot;\btt)=J(\btt)\,\mu_{\lambda\gamma^{s-1}}(\cdot,g)+\mathcal L_{g,s-1}(\cdot;\btt) \),
where $\mathcal L_{g,s-1}$ depends only on structural parameters already known under the inductive hypothesis; hence $\mu_{\lambda\gamma^{s-1}}(\cdot,g)$ is identified. 
Moreover, when $\btt=\{s\}$ (so that $J(\btt)=1$), the equation \eqref{eq:aJm1} gives the intercept
\[
    \alpha_{g,0}(\cdot;\{s\}) = \mu_{\lambda\gamma^{s-1}}(\cdot,g) + \mathcal L_{g,s-1}(\cdot;\{s\}) =\tsum_{r=0}^{s-1}\mu_{\lambda\gamma^r}(\cdot,g)+\tsum_{r=1}^{s}\delta_r\,\mu_{\gamma^{s-r}}(\cdot,g),
\]
where the only unknown parameter on the right-hand side is $\delta_s$. This identifies $\delta_s$.

Induction in Stage 1 then identifies $\{\mu_{\gamma^\tau}(\cdot,g),\mu_{\lambda\gamma^{\tau-1}}(\cdot,g),\delta_\tau\}_{\tau=1}^{g-1}$.

\medskip
\noindent\textbf{Stage 2 (post-treatment induction).} Take $\bm\delta^{g-1}$ as identified and known from Stage 1 induction. Construct a \emph{new} induction with a \emph{new} hypothesis to identify the higher-order mixed moments of fixed effects, i.e., $\{\mu_{\gamma^s}(\cdot,g),\mu_{\lambda\gamma^{s-1}}(\cdot,g)\}$ for $s=g,g+1,\ldots,K(g-1)$. (For $g=\infty$, read $g$ as $T+1$ in these ranges of $s$, in line with the convention $g-1\equiv T$.)

\smallskip
\noindent \emph{New base case ($s=g-1$).} Stage~1 identifies $\{\mu_{\gamma^\tau}(\cdot,g),\mu_{\lambda\gamma^{\tau-1}}(\cdot,g)\}$ for $\tau=1,2,\ldots,g-1$.

\smallskip
\noindent \emph{New inductive step.} Fix $s$ with $g\le s\le K(g-1)$. Assume $\{\mu_{\gamma^\tau}(\cdot,g),\mu_{\lambda\gamma^{\tau-1}}(\cdot,g)\}_{\tau=1}^{s-1}$ are known. (To reiterate, in this induction in Stage 2, the pre-treatment trends $\bm\delta^{g-1}$ are fixed and known.) 
The inductive proof in Stage 2 does \emph{not} assume knowledge of $\delta_\tau$ with $\tau\ge g$. 

Pick any $\btt\in\mathcal I_g(s)$. Since $s\ge g$ and $ \tilde t_j \le g-1$ for every $j$ by definition of $\mathcal I_g(s)$, we have $J(\btt)\ge 2$. Again, recall from \Cref{lm:poly-structure} that
\( \alpha_{g,J(\btt)}(\cdot;\btt)=\mu_{\gamma^s}(\cdot,g) \), and 
\( \alpha_{g,J(\btt)-1}(\cdot;\btt)=J(\btt)\,\mu_{\lambda\gamma^{s-1}}(\cdot,g)+\mathcal L_{g,s-1}(\cdot;\btt) \).
By construction of $\mathcal I_g(s)$, the time trends in $\mathcal L_{g,s-1}$ involve only $\delta_r$ with $r\le g-1$, all known from Stage~1; the remaining terms are $\mu_{\gamma^\tau},\mu_{\lambda\gamma^{\tau-1}}$ with $\tau\le s-1$, all known under the new inductive hypothesis in Stage 2. Hence $\mu_{\gamma^s}(\cdot,g)$ and $\mu_{\lambda\gamma^{s-1}}(\cdot,g)$ are identified. The induction terminates at $s=K(g-1)$, beyond which $\mathcal I_g(s)$ is empty.\footnote{
    Recall that $\mathcal I_g(s)$ is defined with the parameter $K$ introduced in \Cref{assn:A4}, which is suppressed in notation.}

\medskip

\noindent\textbf{Trends $\delta_s$ for $s\ge g$.} Applying Stage~1 to any cohort $g'\in\mathcal G$ with $g'>s$ identifies $\delta_s$. Since $\Pr\{G_i=g'\}>0$ for every $g'\in\mathcal G$ and $\mathcal G$ contains the never-treated cohort $g'=\infty$ (with $g'-1\equiv T$), Stage~1 applied to $g'=\infty$ identifies the entire vector $\bm\delta^T\equiv (\delta_1,\ldots,\delta_T)'$. 
\end{proof}

%% file: sections/B_appendix.tex
\section*{Appendix B. Asymptotic Distribution of $\widehat{\mathrm{ATT}}(t,g)$}

\setcounter{equation}{0}
\renewcommand{\theequation}{B.\arabic{equation}}
\renewcommand{\theHequation}{B.\arabic{equation}}

\setcounter{lemma}{0}
\renewcommand{\thelemma}{B\arabic{lemma}}
\renewcommand{\theHlemma}{B\arabic{lemma}}

\setcounter{corollary}{0}
\renewcommand{\thecorollary}{B\arabic{corollary}}
\makeatletter
\@ifundefined{theHcorollary}%
  {\newcommand{\theHcorollary}{B\arabic{corollary}}}%
  {\renewcommand{\theHcorollary}{B\arabic{corollary}}}
\makeatother

The sample consists of i.i.d.\ observations $\{Y_{i,0}, Y_{i,1}, \ldots, Y_{i,T}, \Zi, G_i\}_{i=1}^{n}$, with $Y_{i,t} \in \mathbb{R}$, $\Zi \in \mathbb{R}^{\dz}$, and $G_i \in \mathcal{G}$.
Fix a treatment cohort $g \in \mathcal{G}$ with $p_g \equiv \Pr\{G_i = g\} > 0$.
With  $\Ng / n \to p_g > 0$ a.s., the cohort sample size $\Ng$ is of order $n$ with probability one.
The sieve-level objects in this appendix are defined for a cohort $g\in\mathcal G$ and a multiset $\bt\in\mathcal Q_g$, both held fixed. Throughout this appendix we maintain Assumptions~\ref{assn:A2p}, \ref{assn:A3} and \ref{assn:A4}, so that $V_i\equiv\xi_i$ and the polynomial structure of \Cref{lm:poly-structure} holds. 

Stacking the estimated coefficient functions $\widehat\alpha_{g,J(\bt)}(\cdot\,;\bt)$ and $\widehat\alpha_{g,J(\bt)-1}(\cdot\,;\bt)$ over $\bt\in\mathcal Q_g$, pointwise in $v$, gives $\widehat{\mathrm A}_{1,g}(\cdot)$ and $\widehat{\mathrm A}_{2,g}(\cdot)$ of \Cref{sec:est-rfc}. %
The vector $\overline{\mathbf A}$ of \Cref{rem:onestep} stacks the cohort averages $\overline{\mathrm A}_{j,g}$, $j\in\{0,1,2\}$, over the cohorts $g\in\mathcal G$. We sometimes write $J\equiv J(\bt)$ when there is no ambiguity given the context.

\subsection*{B1. Notation and definitions} 
With $W_i(\bt)$ and $Y_i(\bt)$ as defined in the main text, let
    \[ X_i(\bt)\;\equiv\;W_i(\bt)\otimes \pLn(V_i)\in\mathbb R^{K_n},\;\text{ where } K_n\equiv (J(\bt)+1) L_n. \]
For $j \in \{0,1,\dots,J(\bt)\}$, let $e_j\in\R^{J(\bt)+1}$ denote the unit vector whose \emph{$(j+1)$-th} component is $1$ while all other components are $0$.
Define a block-selector
    \[ E_j\;\equiv\;e_j^{\prime}\otimes \mathrm I_{L_n}\in\R^{L_n\times K_n},\]
which extracts $\mathrm b_j\in\R^{L_n}$ from a partitioned vector $\mathrm b=(\mathrm b_0^{\prime},\dots,\mathrm b_J^{\prime})^{\prime}\in\R^{K_n}$, i.e., $E_j\mathrm b=\mathrm b_j$.
Define
    \[ u_i(\bt)\;\equiv\;Y_i(\bt)-m_g(Y_{i,0},V_i;\bt),\]
where $\E[u_i(\bt)\mid Y_{i,0},V_i,G_i=g]=0$ by construction.
Let
    \begin{align*}
        \Om(\bt)\;\equiv & \;\E[\,X_i(\bt) X_i(\bt)^{\prime}\mid G_i=g\,],\\
        \Sigma_g(v;\bt)\;\equiv & \;\E[W_i(\bt)W_i(\bt)^{\prime}\mid V_i=v,G_i=g],
    \end{align*}
and
    \[ \mathrm{a}_g^{*}(\bt)\;\equiv\;\arg\min_{\ma\,\in\,\R^{K_n}}\E\!\left([\,m_g(Y_{i,0},V_i;\bt)-X_i(\bt)^{\prime}\ma\,]^{2}\,\Big|\, G_i=g\right). \]
Write $\mathrm{a}_g^{*} \equiv (\mathrm{a}_{g,0}^{*\prime},\dots,\mathrm{a}_{g,J(\bt)}^{*\prime})^{\prime}$, with $\mathrm{a}_{g,j}^{*}\in\R^{L_n}$ for each $j=0,1,\ldots,J(\bt)$, so that the sieve approximation to $m_g$ is
    \[m_g^{*}(Y_{i,0},V_i\;;\bt)\equiv X_i(\bt)^{\prime}\mathrm{a}_g^{*}=\tsum_{j=0}^{J(\bt)}Y_{i,0}^{j}\,\alpha_{g,j}^{*}(V_i;\bt),\]
where
    \[ \alpha_{g,j}^{*}(v;\bt)\;\equiv\;\pLn(v)^{\prime}\mathrm{a}_{g,j}^{*}(\bt).\]

Define an \emph{infeasible} (oracle) sieve OLS estimator
\begin{equation*}
    \widehat{\mathrm a}_g^o(\bt)\;\equiv\;\bigl(\hOmo\bigr)^{-1}\,\widehat Q^o,
\end{equation*}
where $ \hOmo\;\equiv\;\tfrac{1}{n_g}\tsum_{\{i:G_i=g\}}X_i(\bt)X_i(\bt)^{\prime} $ and $ \widehat Q^o\;\equiv\;\tfrac{1}{n_g}\tsum_{\{i:G_i=g\}}X_i(\bt)\,Y_i(\bt) $.  

The \emph{feasible} sieve OLS estimator $\widehat{\mathrm a}_g(\bt)$, which uses the generated regressor $\widehat{X}_i(\bt)\equiv W_i(\bt)\otimes\pLn(\hV_i)$ in place of $X_i(\bt)$, and the implied estimator $\widehat{\alpha}_{g,j}(v;\bt)=\pLn(v)^{\prime}\widehat{\mathrm a}_{g,j}(\bt)$ are defined in the main text. We write
\[ \hOm\;\equiv\;\tfrac{1}{n_g}\tsum_{\{i:G_i=g\}}\widehat{X}_i(\bt)\widehat{X}_i(\bt)^{\prime}, \]
for its feasible Gram matrix, so that $\widehat{\mathrm a}_g(\bt)=\hOm^{-1}\bigl(\tfrac{1}{n_g}\tsum_{\{i:G_i=g\}}\widehat{X}_i(\bt)Y_i(\bt)\bigr)$. 
(Note that the Gram matrices $\Om(\bt)$, $\hOmo$ and $\hOm$, which carry the cohort subscript, are unrelated to the asymptotic variance $\Omega$ of $\widehat{\overline{\mathbf A}}$ in \Cref{rem:onestep} and to its estimate $\widehat\Omega$.)

Define $\dot{h}_{0,i}\equiv\nabla_{\beta}h_{0}(Z_i;\bzero)$ under \Cref{assn:A2p}.

\paragraph{Notation for the minimum-distance step.}
Let $\overline{\mathbf A}$ be defined as in \Cref{rem:onestep}, and
\[
    \theta\;\equiv\;\bigl(\,\{\overline{\mathrm M}_{j,g'}\}_{j\in\{0,1,2\},\,g'\in\mathcal G},\;\dtil^{\,T}\,\bigr),
\]
with true value $\theta_0$. 
Let $\widehat{\overline{\mathbf A}}$ and $\widehat\theta$ collect the estimates \eqref{eq:Abar-hat} and \eqref{eq:M1-hat}, \eqref{eq:delta-hat}, \eqref{eq:M2-hat-final}, respectively. 
We write $\dtil_0^{\,T}$ for the true time trends and $\delta_{0,r}$ for their entries.\footnote{
    These are $\dtil^{\,T},\delta_r$ in the main text. The subscript $0$ marks the true value; $\dtil^{\,T}$ denotes a generic value.}
For a matrix $\mathrm C$ with full column rank and a symmetric positive-definite matrix $\Xi$ of conformable dimension, let
\[
    \mathrm C^{+}(\Xi)\;\equiv\;(\mathrm C'\,\Xi\,\mathrm C)^{-1}\mathrm C'\,\Xi,
    \qquad\text{so that}\qquad \mathrm C^{+}(\Xi)\,\mathrm C=\mathrm I,
\]
and let $\mathrm H_g(\Xi)\equiv\Xi-\Xi\,\cg{2}\,(\cg{2}'\,\Xi\,\cg{2})^{-1}\cg{2}'\,\Xi$ be the weighted annihilator of $\cg{2}$, which satisfies $\mathrm H_g(\Xi)\,\cg{2}=0$. 

In this notation, $\widehat{\overline{\mathrm M}}_{j,g}=\mathrm C_{1,g}^{+}(\widehat\Xi_{j,g})\,\widehat{\overline{\mathrm A}}_{j,g}$ for $j\in\{0,1\}$, $\widehat{\overline{\mathrm M}}_{2,g}=\mathrm C_{2,g}^{+}(\widehat\Xi_{2,g})\bigl(\widehat{\overline{\mathrm A}}_{2,g}-\widehat{\overline{\mathrm B}}_{g}\mathrm S_g\widehat{\bm\delta}{}^{T}\bigr)$, and the weighted annihilator in \eqref{eq:delta-hat} is $\widehat{\mathrm H}_{g}=\mathrm H_g(\widehat\Xi_{2,g})$. %
Let $\Xi_{j,g}$ denote the probability limits of the weights in \Cref{ass:weightmat}. 
Write \( \mathrm H_g\;\equiv\;\mathrm H_g(\Xi_{2,g})\) and, for $g\neq2$, $\mathrm K_g\equiv\mathrm S_g'\,\obg'\,\mathrm H_g$; and let
\begin{equation} \label{eq:Psi}
    \Psi\;\equiv\;\tsum_{g'\in\mathcal G\setminus\{2\}} p_{g'}\;\mathrm S_{g'}'\,\overline{\mathrm B}_{g'}'\,\mathrm H_{g'}\,\overline{\mathrm B}_{g'}\,\mathrm S_{g'}
\end{equation}
be the probability limit of the matrix inverted in \eqref{eq:delta-hat}. %

By construction, each component of $\bg$ is a known non-negative integer times one component of $\mg{1}(\cdot)$, or times the constant $\mu_{\gamma^0}\equiv1$; so $\bg(\cdot\,;\mg{1})$ is affine in $\mg{1}(\cdot)$ with constant coefficients. As in \Cref{sec:md}, we write $\bg(\mathrm m)$ for the same matrix with a generic vector $\mathrm m=(\mathrm m_1,\ldots,\mathrm m_{T_g})'\in\mathbb R^{T_g}$ in place of $\mg{1}(\cdot)$, with $\mathrm m_0\equiv1$, so that $\bg(\cdot\,;\mg{1})=\bg(\mg{1}(\cdot))$.

For $\dtil^{\,T}\in\R^{T-1}$ and $g\neq2$, let $\mathrm D_g(\dtil^{\,T})\equiv\partial\bigl[\mathrm B_g(\mg{1})\,\mathrm S_g\dtil^{\,T}\bigr]/\partial\mg{1}'$, the $|\mathcal Q_g|\times T_g$ Jacobian of the time-trend term of \eqref{eq:stack2} with respect to $\mg{1}$. Since $\mathrm B_g(\cdot)$ is affine with constant coefficients by \eqref{eq:B-entry}, $\mathrm D_g(\dtil^{\,T})$ is linear in $\dtil^{\,T}$ and free of $\mg{1}$, and
\begin{equation} \label{eq:Dg}
    \mathrm B_g(\mg{1})\,\mathrm S_g\,\dtil^{\,T}\;=\;\mathrm B_g(0)\,\mathrm S_g\,\dtil^{\,T}+\mathrm D_g(\dtil^{\,T})\,\mg{1},
\end{equation}
where $\mathrm B_g(0)$ keeps the constant entries of $\mathrm B_g$ and replaces every entry that involves an element of $\mg{1}$ with zero.
We write $\mathrm D_g\equiv\mathrm D_g(\dtil_0^{\,T})$. For $g=2$, $\mathrm B_2$, $\mathrm S_2$ and $\mathrm D_2$ are empty, and the terms containing them are absent below.

\paragraph{Norms on functions, vectors and matrices.}
For a measurable function $f$ of $V_i$, define a \emph{cohort-specific $L^2$ norm}:
\[ \norm{f}_{2,g}\;\equiv\;\sqrt{\E[f(V_i)^{2}\mid G_i=g]}. \]
If $f_n$ is a function of $V_i$ whose form is determined by the sample, the norm $\norm{f_n}_{2,g}$ integrates out $V_i$ as an independent draw from the conditional law of $V_i \mid G_i = g $ while holding the sample fixed.
In such cases, the outer expectation $\E(\,\norm{f_n}_{2,g}^{2}\,)$ over the sample is a deterministic sequence, and ``$\E(\,\norm{f_n}_{2,g}^{2}\,)=O(a_n)$'' implies ``$\norm{f_n}_{2,g}^{2}=O_p(a_n)$'' by Markov's inequality.

We use $\norm{\cdot}$ to denote the Euclidean norm when applied to a vector with finite dimension, and to denote the spectral (operator) norm $\norm{A}_{\mathrm{op}}=\sup_{\norm{x}=1}\norm{Ax}$ when applied to a matrix.
With $V_i\in\mathbb R$, $\nabla\pLn(v)=d\pLn/dv\in\R^{L_n}$ and $\nabla^{2}\pLn(v)=d^{2}\pLn/dv^{2}\in\R^{L_n}$ are both column vectors; let $\|\nabla^{k}\pLn(v)\|$ denote the Euclidean norm for positive integers $k$.
For random matrices with growing dimensions (e.g., $\hOm$, $\hOmo$), we write $\|\cdot\|_{\mathrm{op}}$ when the spectral norm is intended; we sometimes use $\|\cdot\|$ with no subscripts to denote the same operator norm if it is applied to a matrix with no ambiguity given the context.

\subsection*{B2. Assumptions}

We state the assumptions for deriving the asymptotic properties of our estimator.
Each is required to hold for every cohort $g\in\mathcal G$ and every multiset $\bt\in\mathcal Q_g$, because the trend estimator \eqref{eq:delta-hat} pools all cohorts and each cohort average in \eqref{eq:Abar-hat} uses all of $\mathcal Q_g$. 
Because $\mathcal G$ and each $\mathcal Q_g$ are finite, the rates below hold uniformly over $(g,\bt)$ up to constants. 
The sieve dimension may differ across cohorts, as it does in \Cref{sec:mc}; the conditions are then imposed cohort by cohort, with $L_n$ denoting their common order.

\begin{assumption}[NLS linear representation]\label{ass:N}
    The NLS estimator admits
    \[ \sqrt{n}(\hb-\bzero)\;=\;\frac{1}{\sqrt{n}}\tsum_{i=1}^{n}\psi_{\beta,i}+o_p(1),\qquad \E(\psi_{\beta,i})=0,\quad \E\;\|\psi_{\beta,i}\|^{2} < \infty,\]
    where $\psi_{\beta,i}$ is a function of $(Y_{i,0},Z_i,G_i)$ alone, so that $\psi_{\beta,i}$ are i.i.d.\ across $i$.
    Moreover, $h_0(z;\cdot)$ is twice continuously differentiable on a convex neighborhood $\mathcal B_0\subseteq\mathcal B$ of $\bzero$, so that, on the event $\{\hb\in\mathcal B_0\}$, whose probability tends to one,
    \[ \hV_i-V_i\;=\;-\dot{h}_{0,i}^{\prime}(\hb-\bzero)+\rho_i\qquad\text{with}\qquad |\rho_i|\;\le\;\tfrac12\,\ddot h_{0,i}\,\|\hb-\bzero\|^{2}\qquad\text{for every } i,\]
    where $\ddot h_{0,i}\equiv\sup_{\beta\in\mathcal B_0}\|\partial_{\beta\beta'}h_{0}(Z_i;\beta)\|_{\mathrm{op}}$.
\end{assumption}

\Cref{ass:N} posits an asymptotically linear representation of the first-stage NLS estimator $\hb$, with an influence function $ \psi_{\beta,i} $, and a second-order expansion of $\hV_i-V_i$ in the estimation error, which follows from Taylor's theorem because $\hV_i-V_i=h_0(Z_i;\bzero)-h_0(Z_i;\hb)$ under \Cref{assn:A2p}. The linear representation holds under standard primitive regularity conditions for NLS \citep[e.g.,][Theorems~3.1--3.4 and Section~7]{newey1994large}. %

Throughout the rest of Appendix B, we use $\E_g(\cdot \mid \cdot)$ as shorthand for $\E( \cdot \mid \cdot\;,G_i = g)$.

\begin{assumption}[Moments of $Y,\,W,\,\dot{h}_{0},\,u,\,\partial_v m_g$, $\alpha_{g,j}$] \label{ass:moments}
    For each $g\in\mathcal G$,
    (i)  $\E_g[Y_i(\bt)^{4}]<\infty$ and $\E_g[Y_{i,0}^{8J(\bt)}] < \infty$.
    (ii) $\E_g[\|W_i\|^{8}\|\dot{h}_{0,i}\|^{8}]<\infty$ and $\E_g[\|W_i\|^{4}\|\ddot{h}_{0,i}\|^{4}]<\infty$, where $\ddot h_{0,i}$ is the envelope of the Hessian of $h_0(Z_i;\cdot)$ over $\mathcal B_0$ in \Cref{ass:N}.
    (iii) There exists $\eta>0$ such that $\E_g(\;|u_i(\bt)|^{2+\eta}\mid V_i,Z_i\;)\le \bar{C}<\infty$ almost surely.
    (iv) $\E_g[(\partial_v m_g(Y_{i,0},V_i;\bt))^{4}]<\infty$.
    (v) $\E_g[\alpha_{g,j}(V_i;\bt)^{4}]<\infty$ and $\E_g[(\partial_v\alpha_{g,j}(V_i;\bt))^{4}]<\infty$ for $j\in\{J(\bt)-1,J(\bt)\}$.
    (vi) $\E_g[Y_{i,t}^{2}]<\infty$ for every $g\in\mathcal G\setminus\{\infty\}$ and $t\in\{g,\ldots,T_g\}$.
\end{assumption}

\Cref{ass:moments} imposes finite moments on the products of pre-treatment outcomes $Y_i(\bt)$, the power vector of initial conditions $W_i$, the gradient $\dot h_{0,i}$ and the Hessian envelope $\ddot h_{0,i}$ of the first stage, the regression error $u_i$, the derivative $\partial_v m_g$, and the two leading reduced-form coefficients.
These are bounds on primitives and hold, for instance, whenever the underlying variables are bounded; the parts other than (iii) also hold when these variables have sufficiently thin tails. 
Since $\|W_i\|\ge 1$ a.s., part (ii) also implies the marginal bounds $\E_g\|\dot h_{0,i}\|^{8}<\infty$ and $\E_g\|\ddot h_{0,i}\|^{4}<\infty$. 
Part (v) concerns the two leading reduced-form coefficients that the cohort averages \eqref{eq:Abar-hat} target, which are linear combinations of the conditional moments of the fixed effects by \Cref{lm:poly-structure}. This holds if these moments and their derivatives in $v$ are bounded or have thin tails. Part (vi) concerns the post-treatment outcomes of the treated cohorts, which the multisets in $\mathcal Q_g$ do not cover.

\begin{assumption}[Eigenvalue bounds]\label{ass:eig}
There exist positive, finite constants $\underline{\lambda}\le\bar{\lambda}$ and $\underline{c}\le\bar{c}$ such that: (i) the smallest and largest eigenvalues of $ \Sigma_g(V_i;\bt)$ lie in $[\underline{\lambda},\bar\lambda]$  almost surely conditional on $G_i=g$, and (ii) for all $L_n$ sufficiently large, the smallest and largest eigenvalues of $\E_g[\pLn(V_i)\pLn(V_i)^{\prime}]$ lie in $[\underline c, \bar c]$.
\end{assumption}

\Cref{ass:eig} restricts the conditional second moments $\Sigma_g(V_i;\bt)$ and $\E_g(\pLn\pLn^{\prime})$. %
Part (ii) is satisfied by orthonormalized bases such as Fourier series or properly normalized B-splines when the density of $V_i$ is bounded and bounded away from zero on its support. %
Under \Cref{ass:eig}, the smallest and largest eigenvalues of $\Om(\bt)=\E_g[X_i(\bt)X_i(\bt)^{\prime}]$ lie in $[\underline\lambda\underline c,\bar\lambda\bar c]$ for $L_n$ sufficiently large. Both bounds are uniform in $L_n$. The upper one ensures $\|\Om(\bt)\|_{\mathrm{op}}=O(1)$; the lower one makes $\Om(\bt)$ invertible with $\|\Om(\bt)^{-1}\|_{\mathrm{op}}\le(\underline\lambda\underline c)^{-1}$, even though its dimension grows with the sample size.

\begin{assumption}[Sieve approximation rates and completeness]\label{ass:approx}
    \emph{(i)} There exists $\nu>1$ such that %
    \[ \E_g[(m_g-m_g^{*})^{\ell}]\;=\;O(L_n^{-2\nu}) \qquad
    \text{ for } \ell=2,4.\]
    \emph{(ii)} There exists $\nu_1>0$ such that
    \[ \E_g[(\partial_v m_g-\partial_v m_g^{*})^{\ell}]\;=\;O(L_n^{-2\nu_1}) \; \text{ for }\ell=2,4. \]
    \emph{(iii)} For every function $f$ with $\norm{f}_{2,g}<\infty$, $\inf_{\mathrm a\in\R^{L_n}}\norm{f-\pLn(\cdot)^{\prime}\mathrm a}_{2,g}\to0$ as $n\to\infty$.
\end{assumption}

\Cref{ass:approx}(i)--(ii) require the sieve approximation errors for $m_g$ and its derivative $\partial_v m_g$ to vanish at the rates $L_n^{-\nu}$ and $L_n^{-\nu_1}$.
They hold whenever $m_g$ is sufficiently H\"older smooth in $v$, which is a mild condition for conditional moments based on a smooth structural model. %
Part (iii) requires the sieve to be complete in $L^{2}$ under the cohort law of $V_i$, with no rate; it holds for the usual polynomial, Fourier and spline bases, and serves only to make the influence functions below free of $n$.

Let $\mathcal V_g$ denote the support of $V_i$ given $G_i=g$, and let $\mathcal V_g^{\epsilon}\equiv\{v:\operatorname{dist}(v,\mathcal V_g)\le\epsilon\}$ be its $\epsilon$-enlargement.

\begin{assumption}[Basis moments]\label{ass:basismom}
There exist constants $C_0,C_0'$, $C_1$, $C_1'$, $C_2$, a constant $\epsilon>0$, and $q_1,q_2\ge 0$ such that
\begin{gather*}
    \E_g[\|\pLn(V_i)\|^{4}] \le \; C_0\,L_n^{2},\qquad
    \E_g[\|\pLn(V_i)\|^{8}] \le \; C_0'\,L_n^{4},\\
    \E_g[\|\nabla\pLn(V_i)\|^{4}] \le \; C_1\,L_n^{2+q_1},\qquad
    \E_g[\|\nabla\pLn(V_i)\|^{8}] \le \; C_1'\,L_n^{4+2q_1}.
\end{gather*}
In addition, $\pLn$ is twice continuously differentiable over $ \mathcal V_g^{\epsilon} $ and
\begin{equation*}
    \E_g\Bigl[\,\sup\nolimits_{|d|\le\epsilon}\|\nabla^{2}\pLn(V_i+d)\|^{4}\Bigr]\;\le\;C_2\,L_n^{2+q_2}.
\end{equation*}
\end{assumption}

The clauses of \Cref{ass:basismom} are moment conditions on the basis and the cohort law of $V_i$. 
They are expected to hold for the usual spline, Fourier and wavelet bases on a compact support. %

\begin{assumption}[Growth rates]\label{ass:growth}
    As $n\to\infty$: (i) $L_n\to\infty$; (ii) $L_n^{3}/n\to0$, $L_n^{2+q_1}/n\to 0$ and $L_n^{2+q_2}/n\to 0$; (iii) $n\,L_n^{-2\nu}\to 0$.
\end{assumption}

\Cref{ass:growth} is a joint growth/undersmoothing condition relating the sieve dimension $L_n$ to the sample size $n$, the parameters $\nu$ in \Cref{ass:approx} and $q_1,q_2$ in \Cref{ass:basismom}.
With $L_n\asymp n^{a}$ for some $a>0$, condition~(ii) holds whenever $a<\min\{1/3,\,1/(2+\max\{q_1,q_2\})\}$.
For spline series \citep{newey1997convergence} and, by direct calculation, Fourier series, $\sup_{v}\|\nabla^{k}\pLn(v)\|=O(L_n^{1/2+k})$, so $q_k=4k$ for $k\in\{1,2\}$. %
Condition~(iii) is the usual undersmoothing device \citep{newey1994asymptotic,newey1997convergence}, which makes the sieve bias negligible at the $\sqrt n$ scale; it is compatible with (ii) whenever $\nu>\max\{3/2,\,1+\max\{q_1,q_2\}/2\}$.
Conditions (ii) and (iii) together imply $L_n^{\,1+q_1/2-2\nu}\to0$, a rate that the proofs also use: for $L_n\ge1$, $L_n^{\,1+q_1/2-2\nu}\le L_n^{\,2+q_1-2\nu}=(L_n^{2+q_1}/n)\,(n\,L_n^{-2\nu})$, and the two factors vanish by (ii) and (iii).

\begin{assumption}[Weight matrices]\label{ass:weightmat}
For each $j\in\{0,1,2\}$ and $g\in\mathcal G$, $\widehat\Xi_{j,g}\xrightarrow{p}\Xi_{j,g}$ for some symmetric positive-definite matrix $\Xi_{j,g}$.
\end{assumption}

\Cref{ass:weightmat} holds for the identity weights, and for the diagonal weights of \Cref{sec:md} when the preliminary variance estimates converge in probability to positive limits.

\subsection*{B3. Lemmas}

The three lemmas of this section are stated for the cohort averages \eqref{eq:Abar-hat} and for the functions of them that \Cref{sec:md} computes. The proofs are collected in the Supplemental Appendix.

\paragraph{Cohort averages as weighted averages.}
For $j\in\{0,1,2\}$, let $\omega_0(y)\equiv y$ and $\omega_1(y)\equiv\omega_2(y)\equiv1$, and let $J_0(\bt)\equiv J_1(\bt)\equiv J(\bt)$ and $J_2(\bt)\equiv J(\bt)-1$ be the coefficient positions. By \eqref{eq:Abar-hat} and the construction of $\widehat{\mathrm A}_{1,g}$ and $\widehat{\mathrm A}_{2,g}$ in \Cref{sec:est-rfc}, the entry of $\widehat{\overline{\mathrm A}}_{j,g}$ indexed by $\bt\in\mathcal Q_g$ is
\[
    \tfrac{1}{n_g}\tsum_{\{i:G_i=g\}}\,\omega_j(Y_{i,0})\,\widehat\alpha_{g,J_j(\bt)}(\hV_i;\bt),
\]
and the corresponding entry of $\overline{\mathrm A}_{j,g}$ is $\E_g[\omega_j(Y_{i,0})\,\alpha_{g,J_j(\bt)}(V_i;\bt)]$. In vector form, $\overline{\mathrm A}_{j,g}=\E_g[\omega_j(Y_{i,0})\,\mathrm A_{j\vee1,g}(V_i)]$, where $j\vee1\equiv\max\{j,1\}$. 

\paragraph{Sieve scores and first-stage Jacobians.}

Let $\bar\omega_0(v)\equiv\E_g[Y_{i,0}\mid V_i=v]$ and $\bar\omega_1(v)\equiv\bar\omega_2(v)\equiv1$, and let $e_{J_j(\bt)}\in\R^{J(\bt)+1}$ be the unit vector $e_{k}$ of Appendix~B1 with $k=J_j(\bt)$. 
For $j\in\{0,1,2\}$, let $\varrho_{j,g}(w,v;\bt)\equiv\bar\omega_j(v)\,e_{J_j(\bt)}^{\prime}\Sigma_g(v;\bt)^{-1}w$ for $w\in\R^{J(\bt)+1}$, and define the sieve scores $\widetilde\psi_{j,g,i}\in\R^{|\mathcal Q_g|}$ and the first-stage Jacobians $\Gamma_{j,g}\in\R^{\dim(\beta_0)\times|\mathcal Q_g|}$, with entries and columns indexed by $\bt\in\mathcal Q_g$ and with $\Gamma_{j,g}(\bt)\in\R^{\dim(\beta_0)}$ denoting the column of $\Gamma_{j,g}$ indexed by $\bt$, by
\noindent \begin{align}
    \bigl[\widetilde\psi_{j,g,i}\bigr]_{\bt} & \equiv \varrho_{j,g}(W_i(\bt),V_i;\bt)\;u_i(\bt), \label{eq:score} \\
    \Gamma_{j,g}(\bt) & \equiv \E_g\bigl[\varrho_{j,g}(W_i(\bt),V_i;\bt)\,\partial_v m_g(Y_{i,0},V_i;\bt)\,\dot h_{0,i}\bigr] - \E_g\bigl[\omega_j(Y_{i,0})\,\partial_v\alpha_{g,J_j(\bt)}(V_i;\bt)\,\dot h_{0,i}\bigr]. \label{eq:jac}
\end{align}%
The function $\varrho_{j,g}(\cdot,\cdot\,;\bt)$ is the Riesz representer, in $L^{2}$ under the cohort law, of the functional that maps a regression function $W_i(\bt)^{\prime}\mathrm c(V_i)$ to the weighted mean of its coefficient in position $J_j(\bt)$. That is, by iterated expectations,
\noindent\[
    \E_g\bigl[\varrho_{j,g}(W_i(\bt),V_i;\bt)\,W_i(\bt)^{\prime}\mathrm c(V_i)\bigr]\;=\;\E_g\bigl[\bar\omega_j(V_i)\,\mathrm c_{J_j(\bt)}(V_i)\bigr]\;=\;\E_g\bigl[\omega_j(Y_{i,0})\,\mathrm c_{J_j(\bt)}(V_i)\bigr]
\]%
for every $\mathrm c=(\mathrm c_0,\ldots,\mathrm c_{J(\bt)})^{\prime}$ with $\E_g\|\mathrm c(V_i)\|^{2}<\infty$, and it is square integrable by \Cref{ass:moments}(i) and \Cref{ass:eig}(i).

The two parts of \eqref{eq:jac} are distinct channels through which the first-stage error in $\hV_i$ enters \citep[cf.][]{hahn2013asymptotic}.
The first is the estimation effect: $\hV_i$ is the regressor in the sieve regression, so its error perturbs the fitted coefficients, which are read at the true $V_i$. The second is the evaluation effect: holding the fitted coefficients fixed, the coefficient function is read at $\hV_i$ instead of $V_i$.

\begin{lemma}[Cohort averages of the reduced-form coefficients] \label{lem:cohavg}
Suppose Assumptions~\ref{ass:N}--\ref{ass:growth} hold. For every $g\in\mathcal G$ and $j\in\{0,1,2\}$,
\begin{equation} \label{eq:lem-cohavg}
    \sqrt n\,\bigl(\widehat{\overline{\mathrm A}}_{j,g}-\overline{\mathrm A}_{j,g}\bigr)\;=\;\tfrac{1}{\sqrt n}\tsum_{i=1}^{n}\psi^{A}_{j,g,i}\;+\;o_p(1),
\end{equation}
where
\begin{equation} \label{eq:psiA}
    \psi^{A}_{j,g,i}\;\equiv\;\tfrac{\bone\{G_i=g\}}{p_g}\Bigl[\,\omega_j(Y_{i,0})\,\mathrm A_{j\vee1,g}(V_i)-\overline{\mathrm A}_{j,g}\,\Bigr]\;+\;\tfrac{\bone\{G_i=g\}}{p_g}\widetilde\psi_{j,g,i}\;+\;\Gamma_{j,g}^{\prime}\,\psi_{\beta,i}
\end{equation}
are i.i.d.\ with zero mean and finite second moments.
\end{lemma}

Each entry of $\overline{\mathrm A}_{j,g}$ is a linear functional of the reduced-form coefficient functions, with Riesz representer $\varrho_{j,g}$. Hence the argument of \citet{newey1994asymptotic} applies. 
Although $\widehat\alpha_{g,j}(v;\bt)$ converges at a rate slower than $n^{-1/2}$ at each $v$, averaging over $V_i$ yields a linear representation at the $\sqrt n$ rate. 
The first term of \eqref{eq:psiA} is the influence function of an infeasible (oracle) estimator of $\overline{\mathrm A}_{j,g}$, which uses the true coefficient functions and the true $V_i$. 
Denote the sum of the last two terms in \eqref{eq:psiA} by $ \breve\psi^{A}_{j,g,i} \equiv p_g^{-1}\bone\{G_i=g\}\,\widetilde\psi_{j,g,i}+\Gamma_{j,g}^{\prime}\,\psi_{\beta,i} $, which consists of an adjustment for the sieve regressions and an additional correction due to the estimation of the control function as NLS residuals $\hV_i$. 

Because there are finitely many pairs $(j,g)$, \Cref{lem:cohavg} gives the stacked representation
\begin{equation} \label{eq:stack-pi}
    \sqrt n\,(\widehat{\overline{\mathbf A}}-\overline{\mathbf A})\;=\;\tfrac{1}{\sqrt n}\tsum_{i=1}^{n}\psi^{\overline{\mathbf A}}_{i}\;+\;o_p(1),\qquad \Omega\;\equiv\;\Var(\psi^{\overline{\mathbf A}}_{i}),
\end{equation}
where $\psi^{\overline{\mathbf A}}_{i}$ stacks $\psi^{A}_{j,g,i}$ in the order of $\overline{\mathbf A}$, and $\Omega$ is the asymptotic variance of $\widehat{\overline{\mathbf A}}$ in \Cref{rem:onestep}. The term $\Gamma_{j,g}^{\prime}\psi_{\beta,i}$ carries no cohort indicator, so $\Omega$ is in general not block diagonal across cohorts.

\paragraph{The minimum-distance step.}
The estimators of \Cref{sec:md} are linear in the cohort averages once $\widehat{\overline{\mathrm B}}_{g}$ is formed, and $\widehat{\overline{\mathrm B}}_{g}$ is affine in $\widehat{\overline{\mathrm M}}_{1,g}$.
The next lemma establishes their asymptotic linear representation. 
The population relations behind them are \eqref{eq:int-sys1}--\eqref{eq:int-sys0}: $\overline{\mathrm A}_{j,g}=\cg{1}\overline{\mathrm M}_{j,g}$ for $j\in\{0,1\}$ and $\overline{\mathrm A}_{2,g}=\obg\mathrm S_g\dtil_0^{\,T}+\cg{2}\overline{\mathrm M}_{2,g}$, with $\obg=\mathrm B_g(\overline{\mathrm M}_{1,g})$.
The influence function of $\widehat\theta$ is built from those of the cohort averages, $\psi^{A}_{j,g,i}$ in \eqref{eq:psiA}. 
Like $\psi^{A}_{j,g,i}$, each of its blocks for the FE moments is the sum of an oracle term and an adjustment; the block for the time trends, $\psi^{\delta}_{i}$ in \eqref{eq:psi-delta}, has no oracle term.
For $g\in\mathcal G$ and $j\in\{0,1,2\}$, let
\begin{equation} \label{eq:psi-M-blocks}
    \psi^{M}_{j,g,i}\;\equiv\;\tfrac{\bone\{G_i=g\}}{p_g}\Bigl[\,\omega_j(Y_{i,0})\,\mathrm M_{j\vee1,g}(V_i)-\overline{\mathrm M}_{j,g}\,\Bigr]\;+\;\breve\psi^{M}_{j,g,i},
\end{equation}
where the adjustments $\breve\psi^{M}_{j,g,i}$ and the influence function $\psi^{\delta}_{i}$ of the trend estimator are
\begin{align}
    \breve\psi^{M}_{j,g,i} & \;\equiv\;\mathrm C_{1,g}^{+}(\Xi_{j,g})\,\breve\psi^{A}_{j,g,i} \quad \text{for}\quad j\in\{0,1\}, \label{eq:psi-M1}\\
    \psi^{\delta}_{i}&\;\equiv\;\Psi^{-1}\varphi_{\delta,i}, \label{eq:psi-delta}\\
    \breve\psi^{M}_{2,g,i} & \;\equiv\;\mathrm C_{2,g}^{+}(\Xi_{2,g})\Bigl[\breve\psi^{A}_{2,g,i}-\mathrm D_{g}\mathrm C_{1,g}^{+}(\Xi_{1,g})\,\breve\psi^{A}_{1,g,i}-\obg\mathrm S_g\,\psi^{\delta}_{i}\Bigr], \label{eq:psi-M2}
\end{align}
where, with $\mathrm K_{g'}$ and $\Psi$ as defined in Appendix~B1,
\begin{equation} \label{eq:phi-delta}
\begin{aligned}
    \varphi_{\delta,i}\;&\equiv\;\underbrace{\tsum_{g'\in\mathcal G\setminus\{2\}}\bone\{G_i=g'\}\,\mathrm K_{g'}\Bigl[\widetilde\psi_{2,g',i}-\mathrm D_{g'}\mathrm C_{1,g'}^{+}(\Xi_{1,g'})\,\widetilde\psi_{1,g',i}\Bigr]}_{\widetilde\varphi_{\delta,i}}\;+\;\Gamma_\delta^{\prime}\,\psi_{\beta,i},\\
    \Gamma_\delta\;&\equiv\;\tsum_{g'\in\mathcal G\setminus\{2\}}p_{g'}\bigl(\Gamma_{2,g'}-\Gamma_{1,g'}\mathrm C_{1,g'}^{+}(\Xi_{1,g'})^{\prime}\,\mathrm D_{g'}^{\prime}\bigr)\mathrm K_{g'}^{\prime}.
\end{aligned}
\end{equation}
The first term of \eqref{eq:psi-M-blocks} is the oracle term: the influence function of the cohort average of $\omega_j(Y_{i,0})\,\mathrm M_{j\vee1,g}(V_i)$, which would estimate $\overline{\mathrm M}_{j,g}$ if the conditional moments of the fixed effects and $V_i$ were known. %
The terms \eqref{eq:psi-M1}, \eqref{eq:psi-delta} and \eqref{eq:psi-M2} correspond to the estimators \eqref{eq:M1-hat}, \eqref{eq:delta-hat} and \eqref{eq:M2-hat-final} respectively. 
In \eqref{eq:phi-delta}, $\widetilde\varphi_{\delta,i}$ pools the sieve scores of the cohorts that enter \eqref{eq:delta-hat}, and $\Gamma_\delta$ collects their first-stage Jacobians. The terms with $\mathrm D_g$ account for the estimation of $\overline{\mathrm M}_{1,g}$ in $\widehat{\overline{\mathrm B}}_g$, and the last term of \eqref{eq:psi-M2} for the estimation of the time trends. Let $\psi^{\theta}_{i}$ stack $\psi^{M}_{j,g,i}$, for $j\in\{0,1,2\}$ and $g\in\mathcal G$, and $\psi^{\delta}_{i}$ in the order of $\theta$.

\begin{lemma}[Minimum-distance step] \label{lem:cmd}
Suppose Assumptions~\ref{ass:N}--\ref{ass:weightmat} hold. Then
\begin{equation} \label{eq:lem-cmd}
    \sqrt n\,\bigl(\widehat\theta-\theta_0\bigr)\;=\;\tfrac{1}{\sqrt n}\tsum_{i=1}^{n}\psi^{\theta}_{i}\;+\;o_p(1),
\end{equation}
where $\psi^{\theta}_{i}$ are i.i.d.\ with zero mean and finite second moments.
\end{lemma}

The proof is algebraic. The estimation errors of \eqref{eq:M1-hat}, \eqref{eq:delta-hat} and \eqref{eq:M2-hat-final} are linear in those of the cohort averages, with coefficient matrices that depend on the weights and on $\widehat{\overline{\mathrm M}}_{1,g}$. These matrices converge in probability, so \eqref{eq:stack-pi} and Slutsky's theorem give \eqref{eq:lem-cmd}. %

\paragraph{The plug-in counterfactual mean.}
Fix $g\in\mathcal G\setminus\{\infty\}$ and $t\in\{g,\ldots,T_g\}$. 
Recall that $ \theta \equiv \bigl(\,\{\overline{\mathrm M}_{j,g'}\}_{j,g'},\,\dtil^{\,T}\,\bigr)$, and that $\overline\mu_{j,s,g}$ are defined after \eqref{eq:ATT-closed-form} in \Cref{subsec:time-trends}, and collected in $\overline{\mathrm M}_{j,g}$ in \Cref{sec:md}. By \eqref{eq:est-mu-infty}, $\widehat\mu_\infty(t,g)=\chi_{t,g}(\widehat\theta)$ and, by \eqref{eq:ATT-closed-form}, $\mu_\infty(t,g)=\chi_{t,g}(\theta_0)$, where
\begin{equation} \label{eq:m-tg}
    \chi_{t,g}(\theta)\;\equiv\;\overline\mu_{0,t,g}+\tsum_{r=1}^{t}\overline\mu_{2,r,g}+\tsum_{r=1}^{t}\delta_r\,\overline\mu_{1,t-r,g},
\end{equation}
with $\overline\mu_{1,0,g}\equiv1$ and $\delta_1\equiv0$. 
The gradient of $\chi_{t,g}$ at $\theta_0$, denoted $\nabla\chi_{t,g}(\theta_0)$, has the entries $1$ for $\overline\mu_{0,t,g}$ and for $\overline\mu_{2,r,g}$, $1\le r\le t$; $\delta_{0,r}$ for $\overline\mu_{1,t-r,g}$, $2\le r\le t-1$; $\overline\mu_{1,t-r,g}$ for $\delta_r$, $2\le r\le t$; and zero for every other entry of $\theta$. Applied to the adjustments \eqref{eq:psi-M1}--\eqref{eq:psi-M2}, it gives
\begin{equation} \label{eq:psi-mu-adj}
    \breve\psi^{\,\mu}_{t,g,i}\;\equiv\;\bigl[\breve\psi^{M}_{0,g,i}\bigr]_{t}+\tsum_{r=1}^{t}\bigl[\breve\psi^{M}_{2,g,i}\bigr]_{r}+\tsum_{r=2}^{t-1}\delta_{0,r}\,\bigl[\breve\psi^{M}_{1,g,i}\bigr]_{t-r}+\tsum_{r=2}^{t}\overline\mu_{1,t-r,g}\,\bigl[\psi^{\delta}_{i}\bigr]_{r},
\end{equation}
where $[\,\cdot\,]_{s}$ denotes the entry of $\breve\psi^{M}_{j,g,i}$ that corresponds to $\overline\mu_{j,s,g}$, and $[\psi^{\delta}_{i}]_{r}$ the entry of $\psi^{\delta}_{i}$ that corresponds to $\delta_r$. %

\begin{lemma}[Plug-in counterfactual mean] \label{lem:plugin}
Suppose Assumptions~\ref{ass:N}--\ref{ass:weightmat} hold. For $g\in\mathcal G\setminus\{\infty\}$ and $t\in\{g,\ldots,T_g\}$,
\begin{equation} \label{eq:plugin-lin}
    \sqrt n\bigl(\widehat\mu_\infty(t,g)-\mu_\infty(t,g)\bigr)\;=\;\tfrac1{\sqrt n}\tsum_{i=1}^{n}\psi^{\,\mu}_{t,g,i}\;+\;o_p(1),
\end{equation}
where
\begin{equation} \label{eq:plugin-if}
    \psi^{\,\mu}_{t,g,i}\;\equiv\;\tfrac{\bone\{G_i=g\}}{p_g}\bigl[\,\pi_i(t,g)-\mu_\infty(t,g)\,\bigr]\;+\;\breve\psi^{\,\mu}_{t,g,i}
\end{equation}
are i.i.d.\ with zero mean and finite second moments.
\end{lemma}

The first term of \eqref{eq:plugin-if} is the influence function of the infeasible (oracle) estimator of $\mu_\infty(t,g)$, the cohort average of $\pi_i(t,g)$, which is the counterfactual conditional mean of unit $i$ defined in \eqref{eq:pi-i}. It is evaluated at the true time trends and FE moments so that $\E_g[\pi_i(t,g)]=\mu_\infty(t,g)$. 
The second term, $\breve\psi^{\,\mu}_{t,g,i}$, is the adjustment for the estimation of the time trends and FE moments in $\theta$. %

The proof of the lemma is based on the delta method applied to \Cref{lem:cmd} with the bilinear map \eqref{eq:m-tg}: $\chi_{t,g}(\widehat\theta)-\chi_{t,g}(\theta_0)$ equals the gradient of $\chi_{t,g}$ at $\theta_0$ applied to $\widehat\theta-\theta_0$, plus the cross terms $\tsum_{r=2}^{t-1}(\widehat\delta_r-\delta_{0,r})(\widehat{\overline\mu}_{1,t-r,g}-\overline\mu_{1,t-r,g})$, each a product of two $O_p(n^{-1/2})$ factors. 

\subsection*{B4. Proof of \Cref{thm:att}}

\begin{proof}[Proof of \Cref{thm:att}]
Subtract $\mathrm{ATT}(t,g) = \E_g(Y_{i,t})-\mu_\infty(t,g)$ from $\widehat{\mathrm{ATT}}(t,g)=\overline Y_{t,g}-\widehat\mu_\infty(t,g)$, where $\overline Y_{t,g}\equiv n_g^{-1}\tsum_{\{i:G_i=g\}}Y_{i,t}$. This gives:
    \begin{equation}  \label{eq:decom}
        \sqrt n\bigl(\,\widehat{\mathrm{ATT}}(t,g)-\mathrm{ATT}(t,g)\,\bigr)
         =\sqrt n (\,\overline Y_{t,g}-\E_g(Y_{i,t})\,) - \sqrt n\bigl(\,\widehat\mu_\infty(t,g)-\mu_\infty(t,g)\,\bigr).
    \end{equation}
By \Cref{ass:moments}(vi), $\E_g(Y_{i,t}^{2})<\infty$.
With $n_g/n $ converging to $p_g$ in probability, %
\begin{equation}\label{eq:att-ybar}
   \sqrt n \;(\;\overline Y_{t,g}-\E_g(Y_{i,t})\;) = \tfrac1{\sqrt n}\sum\nolimits_{i=1}^{n}\tfrac{\bone\{G_i=g\}}{p_g}(\,Y_{i,t}-\E_g(Y_{i,t})\,) + o_p(1).
\end{equation}
Using \eqref{eq:plugin-lin} and \eqref{eq:plugin-if} from \Cref{lem:plugin}, and plugging \eqref{eq:att-ybar} into the right-hand side of \eqref{eq:decom}, we show that $\sqrt n\,(\widehat{\mathrm{ATT}}(t,g)-\mathrm{ATT}(t,g))$ equals
\noindent
\begin{equation}\label{eq:att-collect}
   \tfrac1{\sqrt n}\tsum_{i=1}^{n}\left[\tfrac{\bone\{G_i=g\}}{p_g}\bigl(Y_{i,t}-\E_g(Y_{i,t})\bigr)-\tfrac{\bone\{G_i=g\}}{p_g}\bigl(\pi_i(t,g)-\mu_\infty(t,g)\bigr)-\breve\psi^{\,\mu}_{t,g,i}\right]+o_p(1).
\end{equation}%
Since $\mathrm{ATT}(t,g)=\E_g(Y_{i,t})-\mu_\infty(t,g)$ by \eqref{eq:mu-pop},
\begin{align*}
   \tfrac{\bone\{G_i=g\}}{p_g}\Bigl[Y_{i,t}-\pi_i(t,g)-\bigl(\E_g(Y_{i,t})-\mu_\infty(t,g)\bigr)\Bigr]
    =\tfrac{\bone\{G_i=g\}}{p_g}\bigl[Y_{i,t}-\pi_i(t,g)-\mathrm{ATT}(t,g)\bigr].
\end{align*}
The right-hand side is $\psi^{(\gamma)}_{t,g,i}$ of \eqref{eq:att-gamma}.
Substituting this back into \eqref{eq:att-collect}, we get
\[
   \sqrt n\bigl(\widehat{\mathrm{ATT}}(t,g)-\mathrm{ATT}(t,g)\bigr)=\tfrac1{\sqrt n}\tsum_{i=1}^{n}\bigl(\psi^{(\gamma)}_{t,g,i}-\breve\psi^{\,\mu}_{t,g,i}\bigr)+o_p(1).
\]

By construction, $\E[\psi^{(\gamma)}_{t,g,i}]=\E_g(Y_{i,t}-\pi_i(t,g))-\mathrm{ATT}(t,g) = 0 $, because the cohort mean of $\pi_i(t,g)$ is $\mu_\infty(t,g)$.
Besides, $\E[\breve\psi^{\mu}_{t,g,i}]=0$, because $\psi^{\mu}_{t,g,i}$ has mean zero by \Cref{lem:plugin} and so does the first term of \eqref{eq:plugin-if}, as $\E_g[\pi_i(t,g)]=\mu_\infty(t,g)$.

The raw second moment of $\psi^{(\gamma)}_{t,g,i}$ is finite, because $\E_g(Y_{i,t}^{2}) < \infty$ and the raw second moment of $\pi_i(t,g)$ is finite under \Cref{ass:moments}(i) and (v). This is because, by \eqref{eq:stack1}--\eqref{eq:stack2}, the entries of $\mg{1}(V_i)$ and $\mg{2}(V_i)$ are affine combinations of the two leading reduced-form coefficients, with coefficients that depend only on the time trends.
That of $\breve\psi^{\mu}_{t,g,i}$ is finite as well, because $\psi^{\mu}_{t,g,i}$ has a finite second moment by \Cref{lem:plugin} and so does the first term of \eqref{eq:plugin-if}. %
Therefore, $\E[(\psi^{\mathrm{ATT}}_{t,g,i})^{2}]$ is bounded above by twice the sum of the raw second moments of $\psi^{(\gamma)}_{t,g,i}$ and $\breve\psi^{\mu}_{t,g,i}$, which is finite.
\end{proof}

\nocite{aichen2003efficient}
\nocite{belloni2015some}
\nocite{chen2007large}
\nocite{hahn2013asymptotic}
\nocite{newey1994asymptotic}
\nocite{newey1997convergence}
\nocite{newey2009two}
\nocite{newey1994large}